\documentclass[oneside, 11pt, reqno]{amsart}
\usepackage[left=1in, right=1in, top=1in, bottom=1in]{geometry}
\usepackage[usenames,dvipsnames]{xcolor}
\colorlet{blue}{black}

\usepackage{amsmath}
\DeclareMathOperator*{\argmax}{argmax}
\usepackage{graphicx,enumitem}
\usepackage{mathtools}
\usepackage{amssymb}
\usepackage[normalem]{ulem} % for \sout (strikethrough) 
\usepackage{soul}  

\usepackage{tikz}

\usepackage[margin=1in]{caption}
\allowdisplaybreaks

\usepackage[margin=0.7cm]{caption}
\usepackage{multirow}
\DeclareMathOperator\sgn{sgn}

\newcommand{\bR}{{\mathbb R}}
\newcommand{\N}{{\mathbb N}}
\newcommand{\PP}{{\mathbb P}}
\newcommand{\bE}{{\mathbb E}}

\newcommand{\FF}{{\mathcal F}}

\newcommand{\ito}{It\^ o}
\newcommand{\cd}{c\` adl\` ag } % cadlag phrase
\newcommand{\Zitkovic}[1]{{\v Z}itkovi\'c}
\newcommand{\Sirbu}[1]{S\^\i rbu}

\newcommand\tv{{\tilde{v}}}

\newcommand\hq{\hat{q}}
\newcommand{\floor}[1]{\left\lfloor #1 \right\rfloor}

\numberwithin{equation}{section}
\theoremstyle{plain}                % title and number in bold, text italic
\newtheorem{theorem}{Theorem}[section]
\newtheorem{lemma}[theorem]{Lemma}

\theoremstyle{definition}           % title and number in bold, text normal
\newtheorem{definition}[theorem]{Definition}

\theoremstyle{remark}
\newtheorem{remark}[theorem]{Remark}

\newcommand{\thmref}[1]{Theorem~\ref{#1}}

\newcommand{\lemref}[1]{Lemma~\ref{#1}}

\usepackage{graphicx} 
\usepackage{xcolor}
\usepackage{setspace}

\newcommand\bv{{\bar{v}}}

\begin{document}

\author{Seongjin Kim$^\dag$, Jin Hyuk Choi$^\dag$, and Byung Hwa Lim$^\ddag$}

\thanks{All authors contributed equally to this work. \quad Corresponding author: Jin Hyuk Choi.\\
$^\dag$Ulsan National Institute of Science and Technology (jchoi@unist.ac.kr, sjkim@unist.ac.kr).
The research of these authors was supported by the National Research Foundation of Korea (NRF) grant funded by the Korea government (MSIT) (No. RS-2026-25487734).}
\thanks{$^\ddag$ Sungkyunkwan University (limbh@skku.edu).}

\title[Oligopolistic Kyle Models]{Oligopolistic Kyle Models:\\Discrete-Time Limits and Continuous-Time Admissibility}

\begin{abstract} 
We study Kyle-type models with imperfect competition among market makers. In discrete time we prove existence and uniqueness of linear equilibria both when the informed trader observes noise trades and when noise is not observable, and we derive explicit convergence rates as the number of trading periods increases. To resolve the ill-posedness of prices in continuous time, we formulate equilibria in terms of a belief process, obtaining two versions depending on admissibility, namely the finite-variation restriction on the informed trader's strategy class and the unrestricted case with a martingale component. We show that the continuous-time equilibria arise as precise limits of their discrete-time counterparts, thereby giving the finite-variation restriction an informational foundation based on noise observability. Under imperfect competition, temporary price impact and negative autocorrelation arise, and admissibility shifts profits from the informed trader to market makers.\end{abstract}

\maketitle



\section{Introduction}

The foundational framework for trading with asymmetric information was introduced by Kyle \cite{K1985}, where a privately informed trader interacts with competitive market makers in the presence of noise traders. Market makers clear aggregate order flow by setting prices that reflect the information contained in it. Back \cite{B1992} formalizes the continuous-time analogue, and together these contributions form the Kyle--Back framework, the benchmark for studying price formation and liquidity provision under perfect competition.

In practice, liquidity is often concentrated in a few large dealers, so that competition is imperfect. Kyle \cite{K1984, K1989} analyze one-period models with multiple informed and uninformed traders, Bondarenko \cite{B2001} extends to a multi-period setting, and Ishii and Nishide \cite{IN2013} further endogenize the number of market makers. These studies establish equilibrium existence but, due to technical challenges, do not extend to a continuous-time formulation.\footnote{Bondarenko \cite{B2001} notes that extending Back \cite{B1992} to imperfect competition is not straightforward, as the price process is not Markovian. We discuss this issue in Subsection 3.1.}

We construct Kyle-type equilibria with imperfect (oligopolistic) competition in discrete time, following \cite{B2001,IN2013}, and allow for both observable and unobservable noise. Motivated by these models, we formulate mathematically well-posed continuous-time equilibria and clarify the informational role of admissibility, namely the restriction imposed on the admissible strategies of the informed trader, by comparing them with discrete-time limits.

In perfectly competitive models, however, the role of admissibility has remained implicit, since equilibrium strategies are absolutely continuous even when semimartingales are admissible \cite{B1992,CKL2023,CFNO2010,CNF2019,D2010}. This has made absolute continuity the standard restriction in the literature (see \cite{ABO2012,BP1998,BB2004,CCD2011,C2018,C2025,C2003,CF2016}), since under perfect competition the choice of admissible class does not affect the equilibrium.

In the discrete-time literature, cases where the informed trader can observe noise have also been studied. Rochet and Vila \cite{RV1994} show that, under perfect competition, the noise-observable Kyle \cite{K1985} model is equivalent to Kyle's \cite{K1989} limit-order framework. Yu \cite{Y1999} analyzes a multi-period noise-observable Kyle model, and Anthropelos and Robertson \cite{AR2025} allow the informed trader to internalize price impact and infer noise demand from equilibrium prices.

Our contributions, in the setting of imperfect competition among market makers, are threefold:

\begin{itemize}
\item \textbf{Discrete-time equilibria with convergence rates.} We prove existence and uniqueness of linear equilibria whether or not the informed trader observes noise trades (Theorems~\ref{thm1} and \ref{thm2}), and establish convergence as the number of trading times $N$ increases, with explicit rates of order $\tfrac{1}{N}$, $\tfrac{\ln N}{N}$, or $\tfrac{(\ln N)^2}{N}$ (Theorems~\ref{asympthm_1} and \ref{asympthm_2}). To our knowledge, this is the first work to provide explicit convergence rates in discrete-time Kyle-type models.
\item \textbf{Well-posed continuous-time formulation.} We construct a continuous-time equilibrium by defining objectives in terms of belief processes rather than prices, thereby overcoming the ill-posedness noted in Bondarenko~\cite{B2001}, and establish existence of equilibria both without the admissibility restriction (Theorem~\ref{conti_thm1}) and under finite variation (Theorem~\ref{conti_thm2}). 
We further provide a rigorous foundation for this formulation by establishing joint weak convergence of the discrete state processes and convergence of the associated quadratic covariations to their continuous-time counterparts (Theorems~\ref{thm:path_conv} and~\ref{thm:cov_conv}).
\item \textbf{Informational interpretation of admissibility.} We show that discrete-time equilibria with unobservable (resp.\ observable) noise converge to continuous-time equilibria with (resp.\ without) the finite-variation restriction. Thus the admissible class in continuous time has a clear informational meaning: it reflects whether noise trades are observable.
\end{itemize}

Our results extend the existing perfect-competition findings of Kyle~\cite{K1985} and Back~\cite{B1992} to the imperfect-competition setting. In the perfect-competition limit $M\to\infty$, the equilibrium strategies in our Theorems~\ref{conti_thm1} and~\ref{conti_thm2} both reduce to absolutely continuous ones, consistent with the well-known result that, under perfect competition, absolute continuity is without loss of generality at equilibrium~\cite{B1992,CD2021}. Our contribution is to show that this property is specific to perfect competition: under imperfect competition with finite $M$, the two admissible classes yield genuinely distinct equilibria (Theorems~\ref{conti_thm1} and~\ref{conti_thm2}), and the choice of admissible class admits an informational interpretation through the discrete-time limit. Figure~\ref{fig1} illustrates this: in the perfect-competition limit, the two discrete-time information regimes collapse onto a single continuous-time equilibrium, while under imperfect competition they remain distinct.

\begin{figure}[t]
\centering
\renewcommand{\arraystretch}{1.8}
\begin{tabular}{c|c c c}
\hline
 & Discrete-time equilibrium & & Continuous-time equilibrium \\
\hline\hline
\multirow{3}{*}{\rotatebox[origin=c]{90}{\shortstack{\textbf{Imperfect}\\\textbf{competition}}}}
 & Theorem~\ref{thm1}: $\Delta x_n \in \FF_{n-1}\vee\sigma(\tv)$
 & $\xrightarrow[\text{Theorems~\ref{asympthm_1},\,\ref{thm:path_conv}}]{\Delta t\to 0}$
 & Theorem~\ref{conti_thm2}: $x\in\mathcal{A}^I_{FV}$ \\
 & $\neq$ & & $\neq$ \\
 & Theorem~\ref{thm2}: $\Delta x_n \in \FF_{n-1}\vee\sigma(\tv,\Delta u_n)$
 & $\xrightarrow[\text{Theorems~\ref{asympthm_2},\,\ref{thm:path_conv}}]{\Delta t\to 0}$
 & Theorem~\ref{conti_thm1}: $x\in\mathcal{A}^I$ \\
\hline
\multirow{3}{*}{\rotatebox[origin=c]{90}{\shortstack{\textbf{Perfect}\\\textbf{competition}}}}
 & Kyle~\cite{K1985}: $\Delta x_n \in \FF_{n-1}\vee\sigma(\tv)$
 & \multirow{3}{*}{%
   \begin{tikzpicture}[baseline=(current bounding box.center)]
     \node[inner sep=0pt] (k) at (0, 0.6) {};
     \node[inner sep=0pt] (m) at (2.5, 0.1) {};
     \node[inner sep=0pt] (m2) at (2.5, -0.1) {};
     \node[inner sep=0pt] (y) at (0, -0.6) {};
     \draw[->,black, line width=0.8pt] (k) -- (m);
     \draw[->,black, line width=0.8pt] (y) -- (m2);
     \node[font=\scriptsize, black] at (1.2, 0.7) {$\Delta t \to 0$};
     \node[font=\scriptsize, black] at (1.2, -0.7) {$\Delta t \to 0$};
   \end{tikzpicture}%
 }
 & \multirow{3}{*}{Back~\cite{B1992}: $x\in\mathcal{A}^I  \leftrightarrow  \mathcal{A}^I_{FV}$}  \\
 & $\neq$ & & \\
 & Yu~\cite{Y1999}: $\Delta x_n \in \FF_{n-1}\vee\sigma(\tv,\Delta u_n)$
 & & \\
\hline
\end{tabular}
\caption{Correspondence between discrete-time and continuous-time Kyle-type equilibria. Under imperfect competition, the two information regimes (noise unobservable / observable) yield distinct equilibria in both the discrete- and continuous-time settings. Under perfect competition, the two discrete-time models also yield distinct equilibria, but they converge to the same continuous-time equilibrium 
of Back~\cite{B1992}, where the finite-variation and unrestricted admissible classes coincide at equilibrium~\cite{B1992,CD2021}. Here $\tilde v$ denotes the terminal value, $\Delta x_n$ the informed 
trader's order, $\Delta u_n$ the noise order, and $\mathcal{A}^I_{FV} \subset \mathcal{A}^I$ the finite-variation admissible strategies; formal definitions are provided later in the text.}
\label{fig1}
\end{figure}

Under imperfect competition, the equilibrium price impact consists of both a permanent and a temporary component, in the sense of Almgren and Chriss \cite{AC2001}. The temporary component generates strictly positive profits for market makers and induces strictly negative autocorrelation of the price process. In addition, admissibility restriction reduces the informed trader's profit, and the surplus shifts to the market makers.

The remainder of the paper is organized as follows. Section~2 sets up the discrete-time model and characterizes the equilibria and their convergence. Section~3 formulates the continuous-time framework and derives the corresponding equilibrium. Section~4 studies the equilibrium under a restricted admissible class. Section~5 establishes the process-level convergence of discrete equilibria to their continuous-time counterparts. Section~6 analyzes key properties. Proofs are in Section~7.

\section{Discrete-time models}
\subsection{Baseline Case (Noise Unobservable)}

We consider a discrete-time market for a risky asset over the time interval \([0,1]\). Set \(t_n := n/N\) for \(n = 0,1,\ldots,N\) and \(\Delta t := 1/N\). Trading consists of \(N\) sequential auctions: at each time \(t_n\), \(n = 1,\ldots,N\), all traders simultaneously submit orders and the clearing price \(p_n\) is determined. The asset's terminal value \(\tilde{v} \sim \mathcal{N}(0, \sigma_v^2)\) is revealed publicly after the final auction at \(t_N = 1\).
There are three types of participants: noise traders, an informed trader, and \(M \ge 3\) market makers.
\begin{itemize}
    \item \textbf{Noise traders} submit non-strategic market orders.
    Let \(\Delta u_n := u_n - u_{n-1}\) for \(n = 1,\ldots,N\) and \(u_0 := 0\). \(\{\Delta u_n\}_{n=1}^N\) is i.i.d.\ with \(\Delta u_n \sim \mathcal{N}(0, \sigma_u^2 \Delta t)\), and independent of \(\tilde{v}\).
    
    \item \textbf{The informed trader} observes the realization of \(\tilde{v}\) at time zero and submits market orders \(\Delta x_n := x_n - x_{n-1}\) for \(n = 1,\ldots,N\), with \(x_0 := 0\). The aggregate order flow at auction \(n\) is \(\Delta w_n := \Delta x_n + \Delta u_n\). Past clearing prices \(p_1,\ldots,p_{n-1}\) are publicly observed; since the market clearing condition \eqref{clearing} and the strict monotonicity of the demand schedules (see below) determine a one-to-one correspondence between \(p_k\) and \(\Delta w_k\), the informed trader can infer \(\Delta w_1,\ldots,\Delta w_{n-1}\). Accordingly, \(\Delta x_n\) is measurable with respect to \(\sigma(\tilde{v}, \Delta w_1, \ldots, \Delta w_{n-1})\).

    \item \textbf{Market makers} provide liquidity by submitting strictly monotone, price-dependent demand schedules \(p \mapsto \Delta y_n^m(p)\), \(n = 1,\ldots,N\). Let \(\Delta y_n^m\) denote the trade of market maker \(m \in \{1, \dots, M\}\) at time \(t_n\). Market makers observe the aggregate order flow \(\Delta w_1,\ldots,\Delta w_n\) at each auction,\footnote{Since each demand schedule \(p \mapsto \Delta y_n^m(p)\) is strictly monotone, the market clearing condition \eqref{clearing} determines a one-to-one correspondence between the price \(p_n\) and \(\Delta w_n\). Hence $\FF_n = \sigma(\Delta w_1, \ldots, \Delta w_n) = \sigma(p_1, \ldots, p_n)$, and equivalently the market maker's filtration is generated by past clearing prices.} and we define the market makers' filtration as
\begin{equation*}
\FF_n := \sigma(\Delta w_1,\ldots,\Delta w_n).
\end{equation*}
Each demand schedule may also depend on the past order flow, so that \(\Delta y_n^m\) is \(\FF_n\)-measurable.
\end{itemize}

Market clearing follows the framework of Kyle \cite{K1989}: at each time \(t_n\), the price \(p_n\) is set so that total demand equals zero,
\begin{align}
\sum_{m=1}^M \Delta y_n^m(p_n) + \Delta x_n + \Delta u_n = 0. \label{clearing}
\end{align}

\begin{definition}[Equilibrium]
\label{equilibrium1}
An equilibrium consists of trading strategies \(\{\Delta \hat{x}_n\}_{n=1}^N\) for the informed trader and \(\{\Delta \hat{y}_n^m\}_{n=1}^N\) for each market maker \(m = 1, \dots, M\), such that:
\begin{itemize}
    \item[(i)] Given \(\{\Delta \hat{y}_n^m\}_{n=1}^N\), the informed trader maximizes expected profit conditional on $\tv$:
    \begin{align}
    \{\Delta \hat{x}_n\}_{n=1}^N \in \argmax_{\{\Delta x_n\}_{n=1}^N} \mathbb{E} \left[ \sum_{n=1}^N (\tilde{v} - p_n)\, \Delta x_n \,\Big|\, \tilde{v} \right]. \label{I_objective}
    \end{align}
    \item[(ii)] Given \(\{\Delta \hat{x}_n\}_{n=1}^N\) and \(\{\Delta \hat{y}_n^{\ell}\}_{n=1}^N\) for \(\ell \ne m\), each market maker \(m\) maximizes expected profit:
    \begin{align}
    \{\Delta \hat{y}_n^m\}_{n=1}^N \in \argmax_{\{\Delta y_n^m\}_{n=1}^N} \mathbb{E} \left[ \sum_{n=1}^N (\tilde{v} - p_n)\, \Delta y_n^m \right]. \label{M_objective}
    \end{align}
\end{itemize}
Here the price process \(\{p_n\}_{n=1}^N\) is determined endogenously by \eqref{clearing}.
\end{definition}

{\color{blue}
We restrict attention to linear equilibria. We call a strategy profile \emph{linear} if,
for each $n=1,\dots,N$ and $m=1,\dots,M$, there exist coefficients $\beta_n,\gamma_n^m\in\bR$
and random variables $z_n, r_n^m\in\FF_{n-1}$ such that
\begin{align}
    \Delta x_n &= \beta_n(\tv-\bv_{n-1})\Delta t+z_n, \label{I_strategy}\\
    \Delta y_n^m &= \gamma_n^m(\bv_{n-1}-p_n)+r_n^m, \label{M_strategy}
\end{align}
where $\{\bv_n\}_{n=0}^N$ is the market makers' belief process
\begin{align}
\bv_n:=\bE[\tv|\FF_n], \qquad \bv_0=\bE[\tv]=0. \label{vn_def}
\end{align}
A \emph{linear equilibrium} is an equilibrium in the sense of Definition~\ref{equilibrium1} whose strategies
$\{\Delta\hat x_n\}$ and $\{\Delta\hat y_n^m\}$ are of the form \eqref{I_strategy}--\eqref{M_strategy}.
Linearity is thus a property of the equilibrium, not a restriction on the strategy space:
in \eqref{I_objective} and \eqref{M_objective} the optimization runs over all strategies
measurable with respect to the information available to the informed trader and to market
maker $m$, respectively. Accordingly, the proofs of Theorems~\ref{thm1} and~\ref{thm2} derive the optimality conditions for arbitrary deviations $\Delta x_n$ and $\Delta y_n^m$, obtain the restrictions they impose on the coefficients of any linear equilibrium, and show that the resulting candidate is an equilibrium.
}

From the structure in \eqref{I_strategy}, conditionally on $\FF_{n-1}$, $\tv - \bv_{n-1}$ and $\Delta w_n - z_n$ are jointly Gaussian with zero mean. By equations (13.36) and (13.37) in Liptser and Shiryaev \cite{LS2001},
\begin{align}
\Delta \bv_n &= \bE[\tv- \bv_{n-1}|\FF_n] =  \tfrac{\mathrm{Cov}(\tv - \bv_{n-1},\, \Delta w_n - z_n \mid \FF_{n-1})}{\mathrm{Var}(\Delta w_n - z_n \mid \FF_{n-1})}(\Delta w_n - z_n) \nonumber \\
&= \tfrac{\bE[(\tv - \bv_{n-1})(\beta_n(\tilde{v} -\bv_{n-1})\Delta t + \Delta u_n)|\mathcal{F}_{n-1}]}{\bE[(\beta_n(\tilde{v} -\bv_{n-1})\Delta t + \Delta u_n)^2|\mathcal{F}_{n-1}]}(\Delta w_n - z_n) 
=:\psi_n ( \Delta w_n - z_n),  \label{Delta_v}
\end{align}
where
\begin{align}
\psi_n:=\tfrac{\Sigma_{n-1}\beta_n \Delta t}{\Sigma_{n-1} (\beta_n \Delta t)^2 + \sigma_u^2 \Delta t}, \quad \Sigma_n:=\bE[(\tv-\bv_n)^2|\mathcal{F}_n]. \label{filter1}
\end{align}
Under the assumption that the exogenous variables are jointly Gaussian and the model is linear, \(\tilde{v} - \bar{v}_n\) is independent of \(\mathcal{F}_n\). Hence \(\Sigma_n = \mathbb{E}[(\tilde{v} - \bar{v}_n)^2]\) is constant, and elementary calculations using \eqref{I_strategy} and \eqref{Delta_v} give
\begin{align}
 \Sigma_n = (1-\psi_n \beta_n \Delta t) \Sigma_{n-1}, \quad \psi_n=\tfrac{\beta_n \Sigma_n}{\sigma_u^2}. \label{Sigma_psi}
\end{align} 

{\color{blue}
The clearing condition \eqref{clearing} determines the price. In solving \eqref{I_objective},
the informed trader takes the market makers' schedules \eqref{M_strategy} as given, so that
for any order $\Delta x_n$ the clearing price is
\begin{align}
p_n=\bv_{n-1} +  \tfrac{1}{\gamma^\Sigma_n} \left(\Delta x_n +\Delta u_n + r^\Sigma_n\right).
\label{clearing1}
\end{align}
In solving \eqref{M_objective}, market maker $m$ takes as given the informed trader's order
$\Delta x_n$ of the form \eqref{I_strategy} and the schedules \eqref{M_strategy} of the other
market makers, so that for any trade $\Delta y_n^m$ the clearing price is
\begin{align}
p_n=\bv_{n-1} +  \tfrac{1}{\gamma^{-m}_n} \left(\Delta y_n^m +\Delta x_n + \Delta u_n
+ r^{-m}_n \right), \label{clearing2}
\end{align}
where the belief process $\{\bv_n\}$ follows \eqref{Delta_v}--\eqref{Sigma_psi} and
\begin{align*}
\gamma^\Sigma_n:= \sum_{m=1}^M \gamma^m_n, \quad r^\Sigma_n:= \sum_{m=1}^M r^m_n, \quad
\gamma^{-m}_n:=\gamma^\Sigma_n-\gamma^m_n, \quad r^{-m}_n:=r^\Sigma_n-r^m_n.
\end{align*}
In each case the price responds to the agent's own choice variable, with the strategies of
all other agents held fixed, as required by Definition~\ref{equilibrium1}.
}

\begin{theorem}\label{thm1}
    There exists a unique linear equilibrium, and it is symmetric across market makers. That is, there exist sequences of constants \(\{  \beta_n, \gamma_n, \psi_n \}_{n=1}^N\) and \(\{  \alpha_n, \delta_n, \nu_n, \Sigma_n \}_{n=0}^N\) such that for $n=1,\,\dots,\,N$ and $m=1,\,\dots,\,M$, the unique linear equilibrium trading strategies are given by    
    \begin{align*}
        \Delta \hat{x}_n &= \beta_n(\tilde{v} - \bar{v}_{n-1})\Delta t,\\
        \Delta \hat{y}_n^m &= \gamma_n(\bar{v}_{n-1}-p_n),\\
        \Delta \bar{v}_n &= \psi_n(\Delta \hat{x}_n+\Delta u_n),
    \end{align*}    
 and the associated value functions are
 \begin{align}  
    &    \max_{\{\Delta x_k\}_{k=n+1}^N} \mathbb{E} \Big[ \sum_{k=n+1}^N (\tilde{v} - p_k)\, \Delta x_k \,\Big|\, \FF_{n}\vee \sigma(\tv) \Big] = \alpha_{n}(\tilde{v}- \bar{v}_{n})^2+\delta_{n}, \label{value1}  \\
     &   \max_{\{\Delta y_k^m\}_{k=n+1}^N} \mathbb{E} \Big[ \sum_{k=n+1}^N (\tilde{v} - p_k)\, \Delta y_k^m \,\Big|\, \FF_{n} \Big] =\nu_n, \label{value2}  
\end{align}
    where \( \Sigma_n=\bE[(\tv-\bv_n)^2]\). In particular, the sequences \(\{  \beta_n, \gamma_n, \psi_n \}_{n=1}^N\) and \(\{  \alpha_n, \delta_n,\nu_n, \Sigma_n \}_{n=0}^N\) are uniquely determined by the recursive system:
    \begin{align}
        \beta_n &= \tfrac{1-2\alpha_n\psi_n}{2\psi_n \left(\frac{M-1}{M-2}-\alpha_n\psi_n \right)\Delta t}, &    \gamma_n &= \tfrac{M-2}{M(M-1)\psi_n}\label{beta_gamma}\\
        \psi_n &= \tfrac{\beta_n\Sigma_n}{\sigma_u^2},& \Sigma_n &= (1-\psi_n\beta_n\Delta t)\Sigma_{n-1}, \label{psi_Sigma} \\
        \alpha_{n-1} &= \tfrac{1+\frac{4}{M-2}\alpha_n\psi_n}{4\psi_n \left(\frac{M-1}{M-2}-\alpha_n\psi_n \right)}, & \delta_{n-1} &= \delta_n+ \alpha_n\psi_n^2\sigma_u^2\Delta t, & & \nu_{n-1}=\nu_{n}+ \tfrac{\beta_n \Sigma_{n-1} \Delta t}{M(M-2)}, \label{alpha_delta}
    \end{align}
    with boundary conditions \(\Sigma_0=\sigma_v^2\), \(\alpha_{N} =\delta_N=\nu_N= 0\), together with the second order conditions
\begin{align}
   \tfrac{M-1}{M-2} - \alpha_n\psi_n>0 \quad \textrm{and}\quad \quad \psi_n>0. \label{SOC}
\end{align}
\end{theorem}

\begin{proof} See Subsection~\ref{proof_thm1}.
\end{proof}

In the proof, we show that the recursive system in Theorem~\ref{thm1} admits an explicit characterization in terms of an auxiliary sequence $\{q_n\}_{n=1}^N$ defined in \eqref{q_def}. For instance,
\begin{align*}
\Sigma_n = \sigma_v^2 \prod_{k=1}^n \tfrac{1}{1+q_k}, \qquad \psi_n = \sqrt{\tfrac{q_n \Sigma_n}{(1+q_n)\,\sigma_u^2\,\Delta t}},
\end{align*}
and the remaining coefficients $\alpha_n, \beta_n, \gamma_n, \delta_n, \nu_n$ are similarly explicit in $\{q_n\}$.

\begin{remark}[Perfect competition limit]
As $M \to \infty$, the equilibrium in Theorem~\ref{thm1} converges to the perfect competition equilibrium of Kyle \cite{K1985}.
\end{remark}

Next, we show that the discrete-time equilibrium in \thmref{thm1} converges uniformly on compact intervals \(t\in [0,c]\) for \(c<1\), as \( \Delta t = \frac{1}{N} \to 0 \), with convergence rate of order \(\frac{\ln{N}}{N}\) or $\frac{(\ln N)^2}{N}$.

%Next, we show that the discrete-time equilibrium in \thmref{thm1} not only converges as the number of tradings times increases (i.e., as \( \Delta t = \frac{1}{N} \to 0 \)), but also does so at a convergence rate of order \(\frac{\ln{N}}{N}\) or $\frac{(\ln N)^2}{N}$.
As a notational convention, for any \(X\in \left\{\Sigma, \psi, \alpha, \gamma, \beta, \delta,\nu \right\}\), we rewrite \(X_{N,n}\) instead of \(X_n\) to emphasize the dependence on \(N\), and define
\begin{align}\label{X_N}
X_N(t):= X_{N,\floor{Nt}} \quad \textrm{for}\quad t\in [0,1]
\end{align}
where $\lfloor x\rfloor$ denotes the greatest integer less than or equal to $x$. 

%The following result shows that the equilibrium coefficients converge uniformly on any compact interval \(t\in [0,c]\) with \(c<1\). Moreover, it establishes the convergence rate.

\begin{theorem}\label{asympthm_1}
For any \(c\in (0,1)\), there exists \(C>0\) independent of \(t\in [0,c]\) and \(N\geq 2\) such that
\begin{align*}
&\big| \Sigma_N(t)- \sigma_v^2(1-t)\big|,\,\, \big| \psi_N(t) - \tfrac{\sigma_v}{\sigma_u} \big|, \,\,\big| \alpha_N(t) - \tfrac{\sigma_u}{2\sigma_v} \big|,\,\, \big| \beta_N(t) - \tfrac{\sigma_u}{\sigma_v(1-t)} \big|,  \,\, \big| \gamma_N(t) - \tfrac{(M-2)\sigma_u}{M(M-1)\sigma_v} \big|  
 \leq C\tfrac{\ln{N}}{N},\\
 & \big| \delta_N(t)- \tfrac{\sigma_v \sigma_u}{2}(1-t)\big|,\,\, \big| \nu_N(t) - \tfrac{\sigma_v \sigma_u}{M(M-2)}(1-t) \big| \leq  C\tfrac{(\ln{N})^2}{N}.
\end{align*}
\end{theorem}

\begin{proof}
See Subsection~\ref{proof_asympthm_1}.
%\begin{align*}
%f'(x)=\tfrac{1+\frac{2}{M-2}x}{(1-\frac{2}{M-2}x)^3}>0, \quad g'(x)=\tfrac{1+\frac{M}{M-2}(x+2x^2)}{(1+x)^2 (1-\frac{M}{M-2}x)^3}>0, \quad \textrm{for} \quad x\in (0,\tfrac{M-2}{M}).
%\end{align*}
\end{proof}

\begin{remark}\label{rem_limit1}
The coefficient limits in \thmref{asympthm_1} suggest the candidate continuous-time dynamics
$d\hat x_t = \tfrac{\sigma_u}{\sigma_v(1-t)}(\tv - \bv_t)\,dt$, $d\hat y_t^m = -\tfrac{1}{M}\,dw_t$, $d\bv_t = \tfrac{\sigma_v}{\sigma_u}\,dw_t$.
These are made precise in \thmref{conti_thm2}; the rigorous process-level convergence is established in Section~\ref{sec:convergence}.
\end{remark}

\subsection{Noise-Observable Case}
In this subsection, we consider the case where the informed trader observes noise trades. The informed trader's information at time \(n\) is then $\FF_{n-1}\vee \sigma(\tv, \Delta u_{n})$.

{\color{blue}
As in the previous subsection, we restrict attention to linear equilibria, where a strategy
profile is now called linear if, for each $n=1,\dots,N$ and $m=1,\dots,M$, there exist
coefficients $\beta_n$, $\gamma_n^m$, $\rho_n\in\mathbb{R}$ and random variables
$z_n$, $r_n^m\in \FF_{n-1}$ such that
\begin{align}
    \Delta x_n &= \beta_n(\tilde{v} -\bv_{n-1})\Delta t - \rho_n\Delta u_n+z_n, \label{I_strategy2}\\
    \Delta y_n^m &= \gamma_n^m( \bv_{n-1}-p_n)+r_n^m, \label{M_strategy2}
\end{align}
where the process $\{\bv_n\}_{n=0}^{N}$ is defined by \eqref{vn_def}, and a linear equilibrium
is defined accordingly.} By the same argument as in \eqref{Delta_v}, with $\Sigma_n=\mathbb{E}[(\tilde{v} - \bar{v}_n)^2|\mathcal{F}_n]$, the belief update rule is given by
\begin{equation}
\begin{split}\label{Delta_v2}
    \Delta \bar{v}_n &= \tfrac{\bE[(\tv - \bv_{n-1})(\beta_n(\tilde{v} -\bv_{n-1})\Delta t + (1-\rho_n) \Delta u_n)|\mathcal{F}_{n-1}]}{\bE[(\beta_n(\tilde{v} -\bv_{n-1})\Delta t + (1-\rho_n)\Delta u_n)^2|\mathcal{F}_{n-1}]}(\Delta w_n - z_n) =: \psi_n(\Delta w_n - z_n), \\
 \textrm{where} \quad & \psi_n :=\tfrac{\Sigma_{n-1}\beta_n \Delta t}{\Sigma_{n-1} (\beta_n \Delta t)^2 + \sigma_u^2 (1-\rho_n)^2 \Delta t}.
\end{split}
\end{equation}
As in the baseline case, $\tilde{v} - \bar{v}_n$ is independent of $\mathcal{F}_n$ and $\Sigma_n$ is constant. Then, elementary computations using \eqref{I_strategy2} and \eqref{Delta_v2} yield
\begin{align}
 \Sigma_n = (1-\psi_n \beta_n \Delta t) \Sigma_{n-1}, \quad \psi_n=\tfrac{\beta_n \Sigma_n}{\sigma_u^2(1-\rho_n)^2}. \label{Sigma_psi2}
\end{align} 

{\color{blue}
The clearing prices \eqref{clearing1}--\eqref{clearing2} remain valid, with the informed trader's order now of the form \eqref{I_strategy2}.
}
%The clearing condition \eqref{clearing} with strategies \eqref{I_strategy2} and \eqref{M_strategy2} determines the price. In solving \eqref{I_objective}, the informed trader perceives the price as \eqref{clearing1}, whereas in solving \eqref{M_objective}, market maker $m$ perceives it as \eqref{clearing2}.

\begin{theorem}\label{thm2}
    There exists a unique linear equilibrium, and it is symmetric across market makers: there exist sequences of constants \(\{  \beta_n, \gamma_n, \rho_n, \psi_n \}_{n=1}^N\) and \(\{  \alpha_n, \delta_n,\eta_n,\xi_n, \nu_n, \Sigma_n \}_{n=0}^N\) such that for $n=1,\,\dots,\,N$ and $m=1,\,\dots,\,M$, the unique linear equilibrium trading strategies are given by
    \begin{align*}
        \Delta \hat{x}_n &= \beta_n(\tilde{v} - \bar{v}_{n-1})\Delta t - \rho_n\Delta u_n,\\
        \Delta \hat{y}_n^m &= \gamma_n(\bar{v}_{n-1}-p_n),\\
        \Delta \bar{v}_n &= \psi_n(\Delta \hat{x}_n+\Delta u_n),
    \end{align*}    
 and the associated value functions are
 \begin{align}  
      &  \max_{\{\Delta x_k\}_{k=n+1}^N} \mathbb{E} \Big[ \sum_{k=n+1}^N (\tilde{v} - p_k)\, \Delta x_k \,\Big|\, \FF_{n}\vee \sigma(\tv, \Delta u_{n+1}) \Big] \nonumber\\
     &\quad = \alpha_{n}(\tilde{v}- \bar{v}_{n})^2+\eta_{n}(\tilde{v} - \bar{v}_n)\Delta u_{n+1}+\xi_{n}\Delta u_{n+1}^2+\delta_{n}, \label{value_I2}  \\
      &  \max_{\{\Delta y_k^m\}_{k=n+1}^N} \mathbb{E} \Big[ \sum_{k=n+1}^N (\tilde{v} - p_k)\, \Delta y_k^m \,\Big|\, \FF_{n} \Big] = \nu_{n},\notag %\label{value_M2}  
\end{align}
    where \( \Sigma_n=\bE[(\tv-\bv_n)^2|\mathcal{F}_n]\). In particular, the sequences \(\{  \beta_n, \gamma_n,\rho_n, \psi_n \}_{n=1}^N\) and \(\{  \alpha_n, \delta_n,\eta_n,\xi_n, \nu_n, \Sigma_n \}_{n=0}^N\) are uniquely determined by the recursive system:
    \begin{align}
        \beta_n &= \tfrac{1-2\alpha_n\psi_n}{2\psi_n \left(\frac{M-1}{M-2}-\alpha_n\psi_n \right)\Delta t}, &    \gamma_n &= \tfrac{M-2}{M(M-1)\psi_n}\label{beta_gamma2}\\
        \psi_n &= \tfrac{\beta_n\Sigma_n}{\sigma_u^2(1-\rho_n)^2},& \Sigma_n &= (1-\psi_n\beta_n\Delta t)\Sigma_{n-1}, \label{psi_Sigma2} \\
        \alpha_{n-1} &= \tfrac{1+\frac{4}{M-2}\alpha_n\psi_n}{4\psi_n \left(\frac{M-1}{M-2}-\alpha_n\psi_n \right)}, & \delta_{n-1} &= \delta_n+ \xi_n\sigma_u^2\Delta t, \label{alpha_delta2}\\
        \eta_{n-1} &= -\tfrac{\frac{M-1}{M-2}+\frac{2}{M-2}\alpha_n\psi_n}{2\left(\frac{M-1}{M-2}-\alpha_n\psi_n\right)},& \xi_{n-1} &= \tfrac{\left(\frac{M-1}{M-2}\right)^2\psi_n}{4\left(\frac{M-1}{M-2} - \alpha_n\psi_n\right)},\label{eta_xi}\\
        \nu_{n-1} &= \nu_n +\tfrac{\beta_n\Sigma_{n-1}\Delta t}{M(M-2)},& 
        \rho_n &= \tfrac{\frac{M-1}{M-2} - 2\alpha_n\psi_n}{2\left(\frac{M-1}{M-2} - \alpha_n\psi_n\right)},\label{nu_rho}
    \end{align}
    with boundary conditions \(\Sigma_0=\sigma_v^2\), \(\alpha_{N} =\eta_N=\xi_N=\delta_N=\nu_N= 0\), and the second order conditions
\begin{align}
   \tfrac{M-1}{M-2} - \alpha_n\psi_n>0 \quad \textrm{and}\quad \quad \psi_n>0. \label{SOC2}
\end{align}
\end{theorem}
\begin{proof}
See Subsection~\ref{proof_thm2}.  
\end{proof}

In the proof, we show that the recursive system in Theorem~\ref{thm2} admits an explicit characterization in terms of an auxiliary sequence $\{q_n\}_{n=1}^N$ defined in \eqref{q_def2}. For instance,
\begin{align*}
\Sigma_n = \sigma_v^2 \prod_{k=1}^n \tfrac{1}{1+q_k}, \qquad \psi_n = \tfrac{M}{M-1}\sqrt{\tfrac{q_n(1+q_n)\,\Sigma_n}{\sigma_u^2\,\Delta t}},
\end{align*}
and the remaining coefficients $\alpha_n, \beta_n, \gamma_n, \delta_n, \eta_n, \xi_n, \nu_n, \rho_n$ are similarly explicit in $\{q_n\}$.

\begin{remark}
As $M \to \infty$, the equilibrium converges to the perfect competition equilibrium in Yu \cite{Y1999}, who allows the informed trader to observe a signal correlated with noise; our framework corresponds to the special case with correlation equal to one (full observability).
\end{remark}

As in the previous case, we establish convergence as \(\Delta t = \frac{1}{N}\to 0\), together with explicit convergence rates. As before, we define \eqref{X_N} for each \( X \in \left\{\Sigma, \psi, \alpha, \gamma, \beta, \eta, \xi, \delta, \nu, \rho \right\} \).

%As in the previous case, we investigate the convergence of the discrete-time equilibrium in \thmref{thm2} as the number of trading times increases (i.e., as \(\Delta t = \frac{1}{N}\to 0\)).
%As before, we write \( X_{N,n} \) in pleace of \( X_n \) for each \( X \in \left\{\Sigma, \psi, \alpha, \gamma, \beta, \eta, \xi, \delta, \nu, \rho \right\} \) to emphasize the dependence on \( N \), and define
%\begin{align}
%    X_N(t) := X_{N,\lfloor Nt \rfloor} \quad \text{for} \quad t \in [0,1).
%\end{align}
    
%The following result shows that the equilibrium coefficients converge uniformly on any compact interval \(t\in [0,c]\) with \(c<1\). Moreover, it establishes the convergence rate.

\begin{theorem}\label{asympthm_2}
    For any \(c\in (0,1)\), there exists \(C>0\) independent of \(t\in [0,c]\) and \(N\geq 2\) such that
    \begin{align*}
       & \left|\eta_N(t)+1\right|,\,\,\left|\rho_N(t)-\tfrac{1}{M}\right|
        \leq C\tfrac{1}{N},\\
                &\big| \Sigma_N(t)- \sigma_v^2(1-t)\big|,\,\, \big| \psi_N(t) - \tfrac{\sigma_vM}{\sigma_u(M-1)} \big|, \,\,\big| \alpha_N(t) - \tfrac{\sigma_u(M-1)}{2\sigma_vM} \big|,\,\, \\
        &\quad\big|\beta_N(t) - \tfrac{\sigma_u(M-1)}{\sigma_vM(1-t)} \big|,  \,\, \big| \gamma_N(t) - \tfrac{(M-2)\sigma_u}{M^2\sigma_v} \big|,\,\,\big|\xi_N(t)-\tfrac{\sigma_v(M-1)}{2\sigma_u(M-2)}\big|
        \leq C\tfrac{\ln{N}}{N},\\
           &     \big| \delta_N(t)-  \tfrac{\sigma_v\sigma_u(M-1)}{2(M-2)}(1-t)\big|,\,\, \big| \nu_N(t) - \tfrac{(M-1)\sigma_v\sigma_u}{M^2(M-2)}(1-t)\big| \leq  C\tfrac{(\ln{N})^2}{N}.
    \end{align*}
\end{theorem}

\begin{proof}
See Subsection~\ref{proof_asympthm_2}.
\end{proof}

\begin{remark}\label{rem_limit2}
The coefficient limits in \thmref{asympthm_2} suggest the candidate continuous-time dynamics
$d\hat x_t = \tfrac{(M-1)\sigma_u}{M\sigma_v(1-t)}(\tv - \bv_t)\,dt - \tfrac{1}{M}\,du_t$, $d\hat y_t^m = -\tfrac{1}{M}\,dw_t$, $d\bv_t = \tfrac{M\sigma_v}{(M-1)\sigma_u}\,dw_t$.
These are made precise in \thmref{conti_thm1}; the rigorous process-level convergence is established in Section~\ref{sec:convergence}. In particular, the $-\tfrac{1}{M}\,du_t$ term shows that the limiting informed trader's strategy has a Brownian component, motivating the form \eqref{conti_x}.
\end{remark}

\section{Continuous-time model}

\subsection{Model Construction}\label{conti_heuristics}

In the previous section, we analyzed the limiting behavior of discrete-time equilibria as trading frequency increases. Here, we take a complementary approach: instead of passing to the limit, we directly formulate a continuous-time equilibrium model using stochastic tools. Our aim is to construct a mathematically well-posed model that retains the core economic insights from the discrete-time setting.

In Kyle--Back models with perfect competition, the equilibrium price coincides with the market makers’ conditional expectation of the asset’s liquidation value, \(p_n=\bE[\tv| \FF_n]\). This yields price dynamics \(\Delta p_n = \lambda_n \Delta w_n\), with natural continuous-time analogue \(dp_t = \lambda_t dw_t\).

In contrast, under imperfect competition, a difficulty arises in defining the price process. {\color{blue} Consider a linear strategy profile of the form \eqref{I_strategy}--\eqref{M_strategy} or \eqref{I_strategy2}--\eqref{M_strategy2}. The clearing condition \eqref{clearing} yields the price}
\begin{align}
p_n = \bv_{n-1} + \tfrac{1}{\gamma_n^\Sigma}{\color{blue}\big(\Delta w_n + r_n^\Sigma\big)} \label{perceived_I}
\end{align}
{\color{blue}faced by the informed trader} (cf.\ \eqref{clearing1}), whereas market maker $m$ faces
\begin{align}
p_n = \bv_{n-1} + \tfrac{1}{{\color{blue}\gamma_n^{-m}}}{\color{blue}\big(\Delta y_n^m + \Delta w_n + r_n^{-m}\big)} \label{perceived_M}
\end{align}
(cf.\ \eqref{clearing2}). A direct continuous-time analogue of \eqref{perceived_I} is \(p_t = \bv_{t-} + \tfrac{1}{\gamma^\Sigma(t)}dw_t\), which is ill posed.\footnote{One might be tempted to impose \(p_t=\bv_t\), expecting the absence of jump trades. However, such a specification fails to capture the effects of imperfect competition and collapses to the same equilibrium as Kyle \cite{K1985}. {\color{blue}See Remark~\ref{rem:cov_limits}.}} As emphasized by Bondarenko \cite{B2001}, this is the key obstacle to formulating a well-posed price process under imperfect competition.

To overcome this, we substitute the {\color{blue}prices \eqref{perceived_I}--\eqref{perceived_M}} directly into the discrete-time objectives and identify the resulting expressions as the basis for continuous-time formulations. {\color{blue}In parallel with the drift term $\beta_n(\tv-\bv_{n-1})\Delta t$, we take the intercepts to be of order $\Delta t$, namely $z_n = z(t_n)\Delta t$ and $r_n^m = r^m(t_n)\Delta t$ for processes $z$ and $r^m$, and write $\gamma_n^m=\gamma^m(t_n)$ and $\psi_n=\psi(t_n)$, so that $\gamma^\Sigma_n=\gamma^\Sigma(t_n)$ and $\gamma^{-m}_n=\gamma^{-m}(t_n)$ with $\gamma^\Sigma(t):=\sum_{m=1}^M\gamma^m(t)$ and $\gamma^{-m}(t):=\gamma^\Sigma(t)-\gamma^m(t)$.} Substituting \eqref{perceived_I} into the informed trader’s objective \eqref{I_objective} yields the discrete wealth identity
\begin{align}
\sum_{n=1}^N (\tv - p_n)\,\Delta x_n = \sum_{n=1}^N (\tv - \bv_{n-1})\,\Delta x_n - \sum_{n=1}^N\tfrac{1}{\gamma_n^\Sigma}\,\Delta x_n\,\Delta w_n  {\color{blue}- \Delta t \sum_{n=1}^N \tfrac{r^\Sigma(t_n)}{\gamma^\Sigma_n}\,\Delta x_n}. \label{wealth_I_disc}
\end{align}
{\color{blue}The last sum approximates the stochastic integral $\int_0^1 \tfrac{r^\Sigma(t)}{\gamma^\Sigma(t)}\,dx_t$, so the last term is of order $\Delta t$ and vanishes as $\Delta t\to 0$. Likewise, the belief update \eqref{Delta_v} reads $\Delta \bv_n = \psi_n(\Delta w_n - z(t_n)\Delta t)$, whose continuous-time counterpart is $d\bv_t = \psi(t)(dw_t - z(t)\,dt)$.}
This motivates the continuous-time informed trader's objective
\begin{align}
\bE\Big[\int_0^1 (\tv - \bv_{t-})\,dx_t - \tfrac{1}{\gamma^\Sigma(t)}\,d[x,w]_t \,\Big|\, \tv\Big]. \label{wealth_I}
\end{align}
Similarly, substituting \eqref{perceived_M} into the market maker’s objective \eqref{M_objective} yields
\begin{align}
\sum_{n=1}^N (\tv - p_n)\,\Delta y_n^m = \sum_{n=1}^N (\tv - \bv_{n-1})\,\Delta y_n^m - \sum_{n=1}^N\tfrac{1}{ \gamma_n^{-m}}\,\Delta y_n^m\,(\Delta y_n^m + \Delta w_n) {\color{blue}- \Delta t\sum_{n=1}^N \tfrac{r^{-m}(t_n)}{\gamma^{-m}_n}\,\Delta y_n^m},\label{wealth_M_disc}
\end{align}
{\color{blue}where the last term again vanishes as $\Delta t\to 0$.} This motivates the continuous-time market maker objective
\begin{align}
\bE\Big[\int_0^1 (\tv - \bv_{t-})\,dy_t^m - \tfrac{1}{ \gamma^{-m}(t)}\,d[y^m, y^m + w]_t\Big]. \label{wealth_M}
\end{align}
The key feature of this formulation is that both objectives are expressed in terms of the belief process $\bv_t$ and quadratic covariations, bypassing the ill-posed price process entirely. {\color{blue}In particular, the intercepts $z$ and $r^m$ do not appear in \eqref{wealth_I} and \eqref{wealth_M}: they enter only through the belief process (via $z$) and through the market makers' trades (via $r^m$), as described next.} The rigorous justification---namely that the discrete-time equilibrium processes and the associated quadratic covariations in \eqref{wealth_I_disc}--\eqref{wealth_M_disc} converge to their continuous-time equilibrium counterparts---is provided in Section~\ref{sec:convergence}.

{\color{blue}Finally, we identify the trades generated by the market makers' schedules. Substituting \eqref{perceived_M} into \eqref{M_strategy} gives
\begin{align*}
\Delta y_n^m = -\tfrac{\gamma_n^m}{\gamma_n^{-m}}\big(\Delta y_n^m + \Delta w_n + r_n^{-m}\big) + r_n^m,
\end{align*}
and solving for $\Delta y_n^m$ yields
\begin{align}
\Delta y_n^m = -\tfrac{\gamma_n^m}{\gamma_n^\Sigma}\big(\Delta w_n + r_n^\Sigma\big) + r_n^m, \qquad \sum_{m=1}^M \Delta y_n^m = -\Delta w_n. \label{disc_y}
\end{align}
That is, the clearing condition \eqref{clearing} determines each market maker's trade from the schedules and the aggregate order flow, without reference to the price. With $r_n^m = r^m(t_n)\Delta t$, this motivates the continuous-time trade process
\begin{align}
dy_t^m = -\tfrac{\gamma^m(t)}{\gamma^\Sigma(t)}\big(dw_t + r^\Sigma(t)\,dt\big) + r^m(t)\,dt, \qquad m=1,\dots,M, \label{conti_y}
\end{align}
generated by the schedules with slopes $\gamma^m$ and intercepts $r^m$. By construction, $\sum_{m=1}^M dy^m_t = -dw_t$ for every schedule profile. Conversely, trade processes $dy^m_t=\kappa^m(t)\,dw_t+a^m(t)\,dt$, $m=1,\dots,M$, are of the form \eqref{conti_y} for some schedule profile if and only if $\sum_{m=1}^M\kappa^m=-1$ and $\sum_{m=1}^M a^m=0$; the schedule profiles generating them are exactly those with $\gamma^m=-\kappa^m\gamma^\Sigma$ and $r^m=a^m+\tfrac{\gamma^m}{\gamma^\Sigma}C$, where $\gamma^\Sigma\neq 0$ and $C$ are arbitrary. As in the discrete-time model, the market makers' strategies are therefore their schedules: these determine both the trades, through \eqref{conti_y}, and the price impacts $1/\gamma^\Sigma$ and $1/\gamma^{-m}$ in \eqref{perceived_I}--\eqref{perceived_M}, whereas the trades alone determine neither the slopes nor the price impacts.}

Based on the wealth representations \eqref{wealth_I} and \eqref{wealth_M} and the {\color{blue}trade processes \eqref{conti_y}}, the next subsection defines the continuous-time equilibrium and presents an explicit solution.

\subsection{Equilibrium Construction}

Let \(\{u_t\}_{t\in [0,1]}\) be a Brownian motion with zero drift and volatility \(\sigma_u>0\). 
The asset's liquidation value \(\tv\sim \mathcal{N}(0, \sigma_v^2)\) is independent of \(\{u_t\}_{t\in [0,1]}\). As in the discrete-time model, there are three types of participants: noise traders, an informed trader, and \(M \ge 3\) market makers. For \(t\in [0,1]\), let \(u_t\) and \(x_t\) denote the cumulative orders of the noise traders and the informed trader, respectively, so that the aggregate order flow $w_t = x_t+u_t$ is publicly observable. The market makers' filtration is
\begin{align*}
\FF_t^M := \sigma\!\left(\{w_s: 0\leq s\le t\}\right). %\label{FM_conti}
\end{align*}
The informed trader observes $\tv$ at $t=0$ and the noise process up to but not including $t$, i.e.
\begin{align}
\FF_t^I := \sigma\!\left(\tv, \{u_s:  0\leq s<t\}\right) 
          = \sigma\!\left(\tv, \{u_s: 0 \leq s\le t\}\right), \label{FI_def}
\end{align}
where the second equality follows from the continuity of Brownian paths. 

{\color{blue}
As in the discrete-time model, we restrict attention to linear equilibria. We call a strategy profile {\it linear} if there exist $\{\FF^M_t\}$-predictable processes $\beta$, $\rho$, $z$, and $\gamma^m$, $r^m$ for $m=1,\dots,M$, such that the informed trader's trade process satisfies (cf.\ \eqref{I_strategy2} and Remark~\ref{rem_limit2})
\begin{align}
dx_t = \beta(t)\big(\tv - \bv^{\,x+u}_{t-}\big)\,dt - \rho(t)\,du_t + z(t)\,dt, \qquad x_0 = 0, \label{conti_x}
\end{align}
and market maker $m$ posts the linear demand schedule with slope $\gamma^m(t)$ and intercept $r^m(t)$ (cf.\ \eqref{M_strategy}), so that the market makers' trade processes are given by \eqref{conti_y}. Here $\bv^{\,w}$ denotes the belief process that the market makers assign to an order flow $w$ through a {\it linear belief rule}: given an $\{\FF^M_t\}$-predictable process $\psi$,
\begin{align}
d\bv^{\,w}_t = \psi(t)\big(dw_t - z(t)\,dt\big), \qquad \bv^{\,w}_0 = 0 \label{bv_SDE}
\end{align}
(cf.\ \eqref{Delta_v}). The rule is applied to whatever order flow the market makers observe, in particular to the order flow $x+u$ generated by a deviation $x$ of the informed trader; this is the belief process entering the objective \eqref{wealth_I}. Thus, given $\Theta:=(\beta,\rho,z;\{\gamma^m,r^m\}_{m=1}^M)$ and $\psi$, the pair $(x,\bv^{\,x+u})$ is determined by the system \eqref{conti_x}--\eqref{bv_SDE}, and the trades $y^1,\dots,y^M$ by \eqref{conti_y}. Here and below we consider only profiles and belief rules for which \eqref{conti_x}--\eqref{bv_SDE} admits a unique solution $x$ that is continuous on $[0,1]$; for the coefficients in Theorems~\ref{conti_thm1}(1) and~\ref{conti_thm2}(1) this solution is given explicitly by \eqref{x_explicit}.

Recall $\gamma^\Sigma=\sum_{m=1}^M \gamma^m$ and $\gamma^{-m}=\gamma^\Sigma-\gamma^m$ from Subsection~\ref{conti_heuristics}, write $r^\Sigma:=\sum_{m=1}^M r^m$, and assume $\rho\neq 1$, $\gamma^\Sigma\neq 0$, $\gamma^{-m}\neq 0$; the integrability conditions we impose are stated after Definition~\ref{def_conti1}.\footnote{Since $\{\FF^M_t\}$ is generated by the aggregate order flow, a predictable process is a predictable functional of the order-flow path, which the market makers evaluate along the order flow they observe. In Theorem~\ref{conti_thm1}(1) the coefficients other than the intercepts are deterministic: $\beta$ is locally integrable on $[0,1)$, and the remaining coefficients, including the intercepts, are bounded.}

Whether $\bv^{\,x+u}$ coincides with the market makers' conditional expectation of $\tv$ is a condition on $\psi$, not part of the rule. When $\beta,\rho,z$ and $\psi$ are deterministic, $(\tv, x+u)$ is Gaussian, and the Kalman--Bucy filter shows that $\bv^{\,x+u}_t=\bE[\tv\,|\,\FF^M_t]$ for all $t\in[0,1]$ if and only if
\begin{align}
\psi(t) = \tfrac{\beta(t)\Sigma(t)}{\sigma_u^2(1-\rho(t))^2}, \qquad \Sigma'(t) = -\psi(t)\beta(t)\Sigma(t), \qquad \Sigma(0)=\sigma_v^2, \label{psi_Sigma_ODE}
\end{align}
in which case $\Sigma(t)=\bE[(\tv-\bv^{\,x+u}_t)^2]$ (cf.\ \eqref{Delta_v2}--\eqref{Sigma_psi2}).}

Following Back \cite{B1992}, we assume all trading strategies are semimartingales with suitable integrability conditions, which rules out doubling strategies.

\begin{definition}[Admissible strategies]
Let \(\mathcal{S}^I\) denote the set of c\'adl\'ag semimartingales adapted to \(\{\mathcal{F}^I_t\}_{t\in [0,1]}\). For $x\in \mathcal{S}^I$, let \(\mathcal{S}^M(x)\) denote the set of c\'adl\'ag semimartingales adapted to \(\{\mathcal{F}^M_t\}_{t\in [0,1]}:= \sigma\big(\{x_s+u_s: 0\leq s \leq t\}\big)\).

(i) The informed trader's admissible strategy set is defined by
\begin{align*}
\mathcal{A}^I := \bigg\{ \{x_t\}_{t\in [0,1]}\in \mathcal{S}^I: \bE\Big[\int_0^1 x_t^2 dt \Big| \tv \Big]<\infty \textrm{   a.s.} \bigg\}.
\end{align*}

(ii) Given a strategy \(\{x_t\}_{t\in[0,1]}\) of the informed trader, the admissible set for market makers is
\begin{align*}
\mathcal{A}^M (x) := \bigg\{ \{y_t\}_{t\in [0,1]}\in \mathcal{S}^M(x): \bE\Big[\int_0^1 y_t^2 dt  \Big]<\infty\bigg\}.
\end{align*}
\end{definition}

{\color{blue}We are now ready to define the continuous-time linear equilibrium. The definition parallels Definition~2.1 and the linear class \eqref{I_strategy}--\eqref{M_strategy}: the equilibrium objects are a linear strategy profile and a linear belief rule, together with the trade and belief processes they generate, and the conditions are market clearing and the optimality of each agent's trade among all admissible trade processes. The objectives are those in \eqref{wealth_I} and \eqref{wealth_M}.}

{\color{blue}
\begin{definition}[Continuous-time linear equilibrium]\label{def_conti1}
Let $\hat\Theta=(\hat\beta,\hat\rho,\hat z;\{\hat\gamma^m,\hat r^m\}_{m=1}^M)$ be a linear strategy profile and $\hat\psi$ a linear belief rule, let $\hat x$ be the informed trader's trade process generated through \eqref{conti_x}--\eqref{bv_SDE}, set $\hat w:=\hat x+u$ and $\bv:=\bv^{\,\hat w}$, and let $\hat y^1,\dots,\hat y^M$ be trade processes of the market makers. Then $(\hat\Theta,\hat\psi)$ together with $\hat y^1,\dots,\hat y^M$ constitutes a {\it continuous-time linear equilibrium} if $\hat x\in\mathcal A^I$, $\hat y^m\in\mathcal A^M(\hat x)$ for all $m$, and the following conditions hold.
\begin{itemize}
\item[(i)] (Market clearing) The trade processes $\hat y^1,\dots,\hat y^M$ are those generated by the schedules $\{(\hat\gamma^m,\hat r^m)\}_{m=1}^M$ under the clearing condition, i.e., \eqref{conti_y} holds with $(\hat\gamma^m,\hat r^m)$ and $\hat w$; in particular $\hat x_t+u_t+\sum_{m=1}^M\hat y^m_t=0$.
\item[(ii)] (Informed trader's optimality) Given the market makers' schedules and belief rule, the strategy \(\hat x\) maximizes the informed trader's expected wealth:
\begin{align}
\hat x \in \argmax_{x \in \mathcal{A}^I} \bE \Big[ \int_0^1  (\tv-\bv^{\,w}_{t-})dx_t - \tfrac{1}{\hat\gamma^\Sigma(t)} d[x,w]_t \, \Big| \, \tv \Big], \qquad w:=x+u, \label{I_objective_conti}
\end{align}
where $\bv^{\,w}$ is the belief process that the rule $(\hat\psi,\hat z)$ assigns to the order flow $w$ through \eqref{bv_SDE}, and the $\{\FF^M_t\}$-predictable functionals $\hat\gamma^\Sigma$, $\hat\psi$ and $\hat z$ are evaluated along $w$.
\item[(iii)] (Market makers' optimality) Given the informed trader's strategy $\hat x$ and the schedules of the other market makers, for each $m$ the trade \(\hat y^m\) maximizes market maker \(m\)'s expected wealth:
\begin{align*}
\hat y^m \in \argmax_{y\in \mathcal{A}^M(\hat x)} \bE \Big[ \int_0^1(\tv-\bv_{t-})dy_t - \tfrac{1}{\hat\gamma^{-m}(t)} d[y, y+\hat w]_t  \Big].
\end{align*}
\end{itemize}
\end{definition}
}

{\color{blue}Several comments are in order. 
The rationality of the market makers' beliefs is not imposed; in both models it is a consequence of the market makers' optimization. In the discrete-time model this is automatic, since the objective \eqref{M_objective} involves $\tv$ only through $\bE[\tv|\FF_n]$ and \eqref{vn_def} is a definition. In the continuous-time model the objectives are written in terms of the belief rule $\hat\psi$, which is a primitive, and \thmref{conti_thm1}(2)(a) shows that (iii) forces $\bv_t=\bE[\tv\,|\,\FF^M_t]$: if the rule differed from the conditional expectation, finite-variation trades against the discrepancy would earn unbounded expected profits at no quadratic cost. For deterministic $\hat\beta,\hat\rho,\hat z$ and $\hat\psi$ it follows that $\hat\psi$ satisfies \eqref{psi_Sigma_ODE}, so that $\hat\psi$ and the conditional variance $\Sigma$ are determined by $(\hat\beta,\hat\rho)$. 

Condition (i) is the continuous-time counterpart of \eqref{clearing}: it ties the trades to the schedules and in particular enforces market clearing, since $\sum_{m=1}^M d\hat y^m_t=-d\hat w_t$ for every schedule profile. For instance, in Theorem~\ref{conti_thm1}(1) the intercepts $r^1=c$, $r^2=-c$ and $r^m=0$ for $m\ge3$ give the trades $d\hat y^1_t=-\tfrac{1}{M}d\hat w_t+c\,dt$, $d\hat y^2_t=-\tfrac{1}{M}d\hat w_t-c\,dt$ and $d\hat y^m_t=-\tfrac{1}{M}d\hat w_t$ for $m\ge3$, whereas trades with a common drift $c\,dt$ for all $m$ do not clear and are excluded by (i).

As in Definition~2.1(ii), condition (iii) is stated in terms of market maker $m$'s trade rather than its schedule: given the other market makers' schedules, the price impact $1/\hat\gamma^{-m}$ faced by market maker $m$ is fixed, and its own schedule matters only through the trade it generates, which is specified by (i). Accordingly, market maker $m$'s slope $\hat\gamma^m$ is pinned down by matching the trade in (i) with the maximizers in (iii), exactly as the optimal trade is matched with the schedule \eqref{M_strategy} in the proof of Theorem~\ref{thm1}.

Finally, we state the integrability conditions. Throughout, for $(\hat\Theta,\hat\psi)$ and the associated processes as in Definition~\ref{def_conti1}, we assume that $\hat\psi$, $\hat\rho$, $\hat\gamma^m$ and the intercepts $\hat z$, $\hat r^m$ are bounded; that the objectives in (ii) and (iii) are well defined, with values in $[-\infty,\infty)$, for all admissible strategies, and are finite at $\hat x$, at $\hat y^m$ and at every stochastic integral of a bounded $\{\FF^M_t\}$-predictable process with respect to $\hat w$; and that such stochastic integrals belong to $\mathcal A^M(\hat x)$. These conditions make the maximizations in (ii) and (iii) meaningful and are used in the proof of Theorem~\ref{conti_thm1}(2).

\smallskip

The next result provides an explicit family of equilibria, including coefficients, strategies, and expected profits, and shows that in every continuous-time linear equilibrium the market makers' beliefs are rational and their slopes are symmetric and determined by the belief coefficient $\hat\psi$.

\begin{theorem}\label{conti_thm1}
\noindent (1) Equilibria in the sense of Definition~\ref{def_conti1} exist. Specifically, define
\begin{equation}\label{conti_eq1}
\begin{split}
\beta(t)&:=\tfrac{(M-1)\sigma_u}{M \sigma_v (1-t)},\qquad \rho(t)=\rho:=\tfrac{1}{M},\qquad z(t):=0,\qquad \psi(t)=\psi:=\tfrac{ M\sigma_v}{ (M-1)\sigma_u}, \\
\Sigma(t)&:= \sigma_v^2 (1-t), \qquad \gamma^m(t)=\gamma^m:=\tfrac{ (M-2)\sigma_u}{M^2 \sigma_v}\quad\textrm{for }m=1,\dots,M,
\end{split}
\end{equation}
let $r^1,\dots,r^M$ be arbitrary bounded $\{\FF^M_t\}$-predictable processes, let $\hat x$ be the informed trader's trade process generated through \eqref{conti_x}--\eqref{bv_SDE} with these coefficients, set $\hat w:=\hat x+u$, and define
\begin{align}
\hat y^m_t=-\tfrac{1}{M}\hat w_t+\int_0^t\big(r^m(s)-\tfrac{1}{M}r^\Sigma(s)\big)ds,\qquad m=1,\dots,M. \label{y_family}
\end{align}
Then the linear strategy profile $(\beta,\rho,z;\{\gamma^m,r^m\}_{m=1}^M)$ together with the belief rule $\psi$ and the trades $\hat y^1,\dots,\hat y^M$ constitutes a continuous-time linear equilibrium. The belief process is $\bv_t=\psi\,\hat w_t$ with $\Sigma(t)=\bE[(\tv-\bv_t)^2]$, the informed trader's strategy is
\begin{align}
\hat x_t &=  \begin{cases}
\tfrac{1}{\psi}\tv \, t + \tfrac{\sigma_v}{\psi \sigma_u} (1-t) \int_0^t \tfrac{1}{1-s}du_s - u_t, & t\in [0,1),\\
\tfrac{1}{\psi}\tv - u_1 , & t=1,
\end{cases} \label{x_explicit}
\end{align}
and the ex-ante expected profits of the informed trader and of each market maker are
\begin{align}
\Pi^I = \tfrac{(M-1)^2}{M(M-2)} \sigma_v \sigma_u, \qquad \Pi^M=\tfrac{(M-1)}{M^2(M-2)}\sigma_v\sigma_u.\label{Pi}
\end{align}
The processes $\bv$ and $\hat x$ and the profits $\Pi^I,\Pi^M$ do not depend on $r^1,\dots,r^M$. The trades $\hat y^1,\dots,\hat y^M$ coincide if and only if the intercepts are common, i.e., $r^m=\tfrac{1}{M}r^\Sigma$ for all $m$ $dt\otimes d\PP$-a.e., in which case $\hat y^m_t=-\tfrac{1}{M}\hat w_t$ for all $m$.

\smallskip

\noindent (2) Let $(\hat\Theta,\hat\psi)$ be any continuous-time linear equilibrium, with $\hat\Theta=(\hat\beta,\hat\rho,\hat z;\{\hat\gamma^m,\hat r^m\}_{m=1}^M)$ and associated processes $\hat x$, $\hat w=\hat x+u$, $\bv=\bv^{\,\hat w}$ and $\hat y^1,\dots,\hat y^M$. Then the following hold.
\begin{itemize}
\item[(a)] The market makers' beliefs are rational and fully revealing at the terminal time: \\
$\bv_t=\bE[\tv\,|\,\FF^M_t]$ for all $t\in[0,1]$, and $\bv_1=\tv$ almost surely.
\item[(b)] The market makers' slopes are symmetric and determined by $\hat\psi$: $\hat\psi>0$ and
\begin{align}
\hat\gamma^m(t)=\tfrac{M-2}{M(M-1)\hat\psi(t)}\quad\textrm{for } m=1,\dots,M,\qquad dt\otimes d\PP\textrm{-a.e.}, \label{slope_unique}
\end{align}
so that $\hat y^m_t=-\tfrac{1}{M}\hat w_t+\int_0^t\big(\hat r^m(s)-\tfrac{1}{M}\hat r^\Sigma(s)\big)ds$ for $m=1,\dots,M$.
\end{itemize}
\end{theorem}
\begin{proof}
See Subsection~\ref{proof_conti_thm1}.
\end{proof}

\begin{remark}[Uniqueness of the coefficients]\label{rem_unique}
Theorem~\ref{conti_thm1}(2) determines the market makers' slopes in every equilibrium. The following heuristic argument indicates that the remaining coefficients are determined as well, so that the family in Theorem~\ref{conti_thm1}(1) exhausts the linear equilibria in which $\hat\beta,\hat\rho,\hat z$ and $\hat\psi$ are deterministic. Let $(\hat\Theta,\hat\psi)$ be such an equilibrium; by Theorem~\ref{conti_thm1}(2)(b) the slopes $\hat\gamma^m$ are then deterministic as well, while the intercepts $\hat r^m$ may be random. Suppose that the value function of the informed trader's problem \eqref{I_objective_conti} takes the form $J(t,\bv_t,\tv)$, with jump strategies suboptimal. Since $d\bv_t=\hat\psi(t)\big(dw_t-\hat z(t)\,dt\big)$ by \eqref{bv_SDE}, applying \ito's formula gives
\begin{align}
&dJ(t,\bv_t,\tv) + (\tv - \bv_{t-}) dx_t  - \tfrac{1}{\hat\gamma^\Sigma(t)} d[x,w]_t \nonumber\\
&=\big(J_t-\hat\psi(t)\hat z(t)J_{\bv}\big) dt + \big(  \hat\psi(t) J_{\bv} + \tv- \bv_{t-}\big) dx_t \nonumber\\
&\qquad + \tfrac{1}{2} J_{\bv \bv} \hat\psi(t)^2 d[x+u,x+u]_t -   \tfrac{1}{\hat\gamma^\Sigma(t)} d[x,w]_t+\hat\psi(t)J_{\bv} du_t. \label{HJB1}
\end{align}
Since the control variable is \(x\), optimality requires that the coefficient of \(dx_t\) vanish, which yields
\begin{align*}
J(t,\bv, \tv)=\tfrac{1}{2\hat\psi(t)} (\tv - \bv)^2 + \delta(t)
\end{align*}
for some deterministic function \(\delta(t)\). Substituting this back into \eqref{HJB1} and taking conditional expectation on $\tv$ gives
\begin{align*}
&\mathbb{E}\Big[dJ(t,\,\bv_t,\,\tv)+(\tv - \bv_{t-})dx_t - \tfrac{1}{\hat\gamma^{\Sigma}(t)}d[x,\,w]_t\,\big|\,\tv\Big]\\
&=  \Big(-\tfrac{1}{2}\tfrac{\hat\psi'(t)}{\hat\psi(t)^2}(\tv - \bv_{t-})^2 +\hat z(t)(\tv-\bv_{t-})+\delta'(t)\Big)dt\\
&\quad+\Big(\tfrac{1}{2}\hat\psi(t)- \tfrac{1}{\hat\gamma^{\Sigma}(t)}\Big)d\Big[x+\tfrac{\hat\gamma^\Sigma(t)\hat\psi(t) - 1}{\hat\gamma^\Sigma(t)\hat\psi(t) - 2} u,\,x+\tfrac{\hat\gamma^\Sigma(t)\hat\psi(t) - 1}{\hat\gamma^\Sigma(t)\hat\psi(t) - 2} u\Big]_t
 -\tfrac{1}{2\hat\gamma^\Sigma(t)(\hat\gamma^\Sigma(t)\hat\psi(t) - 2)}d[u,\,u]_t.
\end{align*}
The coefficients of $(\tv-\bv_{t-})^2$ and of $(\tv-\bv_{t-})$ in the $dt$-term must vanish, which requires $\hat\psi$ to be constant and $\hat z\equiv 0$, and the covariation term enforces
\begin{align}
\hat\rho(t) = \tfrac{\hat\gamma^\Sigma(t) \hat\psi - 1}{\hat\gamma^\Sigma(t) \hat\psi - 2}. \label{unique1}
\end{align}
By Theorem~\ref{conti_thm1}(2)(b), $\hat\gamma^\Sigma(t)=\tfrac{M-2}{(M-1)\hat\psi}$, so that \eqref{unique1} gives $\hat\rho=\tfrac{1}{M}$. Moreover, since $\hat\beta,\hat\rho,\hat z$ and $\hat\psi$ are deterministic, Theorem~\ref{conti_thm1}(2)(a) and the Kalman--Bucy characterization \eqref{psi_Sigma_ODE} give $\hat\psi=\tfrac{\hat\beta(t)\hat\Sigma(t)}{\sigma_u^2(1-\hat\rho)^2}$ and $\hat\Sigma'(t)=-\hat\psi\hat\beta(t)\hat\Sigma(t)$ for $\hat\Sigma(t):=\bE[(\tv-\bv_t)^2]$, so that
\begin{align*}
\hat\Sigma(t) = \sigma_v^2 - \sigma_u^2(1-\hat\rho)^2 \hat\psi^2 t.
\end{align*}
Finally, $\bv_1=\tv$ (Theorem~\ref{conti_thm1}(2)(a)) requires $\hat\Sigma(1)=0$, which gives $\hat\psi=\tfrac{\sigma_v}{\sigma_u (1-\hat\rho)}$, and $\hat\beta(t)=\tfrac{\hat\psi\sigma_u^2(1-\hat\rho)^2}{\hat\Sigma(t)}$ follows. Thus we recover the coefficients in \eqref{conti_eq1}: under the assumed value function structure, every linear equilibrium in which $\hat\beta,\hat\rho,\hat z$ and $\hat\psi$ are deterministic belongs to the family in Theorem~\ref{conti_thm1}(1), with only the intercepts $\hat r^1,\dots,\hat r^M$ undetermined.
\end{remark}
}

\begin{remark}[Necessity of the Brownian component]\label{rem_necessity}
The verification proof of Theorem~\ref{conti_thm1}(1) (see \eqref{terminal_condition}) shows that for any $x\in\mathcal{A}^I$, optimality requires three conditions: (i)~$x$ is continuous, (ii)~$[x+\tfrac{1}{M}u,\,x+\tfrac{1}{M}u]_1^c=0$, i.e., $dx_t^c = -\tfrac{1}{M}\,du_t$, and (iii)~$\bv_1=\tv$ (cf.\ Theorem~\ref{conti_thm1}(2)(a)). In particular, for finite $M$, the Brownian component $-\tfrac{1}{M}\,du_t$ is necessary for optimality, not merely a feature of the candidate equilibrium. Restricting admissibility to $\mathcal{A}^I_{FV}$ therefore excludes the optimizer, which accounts for the strictly lower informed trader profit in Theorem~\ref{conti_thm2}.
\end{remark}

\section{Admissible Strategy Classes in Continuous Time}\label{sec:admissible}

The coefficient convergence in Theorems~\ref{asympthm_1} and~\ref{asympthm_2}, together with the process-level convergence established in Section~\ref{sec:convergence}, shows that the continuous-time equilibrium in \thmref{conti_thm1}{\color{blue}(1) with vanishing intercepts} is consistent with the discrete-time equilibrium in \thmref{thm2} as \(\Delta t =\tfrac{1}{N} \to 0\). This naturally raises the question of identifying the continuous-time version of the equilibrium in Theorem~\ref{thm1}.

In Theorem~\ref{thm1}, the informed trader's strategy does not respond to the noise component \(\Delta u_n\), which is not observable at the \(n\)-th trade. Hence, in the continuous-time version, the informed trader should be restricted to strategies that do not exploit the instantaneous noise increments $du_t$. We therefore introduce the finite-variation class
\begin{align*}
\mathcal{A}^I_{FV} := \Big\{ \{x_t\}_{t\in [0,1]}\in \mathcal{A}^I: \textrm{  finite variation process (i.e., no martingale term)  }\Big\}.
\end{align*}
{\color{blue}Accordingly, we restrict the linear strategy profiles of Subsection~3.2 to those with $\rho\equiv 0$, so that the informed trader's trade process is of the form (cf.\ \eqref{I_strategy} and Remark~\ref{rem_limit1})
\begin{align}
dx_t = \beta(t)\big(\tv - \bv^{\,x+u}_{t-}\big)\,dt + z(t)\,dt, \qquad x_0=0, \label{conti_x2}
\end{align}
while the market makers' schedules, the trades \eqref{conti_y} and the belief rule \eqref{bv_SDE} are unchanged. When $\beta$, $z$ and $\psi$ are deterministic, the Kalman--Bucy characterization \eqref{psi_Sigma_ODE} of rational beliefs reads}
\begin{align}
\psi(t) = \tfrac{\beta(t)\Sigma(t)}{\sigma_u^2}, \quad \Sigma'(t) = -\psi(t)\beta(t)\Sigma(t), \quad \Sigma(0)=\sigma_v^2. \label{psi_Sigma_ODE2}
\end{align}

\begin{definition}[Finite-variation linear equilibrium]\label{def_conti2}
A {\it finite-variation linear equilibrium} is defined as in Definition~\ref{def_conti1}, {\color{blue}with the linear strategy profile restricted to $\rho\equiv 0$, so that the informed trader's trade process is of the form \eqref{conti_x2}, with the requirement $\hat x\in\mathcal A^I$ replaced by $\hat x\in\mathcal A^I_{FV}$, and with $\mathcal{A}^I$ replaced by $\mathcal{A}^I_{FV}$ in condition (ii).}
\end{definition}

\begin{theorem}\label{conti_thm2}
{\color{blue}\noindent (1) Finite-variation linear equilibria exist. Specifically, define
\begin{equation}\label{conti_eq2}
\begin{split}
\beta(t)&:=\tfrac{\sigma_u}{ \sigma_v (1-t)},\qquad \rho(t):=0,\qquad z(t):=0,\qquad \psi(t)=\psi:=\tfrac{\sigma_v}{ \sigma_u},\\
\Sigma(t)&:= \sigma_v^2 (1-t), \qquad \gamma^m(t)=\gamma^m:=\tfrac{ (M-2)\sigma_u}{M(M-1) \sigma_v}\quad\textrm{for }m=1,\,\dots,\,M,
\end{split}
\end{equation}
let $r^1,\dots,r^M$ be arbitrary bounded $\{\FF^M_t\}$-predictable processes, let $\hat x$ be the informed trader's trade process generated through \eqref{conti_x2} and \eqref{bv_SDE} with these coefficients, set $\hat w:=\hat x+u$, and define $\hat y^1,\dots,\hat y^M$ by \eqref{y_family}. Then the linear strategy profile $(\beta,\rho,z;\{\gamma^m,r^m\}_{m=1}^M)$ together with the belief rule $\psi$ and the trades $\hat y^1,\dots,\hat y^M$ constitutes a finite-variation linear equilibrium. The belief process is $\bv_t=\psi\,\hat w_t$ with $\Sigma(t)=\bE[(\tv-\bv_t)^2]$,} the informed trader's equilibrium strategy has the same form as in \eqref{x_explicit}, with $\psi$ as above, and the ex-ante expected profits of the informed trader and of each market maker are
\begin{align*}
\Pi^I = \sigma_v \sigma_u, \quad \Pi^M=\tfrac{1}{M(M-2)}\sigma_v\sigma_u.
\end{align*}
{\color{blue}As in \thmref{conti_thm1}(1), the processes $\bv$ and $\hat x$ and the profits $\Pi^I,\Pi^M$ do not depend on $r^1,\dots,r^M$, and the trades $\hat y^1,\dots,\hat y^M$ coincide if and only if the intercepts are common, in which case $\hat y^m_t=-\tfrac{1}{M}\hat w_t$ for all $m$.

\smallskip

\noindent (2) The conclusions (a) and (b) of \thmref{conti_thm1}(2) hold for every finite-variation linear equilibrium.}
\end{theorem}

\begin{proof}
{\color{blue}The proof of \thmref{conti_thm1} in Subsection~\ref{proof_conti_thm1} applies with \eqref{conti_eq2} in place of \eqref{conti_eq1}, and we only indicate the changes. Since $\psi\beta(t)=\tfrac{1}{1-t}$ and $\psi\sigma_u=\sigma_v$ also for \eqref{conti_eq2}, $\bv=\psi\hat w$ satisfies the same SDE and is the Brownian bridge \eqref{BB1}, so that \eqref{x_explicit} holds and $d\hat x_t=\beta(t)(\tv-\bv_t)\,dt$ gives $\hat x\in\mathcal A^I_{FV}$. In the verification of (ii), replace \eqref{JI} by $J^I(t,\bv,\tv):=\tfrac{\sigma_u}{2\sigma_v}(\tv-\bv)^2+\tfrac{\sigma_v\sigma_u}{2}(1-t)$ and let $x\in\mathcal A^I_{FV}$. Then $[x,x]^c=[x,u]=0$, so \eqref{quad} reduces to $d[x,w]_t=(\Delta x_t)^2$ and $d[\bv,\bv]^c_t=\psi^2\sigma_u^2\,dt$, and the \ito\ computation preceding \eqref{terminal_condition} gives
\begin{align*}
J^I(1,\bv_1)+\int_0^1(\tv-\bv_{t-})\,dx_t-\tfrac{1}{\gamma^\Sigma}\,d[x,w]_t
=J^I(0,0)-\int_0^1(\tv-\bv_{t-})\,du_t-\tfrac{M\sigma_v}{2(M-2)\sigma_u}\sum_{0\le t\le 1}(\Delta x_t)^2,
\end{align*}
because $J^I_t+\tfrac{\psi\sigma_u^2}{2}=0$ and $\tfrac{1}{\gamma^\Sigma}-\tfrac{\psi}{2}=\tfrac{M\sigma_v}{2(M-2)\sigma_u}$. Hence \eqref{terminal_condition} holds with $\tfrac{\sigma_u}{2\sigma_v}$ in place of $\tfrac{(M-1)\sigma_u}{2M\sigma_v}$, with equality if and only if $x$ is continuous and $\bv_1=\tv$, and $\Pi^I=\bE[J^I(0,0,\tv)]=\sigma_v\sigma_u$. Everything else, including part (2), is verbatim: $\hat\kappa^m=\tfrac{1}{2}\big(\psi(M-1)\gamma-1\big)=-\tfrac{1}{M}$ also for \eqref{conti_eq2}, which gives $\Pi^M=\tfrac{\sigma_u^2}{M^2(M-1)\gamma}=\tfrac{\sigma_v\sigma_u}{M(M-2)}$, and the terminal-jump deviation used for (2)(a) has finite variation.}
\end{proof}

\begin{remark}
As $M \to \infty$, the equilibria in Theorems~\ref{conti_thm1}(1) and \ref{conti_thm2}(1) both converge to the perfect competition equilibrium of Back~\cite{B1992} with Gaussian $\tv$.
\end{remark}

As intended, \thmref{asympthm_1} shows that the finite-variation equilibrium in \thmref{conti_thm2} is consistent with the limit of the discrete-time equilibrium in \thmref{thm1} as $\Delta t =\tfrac{1}{N} \to 0$. Together with \thmref{asympthm_2}, which links \thmref{thm2} and \thmref{conti_thm1}, the coefficient-level correspondence between discrete- and continuous-time equilibria is now in place. In Section~\ref{sec:convergence} we strengthen this to process-level convergence and covariation convergence, which provide a rigorous foundation for the continuous-time objectives \eqref{wealth_I} and~\eqref{wealth_M}. These relations are summarized in Figure~\ref{fig1}.

This correspondence motivates the following interpretation of admissibility. In the discrete-time model, the distinction between observing and not observing contemporaneous noise determines whether the informed trader's strategy responds to $\Delta u_n$. In continuous time, as \eqref{FI_def} shows, observing information up to $t$ or up to $t-$ generates the same $\sigma$-algebra, so this distinction appears to vanish. Our convergence results show that the choice of admissible strategy class in continuous time serves as the counterpart of the discrete-time information structure.

Under perfect competition, equilibrium strategies turn out to be absolutely continuous regardless of the admissible class. Back~\cite{B1992} shows this for his pricing rule, and {\c C}etin and Danilova~\cite{CD2021} strengthen this result by identifying a broad class of pricing rules consistent with equilibrium under which the insider's optimal strategy is necessarily absolutely continuous, providing a strong technical foundation for restricting to absolutely continuous strategies. This explains why admissibility has not been a central concern in the perfect-competition literature. Our convergence results complement these findings by showing that, under imperfect competition with finite $M$, the choice of admissible class has a clear discrete-time counterpart in the information structure. As Theorems~\ref{conti_thm1} and~\ref{conti_thm2} show, allowing martingale components leads to genuinely different equilibrium coefficients, so that admissibility under imperfect competition is not merely a technical convenience but a determinant of equilibrium structure.

This perspective also offers a way to relate models in the literature. Under the correspondence established by our convergence results, Kyle~\cite{K1985}, where noise is unobservable, has a continuous-time analog in Back~\cite{B1992} under a finite-variation constraint, while the unrestricted Back~\cite{B1992} model relates to discrete-time formulations with noise observability such as Yu~\cite{Y1999}. We emphasize that, under perfect competition, these two admissible classes 
coincide at equilibrium~\cite{B1992,CD2021}; the distinction we highlight here is specific to imperfect competition with finite $M$. Figure~\ref{fig1} summarizes these relationships.

\section{Process-Level Convergence}\label{sec:convergence}

Theorems~\ref{asympthm_1} and~\ref{asympthm_2} established uniform convergence of equilibrium coefficients on $[0,c]$ for any $c\in(0,1)$. As a further consistency check, we now show that the equilibrium state processes themselves converge jointly in the Skorokhod topology {\color{blue} on the closed interval $[0,1]$}, and that the associated discrete quadratic covariations converge to their continuous-time counterparts. The covariation convergence relates to the continuous-time objectives \eqref{wealth_I} and~\eqref{wealth_M}, which involve $d[x,w]_t$ and $d[y^m, y^m+w]_t$: the fact that the discrete-time counterparts converge to these terms makes our continuous-time formulation a natural limiting analog of the discrete-time one.

For each $N$, define piecewise constant \cd processes {\color{blue}on $[0,1]$} by
\begin{align*}
&U_t^N := u_{\floor{Nt}}, \quad X_t^N := \hat x_{\floor{Nt}}, \quad \bar V_t^N := \bv_{\floor{Nt}}, \\
&W_t^N := X_t^N + U_t^N, \quad Y_t^N := -\tfrac{1}{M}W_t^N, \quad P_t^N := p_{\floor{Nt}},
\end{align*}
where $\hat x_k$, $\bv_k$, $p_k$ are the discrete equilibrium quantities of \thmref{thm1} (or \thmref{thm2}, respectively), and we set $p_0:=\bv_0=0$. {\color{blue}We also regard $\tv$ as the constant process $t\mapsto\tv$ on $[0,1]$.}

Let {\color{blue}$D([0,1])$} denote the space of c\`adl\`ag functions on $[0,1]$ endowed with the Skorokhod topology (cf.~\cite{Billingsley1999}, Chapter~3), and let $D([0,1])^k$ be endowed with the product topology.

\begin{theorem}[Path convergence]\label{thm:path_conv}
As $N\to\infty$,
\begin{align}
(P^N,\, X^N,\, \bar V^N,\, Y^N,\, W^N{\color{blue},\,\tv}) \Rightarrow (\bv,\, \hat x,\, \bv,\, \hat y,\, w{\color{blue},\,\tv}) \quad \textrm{in } {\color{blue}D([0,1])^6}, \label{weak_conv}
\end{align}
where the limit is the equilibrium in \thmref{conti_thm2}{\color{blue}(1) with $r^m\equiv 0$} when the discrete equilibrium is from \thmref{thm1}, and in \thmref{conti_thm1}{\color{blue}(1) with $r^m\equiv 0$} when from \thmref{thm2}.
\end{theorem}

\begin{proof}
See Subsection~\ref{proof_path_conv}.
\end{proof}

{\color{blue}
\begin{remark}\label{rem:closed_interval}
Although the coefficient convergence in Theorems~\ref{asympthm_1} and~\ref{asympthm_2} is restricted to $[0,c]$ with $c<1$, and the limiting coefficient $\beta(t)$ blows up as $t\uparrow 1$, the convergence in \thmref{thm:path_conv} holds on the closed interval. The limit processes are continuous at $t=1$, with $\bv_1=\tv$ and $\hat x_1=\tfrac{1}{\psi}\tv-u_1$, and the bounds on $\Sigma_{N,n}$ and on $\mathrm{Var}(\Delta w_n)$ used in the proof hold uniformly in $1\le n\le N$. In particular, the discrete-time limit singles out the member $r^m\equiv0$ of the families in Theorems~\ref{conti_thm1}(1) and~\ref{conti_thm2}(1).
\end{remark}
}

We next verify the convergence of the associated discrete quadratic covariations.

\begin{theorem}[Covariation convergence]\label{thm:cov_conv}
The following convergences hold uniformly in probability on {\color{blue}$[0,1]$} as $N\to\infty$.
\begin{itemize}
\item[(i)] For the equilibrium in \thmref{thm1}:
\begin{align*}
[X^N,U^N]_t \to 0, \quad [X^N,W^N]_t \to 0, \quad [X^N,P^N]_t \to 0, \quad [Y^N,\, Y^N\!+\!W^N]_t \to -\tfrac{M-1}{M^2}\sigma_u^2\,t.
\end{align*}
\item[(ii)] For the equilibrium in \thmref{thm2}:
\begin{align*}
&[X^N,U^N]_t \to -\tfrac{\sigma_u^2}{M}\,t, \quad [X^N,W^N]_t \to -\tfrac{(M-1)\sigma_u^2}{M^2}\,t,\\
&[X^N,P^N]_t \to -\tfrac{(M-1)\sigma_u\sigma_v}{M(M-2)}\,t, \quad [Y^N,\, Y^N\!+\!W^N]_t \to -\tfrac{(M-1)^3\sigma_u^2}{M^4}\,t.
\end{align*}
\end{itemize}
\end{theorem}

\begin{proof}
See Subsection~\ref{proof_cov_conv}.
\end{proof}

\begin{remark}\label{rem:cov_limits}
The limits in \thmref{thm:cov_conv} coincide with the quadratic covariations of the continuous-time equilibrium processes. For instance, in case~(ii), the equilibrium dynamics in \thmref{conti_thm1}{\color{blue}(1)} give $[\hat x, u]_t = -\tfrac{\sigma_u^2}{M}\,t$ and $[\hat x, w]_t = -\tfrac{(M-1)\sigma_u^2}{M^2}\,t$, matching the limits of $[X^N,U^N]_t$ and $[X^N,W^N]_t$. In case~(i), the finite-variation equilibrium in \thmref{conti_thm2}{\color{blue}(1)} has $[\hat x, u]_t = [\hat x, w]_t = 0$, consistent with the absence of a martingale component in the informed trader's strategy.

{\color{blue}The price behaves differently. By \thmref{thm:path_conv}, $P^N\Rightarrow\bv$, whereas in case~(ii) the limit of $[X^N,P^N]_t$ is $\tfrac{M-1}{M-2}$ times $[\hat x,\bv]_t=\psi[\hat x,w]_t=-\tfrac{\sigma_u\sigma_v}{M}\,t$. The factor is the ratio of the equilibrium price impact $\tfrac{1}{\gamma^\Sigma_n}=\tfrac{M-1}{M-2}\psi_n$ in \eqref{perceived_I} to the belief coefficient $\psi_n$. Indeed, in equilibrium $p_k=\bv_k+\tfrac{1}{M-2}\psi_k\Delta w_k$, so that $P^N-\bar V^N$ is a single increment of order $N^{-1/2}$ and vanishes, whereas $[X^N,P^N]_t$ contains the sum $\tfrac{1}{M-2}\sum_{k\le Nt}\psi_k\Delta\hat x_k\Delta w_k$ of $\lfloor Nt\rfloor$ terms of order $N^{-1}$, which converges to $\tfrac{1}{M-2}\psi[\hat x,w]_t$. The component $\tfrac{1}{M-2}\psi_k\Delta w_k$ of the price, interpreted in Section~6 as temporary price impact, thus vanishes at the level of paths but survives in the covariation. This is why imposing $p_t=\bv_t$ in continuous time loses the effect of imperfect competition (cf.\ the footnote in Subsection~3.1), while the objectives \eqref{wealth_I} and \eqref{wealth_M}, which retain the covariation terms, do not.}
\end{remark}

\smallskip

\section{Properties of Equilibria}

Table~\ref{table1} summarizes the three continuous-time equilibria derived above and in the literature: (i) imperfect competition with unrestricted admissibility (Theorem~\ref{conti_thm1}), (ii) imperfect competition with finite-variation admissibility (Theorem~\ref{conti_thm2}), and (iii) perfect competition as in Back~\cite{B1992}, where the equilibrium is invariant to the admissibility restriction.
Table~\ref{table1} reports the equilibrium coefficients and the ex-ante expected payoffs of the market participants.\footnote{\color{blue}By Theorems~\ref{conti_thm1}(1) and~\ref{conti_thm2}(1), none of these quantities depends on the market makers' intercepts $r^1,\dots,r^M$.}

\begin{table}[t]
\centering
\begin{tabular}{c|c|c|c}
\hline
 & \multicolumn{2}{c|}{Imperfect Competition} & \multirow{2}{*}{\shortstack{Perfect Competition\\ \\ \\ \\(Back~\cite{B1992})}} \\
\cline{2-3}\noalign{\vskip 2pt} 
 & \multicolumn{1}{c|}{\shortstack{unrestricted admissibility\\ (Theorem~\ref{conti_thm1})}} 
 & \multicolumn{1}{c|}{\shortstack{finite-variation admissibility\\ (Theorem~\ref{conti_thm2})}} 
 & \\[0pt] 
\hline
$\beta(t)$ & $\tfrac{(M-1)\sigma_u}{M\sigma_v (1-t)}$  & $\tfrac{\sigma_u}{\sigma_v (1-t)}$ & $\tfrac{\sigma_u}{\sigma_v (1-t)}$  \\
$\rho(t)$  & $\tfrac{1}{M}$ & 0 & 0  \\
$\psi(t)$  & $\tfrac{M\sigma_v}{(M-1)\sigma_u}$ & $\tfrac{\sigma_v}{\sigma_u}$ & $\tfrac{\sigma_v}{\sigma_u}$ \\
$\Sigma(t)$  & $\sigma_v^2(1-t)$ & $\sigma_v^2(1-t)$ & $\sigma_v^2(1-t)$ \\
$\Pi^I$ & $\tfrac{(M-1)^2}{M(M-2)} \sigma_v \sigma_u$ &  $\sigma_v \sigma_u$ &  $\sigma_v \sigma_u$  \\
$\Pi^M$  & $\tfrac{M-1}{M^2(M-2)} \sigma_v \sigma_u$ & $\tfrac{1}{M(M-2)} \sigma_v \sigma_u$ & 0 \\
$\Pi^N$  & $-\tfrac{M-1}{M-2} \sigma_v \sigma_u$ & $-\tfrac{M-1}{M-2} \sigma_v \sigma_u$  & $-\sigma_v \sigma_u$ \\
\hline
\end{tabular}
\caption{Continuous-time equilibrium outcomes. 
The table reports the equilibrium coefficients ($\beta,\rho,\psi,\Sigma$) 
and the ex-ante expected payoffs of the informed trader ($\Pi^I$), a market maker ($\Pi^M$), and noise traders ($\Pi^N = -\Pi^I - M \cdot \Pi^M$) under imperfect and perfect competition. The perfect competition benchmark follows Back \cite{B1992} with $\tilde v\sim N(0,\sigma_v^2)$.}   
%\vspace{-0.5cm} 
\label{table1}
\end{table}
%}
%\vspace{-1in}

\medskip

{\bf Price impacts and informed trader's strategy.}
In discrete time, substituting the equilibrium coefficients from Theorems~\ref{thm1} and \ref{thm2} into \eqref{clearing1} yields
\begin{align*}
p_n 
&= \underbrace{\bv_{n-1} + \psi_n \Delta w_n}_{\bv_n=\bE[\tv \mid \mathcal{F}_n]}
   + \tfrac{1}{M-2} \psi_n \Delta w_n.
\end{align*}
Following Almgren and Chriss~\cite{AC2001}, we interpret $\psi_n \Delta w_n$ as {\it permanent} price impact and $\tfrac{1}{M-2}\psi_n \Delta w_n$ as {\it temporary} price impact,\footnote{Barger and Donnelly~\cite{BD2021} also study temporary impact in a Kyle setting, though in their model it arises as an exogenous transaction cost rather than endogenously from imperfect competition.} reflecting short-lived deviations due to transient supply-demand imbalances.\footnote{In the terminology of Bondarenko~\cite{B2001}, our permanent impact corresponds to the ``adverse selection component'' of the effective bid ask spread, while our temporary impact corresponds to the ``imperfect competition component.''} The temporary impact coefficient $\tfrac{1}{M-2}\psi_n$ is strictly positive only under imperfect competition; in Kyle \cite{K1985}, only the permanent impact remains. In continuous time, $\psi$ in \eqref{bv_SDE} corresponds to the permanent impact coefficient and $\tfrac{1}{M-2}\psi$ to the temporary one. The coefficients $\beta$ and $\rho$ in \eqref{conti_x} govern the trading intensity on private information and on the noise component, respectively.

Under unrestricted admissibility, the informed trader partially offsets noise orders so that the aggregate order flow $dw_t$ has reduced quadratic variation $(\tfrac{M-1}{M})^2\sigma_u^2 dt$, rather than $\sigma_u^2 dt$ in the other two cases. This adjustment reflects a response to temporary impact: by dampening volatility, the informed trader reduces execution risk at unfavorable prices due to the temporary impact, which in turn yields lower trading intensity and higher price impact.
Notably, the conditional variance $\Sigma$ is identical across all cases, showing that the speed of information revelation is unaffected by admissibility or competition.

\smallskip

{\bf Expected profits.}
Table~\ref{table1} compares expected profits across equilibria. {\color{blue}These profits are limits of their discrete-time counterparts: evaluating Theorems~\ref{asympthm_1} and~\ref{asympthm_2} at $t=0$ in \eqref{value1}, \eqref{value2} and \eqref{value_I2} gives $\alpha_{N,0}\sigma_v^2+\delta_{N,0}\to\sigma_v\sigma_u$ and $\nu_{N,0}\to\tfrac{\sigma_v\sigma_u}{M(M-2)}$ in the baseline case, and $\alpha_{N,0}\sigma_v^2+\xi_{N,0}\sigma_u^2\Delta t+\delta_{N,0}\to\tfrac{(M-1)^2}{M(M-2)}\sigma_v\sigma_u$ and $\nu_{N,0}\to\tfrac{M-1}{M^2(M-2)}\sigma_v\sigma_u$ in the noise-observable case, matching $\Pi^I$ and $\Pi^M$ in Theorems~\ref{conti_thm2}(1) and~\ref{conti_thm1}(1), respectively.}
The informed trader's profit in the finite-variation case matches the perfect competition benchmark, while in the unrestricted case it is strictly higher. {\color{blue}The difference, $\tfrac{\sigma_v\sigma_u}{M(M-2)}$, is not an informational rent, since $\Sigma$ and hence the speed of information revelation are the same in both cases; it is a liquidity-provision rent earned on the noise component through the Brownian part $-\tfrac{1}{M}du_t$ of the strategy, by which the informed trader absorbs the fraction $\tfrac{1}{M}$ of each noise order and thus acts in part as an additional liquidity provider. It equals the profit of one market maker in the finite-variation equilibrium.} Market makers earn zero profit under perfect competition but positive profit under imperfect competition, which is larger in the finite-variation case since the admissibility restriction transfers profit from the informed trader to the market makers.
Noise traders always lose, with larger losses under imperfect competition.
The combined profit of the informed trader and market makers is unchanged across admissibility regimes, so by $\Pi^I + M\cdot \Pi^M + \Pi^N = 0$, noise traders bear the same expected loss, which is larger under imperfect competition.

\smallskip

{\bf Price autocorrelation.} 
Price autocorrelation is analyzed in the discrete-time equilibria of Theorems~\ref{thm1} and~\ref{thm2}, where
\begin{align}
p_n = \bv_{n-1}+\tfrac{M-1}{M-2} \Delta \bv_n, \quad 
\Delta p_n= -\tfrac{1}{M-2} \Delta \bv_{n-1} + \tfrac{M-1}{M-2} \Delta \bv_n.\label{Delta_p}
\end{align}
From \eqref{Delta_p} and $\bE[\Delta \bv_i \Delta \bv_j ]=0$ for $i\neq j$, we obtain
\begin{align}
\begin{split}\label{Cov_p}
Cov(\Delta p_n,\Delta p_{n+1}) &= -\tfrac{M-1}{(M-2)^2} Var(\Delta \bv_n), \\
Var(\Delta p_n) &= 
\tfrac{1}{(M-2)^2} Var(\Delta \bv_{n-1}) + \tfrac{(M-1)^2}{(M-2)^2} Var(\Delta \bv_{n}) .
\end{split}
\end{align}
Since $\bv_n= \bE[\tv | \FF_n]$ and $\Sigma_n= \bE[(\tv-\bv_n)^2]$, we obtain
\begin{align}
Var(\Delta \bv_n) = \Sigma_{n-1}-\Sigma_n = \psi_n \beta_n \Sigma_{n-1} \Delta t,  \label{Var_v}
\end{align}
which holds in both equilibria (see \eqref{Sigma_psi} and \eqref{Sigma_psi2}).
Then, \eqref{Cov_p} and \eqref{Var_v} yield
\begin{align*}
Corr(\Delta p_n, \Delta p_{n+1}) = 
\tfrac{Cov(\Delta p_n,\Delta p_{n+1}) }{\sqrt{Var(\Delta p_n) Var(\Delta p_{n+1})} } 
\xrightarrow{\Delta t=\tfrac{1}{N} \to 0} -\tfrac{M-1}{(M-1)^2+1}.  
\end{align*}
The price autocorrelation is strictly negative, depends only on $M$, and is identical in both imperfect-competition cases,\footnote{Bondarenko (2001) also finds negative autocorrelation in a discrete-time model with unobservable noise.} in contrast to zero under perfect competition. This negative autocorrelation reflects the temporary impact from imperfect competition and converges to zero as $M \to \infty$.

\section{Proofs}%\label{appendix_A}

\subsection{Proof of \thmref{thm1}}\label{proof_thm1}
%\begin{proof}[Proof of \thmref{thm1}]
We first show that any linear equilibrium of the form \eqref{I_strategy} and \eqref{M_strategy} must be symmetric and take the structure described in the theorem. We then construct the unique solution to the associated recursive system, thereby establishing the unique existence of the linear equilibrium.

{\bf Informed trader's optimality:}
Suppose that \eqref{value1} holds. Substituting \eqref{Delta_v} and \eqref{clearing1} into the informed trader's optimization problem yields
\begin{align}
& \mathbb{E} \Big[  (\tilde{v} - p_n)\, \Delta x_n +\alpha_{n}(\tilde{v}- \bar{v}_{n})^2+\delta_{n} \,\Big|\, \FF_{n-1}\vee \sigma(\tv) \Big] \nonumber\\
& = \Big(\tilde{v} - \bv_{n-1}-\tfrac{1}{\gamma_n^\Sigma}\left(\Delta x_n + r_n^\Sigma\right)\Big)\Delta x_n+ \alpha_n\big(\tilde{v} - \bar{v}_{n-1}-\psi_n(\Delta x_n - z_n)\big)^2+\alpha_n\psi_n^2\sigma_u^2\Delta t+\delta _n. \label{I_value}
\end{align}
Maximizing the above expression with respect to \(\Delta  x_n\) gives the optimal trade $\Delta \hat x_n$:
\begin{align}
\Delta \hat x_n = \tfrac{(1- 2\alpha_n \psi_n) \gamma_n^\Sigma}{2- 2\alpha_n \psi_n^2 \gamma_n^\Sigma} (\tv- \bv_{n-1}) -  \tfrac{ r_n^\Sigma + 2 \alpha_n \psi_n^2 \gamma_n^\Sigma z_n}{2-2\alpha_n \psi_n^2 \gamma_n^\Sigma}, \label{I_FOC}
\end{align}
subject to the second order condition: 
\begin{align}
\tfrac{1}{\gamma_n^\Sigma} - \alpha_n \psi_n^2>0. \label{I_SOC}
\end{align}
By comparing \eqref{I_strategy} and \eqref{I_FOC}, we obtain
\begin{align}
\beta_n\Delta t =  \tfrac{(1- 2\alpha_n \psi_n) \gamma_n^\Sigma}{2- 2\alpha_n \psi_n^2 \gamma_n^\Sigma},\quad z_n=-\tfrac{1}{2}r_n^\Sigma. \label{optimal_z}
\end{align}

{\bf Market maker's optimality:}
Suppose that \eqref{value2} holds. Since the market maker submits a price-dependent demand schedule so that \(\Delta y_n^m \in \FF_{n-1}\vee \sigma(p_n)\) at time \(n\), \eqref{clearing2} implies that \(\Delta y_n^m \in \FF_n\).
Substituting \eqref{Delta_v} and \eqref{clearing2} into the market maker's optimization problem yields
\begin{align}
& \mathbb{E} \Big[  (\tilde{v} - p_n)\, \Delta y_n^m \,\Big|\,\FF_{n}\Big] \nonumber\\
& = \left( \psi_n(\Delta \hat x_n +\Delta u_n - z_n) - \tfrac{1}{\gamma_n^\Sigma - \gamma_n^m} \left( \Delta y_n^m + \Delta \hat x_n + \Delta u_n + r_n^\Sigma - r_n^m \right) \right) \Delta y_n^m. \label{M_value}
\end{align}
Maximizing the above expression with respect to \(\Delta  y_n^m\) gives the optimal trade $\Delta \hat y_n^m$:
\begin{align}
\Delta \hat y_n^m = \tfrac{\psi_n(\gamma_n^\Sigma - \gamma_n^m) -1}{2}(\Delta \hat x_n +\Delta u_n)
- \tfrac{\psi_n(\gamma_n^\Sigma - \gamma_n^m)}{2} z_n - \tfrac{1}{2}(r_n^\Sigma - r_n^m),
 \label{M_FOC}
\end{align}
subject to the second order condition: 
\begin{align}
\tfrac{1}{\gamma_n^\Sigma - \gamma_n^m} >0. \label{M_SOC}
\end{align}

{\bf Market clearing:}
The market clearing condition and \eqref{M_FOC} yield
\begin{align*}
0&=\sum_{m=1}^M \Delta \hat y_n^m + \Delta \hat x_n + \Delta u_n\\
&=\left(\tfrac{(M-1)\gamma_n^\Sigma \psi_n - M}{2}+1\right)\left(\Delta \hat x_n + \Delta u_n\right) - \tfrac{(M-1)\gamma_n^\Sigma \psi_n}{2} z_n - \tfrac{M-1}{2} r_n^\Sigma.
\end{align*}
Since this relation holds for any $\Delta \hat x_n + \Delta u_n$, the coefficients must be zero, which together with \eqref{optimal_z} yields
\begin{align}
\gamma_n^\Sigma = \tfrac{M-2}{(M-1)\psi_n},\quad z_n=0, \quad r_n^\Sigma=0. \label{zeros}
\end{align}
We apply \eqref{clearing2} and \eqref{zeros} to \eqref{M_strategy} and obtain
\begin{align*}
\Delta \hat y_n^m =\gamma_n^m(\bv_{n-1}-p_n) +r_n^m
= - \tfrac{\gamma_n^m}{\gamma_n^\Sigma - \gamma_n^m}\left(\Delta \hat y_n^m + \Delta \hat x_n + \Delta u_n - r_n^m  \right)+r_n^m
\end{align*}
We solve the above equation for \(\Delta \hat y_n^m\) and, using \eqref{zeros}, compare the result with \eqref{M_FOC} to obtain 
\begin{align}
\gamma_n^m = \tfrac{M-2}{M(M-1)\psi_n}=:\gamma_n \quad \textrm{and}\quad r_n^m = 0 \quad \textrm{for}\quad 1\leq m \leq M. \label{zeros2}
\end{align}

{\bf The recursive system:}
The equalities and inequalities in \eqref{I_SOC}, \eqref{optimal_z}, \eqref{M_SOC}, \eqref{zeros}, and \eqref{zeros2} together imply \eqref{beta_gamma} and \eqref{SOC}.
The expressions in \eqref{psi_Sigma} are already obtained in \eqref{Sigma_psi}.
Observe that each agent's optimal order and equilibrium price are given by
    \begin{align}
        \Delta \hat x_n &= \tfrac{1-2\alpha_n\psi_n}{2\psi_n \left(\frac{M-1}{M-2}-\alpha_n\psi_n \right)}(\tilde{v} - \bar v_{n-1}), \label{I_optimal_strategy_in_equilibrium}\\
        \Delta \hat{y}_n^m &= -\tfrac{1}{M}(\Delta \hat x_n+\Delta u_n),\label{M_optimal_strategy_in_equilibrium}\\
        p_n &= \bar v_{n-1}+\tfrac{M-1}{M-2}\psi_n(\Delta \hat x_n+\Delta u_n).\label{equilibrium_price}
    \end{align}
    Substituting \eqref{I_optimal_strategy_in_equilibrium} into \eqref{I_value}, we obtain the expressions in \eqref{alpha_delta}:
    \begin{align}
        \mathbb{E} \Big[  (\tilde{v} - p_n)\, \Delta \hat x_n +\alpha_{n}(\tilde{v}- \bar{v}_{n})^2+\delta_{n} \,\Big|\, \FF_{n-1}\vee \sigma(\tv)\Big]  = \tfrac{1+\frac{4}{M-2}\alpha_n\psi_n}{4\psi_n\left(\frac{M-1}{M-2}-\alpha_n\psi_n\right)} (\tv- \bv_{n-1})^2 + \alpha_n\psi_n^2\sigma_u^2\Delta t +  \delta_n.\label{I_value_hypothesis}
    \end{align}
    Substituting \eqref{M_optimal_strategy_in_equilibrium} and \eqref{equilibrium_price} into \eqref{M_value}, we obtain the expression for $\nu_n$ in \eqref{alpha_delta}:
          \begin{align}
        \mathbb{E}\Big[(\tilde{v} - p_n)\Delta \hat y^m_n\,\Big|\,\mathcal{F}_{n-1}\Big]
        &= \mathbb{E}\Big[\Big(\tilde{v} - \bar v_{n-1}-\tfrac{M-1}{M-2}\psi_n(\Delta \hat x_n+\Delta u_n)\Big)\Big(-\tfrac{1}{M}(\Delta \hat x_n+\Delta u_n)\Big)\,\Big|\,\mathcal{F}_{n-1} \Big]\notag\\
        &= -\tfrac{1}{M}\Sigma_{n-1}\beta_n\Delta t+\tfrac{M-1}{M(M-2)}\psi_n(\Sigma_{n-1}\beta_n^2\Delta t^2+\sigma_u^2\Delta t)\notag\\
        &= \tfrac{1}{M(M-2)}\beta_n\Sigma_{n-1}\Delta t,\label{M_value_hypothesis}
    \end{align}
    where the last equality is due to \eqref{filter1}.

We conclude that any linear equilibrium of the form \eqref{I_strategy} and \eqref{M_strategy} must be symmetric and take the structure described in the theorem, with the coefficients satisfying the recursive system \eqref{beta_gamma}-\eqref{alpha_delta} with boundary conditions \(\Sigma_0=\sigma_v^2\), \(\alpha_{N} =\delta_N=\nu_N= 0\) and the inequalities in \eqref{SOC}. Therefore, to show the existence of a unique linear equilibrium, it only remains to prove that the recursive system has a unique solution.

{\bf Construction of the unique solution:} 
For convenience, we define \(q_n\) as
\begin{align}
q_n:=\tfrac{M-2}{M}(1-2\alpha_n \psi_n) \quad \textrm{for} \quad 1\leq n \leq N. \label{q_def}
\end{align}
This definition of $q_n$ is motivated by the method used in Holden and Subrahmanyam \cite{HS1992}. Then, the equation for \(\alpha_{n-1}\) in \eqref{alpha_delta} implies
\begin{align}
\tfrac{\psi_n}{\psi_{n-1}} = \tfrac{2-M+2q_n}{(2-M+Mq_{n-1})(1+q_n)}. \label{q_eq1}
\end{align}
The equations in \eqref{beta_gamma} and \eqref{psi_Sigma} yield
\begin{align}
\left(\tfrac{\psi_n}{\psi_{n-1}}\right)^2 = \tfrac{(1+q_{n-1})q_n}{q_{n-1}(1+q_n)^2}. \label{q_eq2}
\end{align}
We combine \eqref{q_eq1} and \eqref{q_eq2} and obtain the recursive equation for \(q_n\):
\begin{align}
&f(q_n)=g(q_{n-1})   \quad \textrm{for} \quad 2\leq n \leq N, \label{fg_eq}\\
& \textrm{where}\quad f(x):=\tfrac{x}{\left(1-\frac{2}{M-2}x\right)^2} \quad \textrm{and}\quad  g(x):=\tfrac{x}{(1+x)\left(1-\frac{M}{M-2}x\right)^2}, \label{fg_def}
\end{align}
with boundary condition \(q_N=\tfrac{M-2}{M}\). Also, the equation for \(\alpha_{n-1}\) in \eqref{alpha_delta} and the inequalities in \eqref{SOC} yield the following bounds for \(q_n\):
\begin{align}
-1<q_n < \tfrac{M-2}{M} \quad \textrm{for}\quad 1\leq n \leq N-1. \label{q_ineq}
\end{align}
We observe that \(g:(-1,\frac{M-2}{M}) \to \bR \) is continuous, strictly increasing, and surjective. Also, \(g(x)>0\) if and only if \(x>0\). Therefore, if \(q_n\in (0,\frac{M-2}{M})\), then \(q_{n-1}\in (0,\frac{M-2}{M})\) is uniquely determined by \eqref{fg_eq}. By induction, we conclude that there exists a unique sequence \(\{q_n\}_{n=1}^N\) satisfying \eqref{fg_eq} and \eqref{q_ineq} with \(q_N=\tfrac{M-2}{M}\). The sequence also satisfies \(q_n\in (0,\frac{M-2}{M})\) for \(1\leq n \leq N-1\).

Finally, the equations in \eqref{beta_gamma}, \eqref{psi_Sigma}, \eqref{SOC}, and \eqref{q_def} yield the following expressions:
\begin{align}
\Sigma_n&=\tfrac{1}{1+q_n}\Sigma_{n-1} = \cdots = \sigma_v^2 \prod_{k=1}^n \tfrac{1}{1+q_k},\label{Sigma_q}\\
\psi_n &= \sqrt{\tfrac{\psi_n \beta_n \Sigma_n}{\sigma_u^2}} = \sqrt{\tfrac{q_n \Sigma_n}{(1+q_n)\sigma_u^2\Delta t }},\label{psi_q}\\
\alpha_n&=\tfrac{1}{2\psi_n}(1-\tfrac{M}{M-2} q_n),\label{alpha_q}
\end{align}
and the coefficients \(\beta_n\), \(\gamma_n\), \(\delta_n\), and \(\nu_n\) can likewise be expressed in terms of  \(\{q_n\}_{n=1}^N\). Therefore, the unique existence of \(\{q_n\}_{n=1}^N\) implies the unique existence of the solution \(\{  \beta_n, \gamma_n, \psi_n \}_{n=1}^N\) and \(\{  \alpha_n, \delta_n, \nu_n, \Sigma_n \}_{n=0}^N\) to the recursive system. 
%\end{proof}

\medskip

\subsection{Proof of \thmref{asympthm_1}}\label{proof_asympthm_1}
%\begin{proof}[Proof of \thmref{asympthm_1}]
Let $f$ and $g$ be as in \eqref{fg_def}. The analysis in the proof of \thmref{thm1} shows that there exists a unique sequence \(\{\hq_n\}_{n\geq 1}\subset (0,\,\tfrac{M-2}{M})\) such that
\begin{align*}
f(\hq_{n-1}) = g(\hq_n) \quad\text{for }\hq_0:= \tfrac{M-2}{M}\text{ and }n\ge 1. %\label{hq_def}
\end{align*}
Notice that \(q_n=\hq_{N-n}\) for \(1\leq n \leq N\) with \(\{q_n\}_{n=1}^N\) in \eqref{q_def}.
We observe that for \(x\in (0,\tfrac{M-2}{M})\),
\begin{align*}
g(\tfrac{x}{1+x}) - f(x) &= \tfrac{x^3}{(1+2x)(1-\frac{2}{M-2}x)^2}>0, \\
f(x)-g(\tfrac{x}{1+x+x^2}) &= \tfrac{M x^4 ( (M-4)(2x+2x^2+x^3) + 2(M-2))}{(1+x)^2 (1-\frac{2}{M-2}x)^2 ((M-2)(1+x^2)-2x)^2}>0.
\end{align*}
The above inequalities imply that
\begin{align*}
g(\tfrac{\hq_{n-1}}{1+\hq_{n-1}}) >f(\hq_{n-1})=g(\hq_n) >g(\tfrac{\hq_{n-1}}{1+\hq_{n-1}+\hq_{n-1}^2})\quad \text{for}\quad n\ge 1. 
\end{align*}
Since \(g\) is strictly increasing, we obtain
\begin{align}
\tfrac{\hq_{n-1}}{1+\hq_{n-1}+\hq_{n-1}^2}< \hq_n <\tfrac{\hq_{n-1}}{1+\hq_{n-1}} \quad \textrm{for}\quad n\geq 1. \label{hq_ineq}
\end{align}
The above inequalities imply that 
\begin{align}
&\tfrac{1}{\hq_n}>1+\tfrac{1}{\hq_{n-1}}>\cdots>n+\tfrac{1}{\hq_0} >n+1,\label{hq_small} \\
&\tfrac{1}{\hq_n}< 1+ \tfrac{1}{\hq_{n-1}}+\hq_{n-1} < \cdots
<n +\tfrac{1}{\hq_0} + \sum_{k=0}^{n-1}\hq_k
<n+\tfrac{1}{\hat q_0}+\hat q_0 +\sum_{k=2}^n\tfrac{1}{k}
<n+4+ \ln{n}, \nonumber 
\end{align}
where the penultimate inequality is due to \eqref{hq_small}. Therefore,
\begin{align}
\tfrac{1}{n+4+\ln{n}}<\hq_n<\tfrac{1}{n+1} \quad \textrm{for}\quad n\geq 1.\label{hq_bounds}
\end{align}

Throughout this proof, \(C>0\) denotes a generic constant independent of \((N,n,t,c)\), while \(C(c)\) denotes a generic constant independent of \((N,n,t)\) but possibly dependent on \(c\).  Both \(C\) and \(C(c)\) may depend on \(M\), \(\sigma_v\), and \(\sigma_u\). We also note that the assumption \(N\geq 2\) is imposed in the statement.
By \eqref{hq_bounds}, we have
\begin{align}
|n\hq_n-1|\leq C\tfrac{\ln{n}}{n} \quad \textrm{for}\quad n\geq 2. \label{hq_rate}
\end{align}

Recall that \(q_n=\hq_{N-n}\) for \(1\leq n \leq N\). For $2\leq n \leq N$, \eqref{Sigma_q} and \eqref{hq_ineq} imply that
\begin{align*}
\Sigma_{N,n}-\Sigma_{N,n-1}= -\tfrac{\hq_{N-n}}{\hq_{N-n}+1} \Sigma_{N,n-1} < -\hq_{N-n+1} \Sigma_{N,n-1}=\Sigma_{N,n-1}-\Sigma_{N,n-2}. 
\end{align*}
The above inequality yields an upper bound for $\Sigma_{N,n}$: for $1\leq n \leq N$,
\begin{align}
\Sigma_{N,n} = \Sigma_{N,0} + \sum_{i=1}^n \left( \Sigma_{N,i}-\Sigma_{N,i-1} \right) 
&< \sigma_v^2 + n\left( \Sigma_{N,1}-\Sigma_{N,0} \right) 
 = \sigma_v^2 \left(1-\tfrac{n}{N} \right) + \tfrac{\sigma_v^2 n}{N}\cdot \tfrac{1-(N-1)\hq_{N-1}}{1+\hq_{N-1}}\nonumber \\
 &< \sigma_v^2 \left(1-\tfrac{n}{N} \right) +C\tfrac{\ln{N}}{N}, \label{Sigma_low}
\end{align}
where the last inequality is due to \eqref{hq_rate}.
A lower bound for $\Sigma_{N,n}$ is obtained by \eqref{hq_bounds}: for $1\le n\le N$,
\begin{align}
\Sigma_{N,n}=\sigma_v^2 \prod_{i=1}^n \tfrac{1}{1+\hq_{N-i}} >\sigma_v^2 \prod_{i=1}^n \tfrac{N-i+1}{N-i+2} = \sigma_v^2 \big(1- \tfrac{n}{N+1}\big)>\sigma_v^2 \left(1-\tfrac{n}{N} \right). \label{Sigma_high}
\end{align}
Combining \eqref{Sigma_low} and \eqref{Sigma_high}, we obtain
\begin{align}
\sigma_v^2 \left(1-\tfrac{n}{N} \right)<\Sigma_{N,n}< \sigma_v^2 \left(1-\tfrac{n}{N} \right) +C\tfrac{\ln{N}}{N} \quad \textrm{for}\quad 1\leq n \leq N. \label{Sigma_bounds}
\end{align}
Since \(\Sigma_N(t):=\Sigma_{N,\floor{Nt}}\), the above inequalities imply that
\begin{align}
\left| \Sigma_N(t) -\sigma_v^2(1-t)  \right|  \leq C\tfrac{\ln{N}}{N}  \quad \textrm{for} \quad t\in [0,1]. \label{Sigma_converge}
\end{align}

The relations \eqref{q_eq1} and \eqref{hq_ineq} imply $\psi_{N,n}< \psi_{N,n-1}$ for $1\le n\le N-1$. From \eqref{psi_q} and \eqref{hq_bounds}, we obtain $\psi_{N,0}<\frac{\sigma_v}{\sigma_u}$. Combining these relations, we get $\psi_{N,n}<\frac{\sigma_v}{\sigma_u}$ for $1\le n\le N-1$. The inequalities in \eqref{hq_bounds} and \eqref{Sigma_bounds} imply that for \(1\leq n \leq N-1\),
\begin{align*}
\tfrac{N \hq_{N-n}}{1+\hq_{N-n}} \Sigma_{N,n} - \sigma_v^2 &> \tfrac{N}{N-n+5+\ln{(N-n)}} \cdot \sigma_v^2 \left(1-\tfrac{n}{N} \right) - \sigma_v^2 > - C \tfrac{\ln{(N-n+1)}}{N-n+1}.
\end{align*}
The expression of \(\psi_n\) in \eqref{psi_q} and the above inequalities yield
\begin{align}
- C \tfrac{\ln{(N-n+1)}}{N-n+1}<\psi_{N,n}^2 - \big(\tfrac{\sigma_v}{\sigma_u}\big)^2 < 0\quad \textrm{for}\quad 1\leq n \leq N-1. \label{psi_bounds}
\end{align}
Since \(\psi_N(t):=\psi_{N,\floor{Nt}}\), the above inequalities imply that
\begin{align}
\big| \psi_N(t) - \tfrac{\sigma_v}{\sigma_u} \big|\leq C(c)\tfrac{\ln{N}}{N}  \quad \textrm{for} \quad t\in [0,c]. \label{rates2}
\end{align}

Similarly, the expression in \eqref{alpha_q} and the inequalities in \eqref{hq_bounds} and \eqref{rates2} yield
\begin{align*}
\big| \alpha_N(t) - \tfrac{\sigma_u}{2\sigma_v} \big| =\tfrac{1}{2} \Big| \tfrac{1}{\psi_N(t)}\big(1- \tfrac{M}{M-2} \hq_{N-\floor{Nt}}\big) - \tfrac{\sigma_u}{\sigma_v} \Big| \leq C(c)\tfrac{\ln{N}}{N}  \quad \textrm{for} \quad t\in [0,c]. 
\end{align*}
The expressions in \eqref{beta_gamma} and the inequalities in \eqref{hq_rate} and \eqref{rates2} imply that for \(t\in [0,c]\),
\begin{align*}
&\big| \beta_N(t) - \tfrac{\sigma_u}{\sigma_v(1-t)} \big| 
=\Big| \tfrac{N \hq_{N-\floor{Nt}}}{(1+\hq_{N-\floor{Nt}})\psi_N(t)}- \tfrac{\sigma_u}{\sigma_v(1-t)} \Big| =\Big| \tfrac{(N-\floor{Nt}) \hq_{N-\floor{Nt}}}{(1+\hq_{N-\floor{Nt}})\psi_N(t)}\cdot \tfrac{1}{1-\frac{\floor{Nt}}{N}}- \tfrac{\sigma_u}{\sigma_v(1-t)} \Big|  \leq C(c)\tfrac{\ln{N}}{N},\\
&\big| \gamma_N(t) - \tfrac{(M-2)\sigma_u}{M(M-1)\sigma_v} \big| =\tfrac{(M-2)}{M(M-1)} \Big|  \tfrac{1}{\psi_N(t)}- \tfrac{\sigma_u}{\sigma_v} \Big|  \leq C(c)\tfrac{\ln{N}}{N}.
\end{align*}

The inequalities in \eqref{hq_bounds} and \eqref{psi_bounds} yield
\begin{align*}
&0<\sum_{k=n+1}^N \hq_{N-k}\psi_{N,k}<  \sum_{k=n+1}^N \tfrac{\sigma_v}{\sigma_u}\tfrac{1}{N-k+1} < C\ln{N}, \\
&\Big| \sum_{k=n+1}^N  \big(\psi_{N,k}-\tfrac{\sigma_v}{\sigma_u} \big) \Big| < C  \sum_{k=n+1}^N  \tfrac{\ln{N}}{N-k+1}  < C (\ln{N})^2.
\end{align*}
The expressions in \eqref{psi_Sigma}, \eqref{alpha_delta}, \eqref{Sigma_q}, \eqref{alpha_q}, and the boundary conditions $\delta_{N,N}=\nu_{N,N}=0$ and the above inequalities imply that
\begin{align*}
&\left|\delta_{N,n} - \tfrac{\sigma_v\sigma_u}{2}\left(1-\tfrac{n}{N}\right)\right|= \Big| \tfrac{\sigma_u ^2}{2}\sum_{k=n+1}^N  \big(\psi_{N,k}-\tfrac{\sigma_v}{\sigma_u}  - \tfrac{M}{M-2} \hq_{N-k} \psi_{N,k} \big)\tfrac{1}{N}\Big| \leq C \tfrac{(\ln{N})^2}{N},\\
&\big|\nu_{N,n} - \tfrac{\sigma_v\sigma_u}{M(M-2)}\left(1-\tfrac{n}{N}\right)\big|= \Big| \tfrac{\sigma_u ^2}{M(M-2)}\sum_{k=n+1}^N  \big(\psi_{N,k}-\tfrac{\sigma_v}{\sigma_u} + \hq_{N-k} \psi_{N,k} \big)\tfrac{1}{N}\Big| \leq C \tfrac{(\ln{N})^2}{N}.
\end{align*}
The above inequalities yield the desired inequalities for \(\delta_N(t) \) and \(\nu_N(t)\).
%\end{proof}

\medskip

\subsection{Proof of \thmref{thm2}}\label{proof_thm2}
%\begin{proof}[Proof of \thmref{thm2}]
The proof proceeds in parallel with that of \thmref{thm1}. We first show that any linear equilibrium of the form \eqref{I_strategy2} and \eqref{M_strategy2} must be symmetric and take the structure described in the theorem. We then construct the unique solution to the associated recursive system, thereby establishing the unique existence of the linear equilibrium. In contrast to \thmref{thm1}, the informed trader in \thmref{thm2} observes the noise trades, which leads to differences in computations.
   
    {\bf Informed trader's optimality:}
    Suppose that \eqref{value_I2} holds. Substituting \eqref{Delta_v2} and \eqref{clearing1} into the informed trader's optimization problem yields
    \begin{align}
        & \mathbb{E} \Big[  (\tilde{v} - p_n)\, \Delta x_n +\alpha_{n}(\tilde{v}- \bar{v}_{n})^2+\eta_n(\tilde{v} - \bar{v}_n)\Delta u_{n+1}+\xi_n\Delta u_{n+1}^2+\delta_{n} \,\Big|\, \FF_{n-1}\vee \sigma(\tv,\Delta u_n) \Big] \nonumber\\
%        & = \mathbb{E} \Big[  \left(\tilde{v} - \bv_{n-1} - \tfrac{1}{\gamma^\Sigma_n} \left(\Delta x_n +\Delta u_n + r^\Sigma_n\right)\right)\, \Delta x_n\notag\\
%        &\qquad +\alpha_{n}(\tilde{v}- \bar{v}_{n-1}-\psi_n(\Delta w_n-z_n))^2+\eta_n(\tilde{v} - \bar{v}_n)\Delta u_{n+1}+\xi_n\Delta u_{n+1}^2+\delta_{n} \,\Big|\, \FF_{n-1}^I \Big] \nonumber\\
        &=\left(\tilde{v} - \bv_{n-1} - \tfrac{1}{\gamma^\Sigma_n} \left(\Delta x_n +\Delta u_n + r^\Sigma_n\right)\right)\, \Delta x_n \nonumber \\
        &\qquad +\alpha_{n}(\tilde{v}- \bar{v}_{n-1}-\psi_n(\Delta x_n +\Delta u_n-z_n))^2 +\xi_n\sigma_u^2\Delta t+\delta_{n}\label{I_value2}
    \end{align}
    Maximizing the above expression with respect to $\Delta x_n$ gives the optimal trade $\Delta \hat x_n$:
    \begin{equation}
        \Delta \hat x_n = \tfrac{(1-2\alpha_n\psi_n)\gamma_n^\Sigma}{2-2\alpha_n\psi_n^2\gamma^\Sigma_n}(\tilde{v} - \bar v_{n-1}) - \tfrac{1-2\alpha_n\psi_n^2\gamma_n^\Sigma}{2-2\alpha_n\psi_n^2\gamma_n^\Sigma}\Delta u_n - \tfrac{r^\Sigma_n+2\alpha_n\psi_n^2 \gamma_n^\Sigma z_n}{2-2\alpha_n\psi_n^2\gamma_n^\Sigma},\label{I_FOC2}
    \end{equation}
    subject to the second order condition:
    \begin{equation}
        \tfrac{1}{\gamma_n^\Sigma} - \alpha_n\psi_n^2>0.\label{I_SOC2}
    \end{equation}
    By comparing \eqref{I_strategy2} and \eqref{I_FOC2}, we obtain
    \begin{equation}
        \beta_n \Delta t =\tfrac{(1-2\alpha_n\psi_n)\gamma_n^\Sigma}{2-2\alpha_n\psi_n^2\gamma^\Sigma_n},\quad \rho_n =\tfrac{1-2\alpha_n\psi_n^2\gamma_n^\Sigma}{2-2\alpha_n\psi_n^2\gamma_n^\Sigma},\quad z_n = -\tfrac{1}{2}r^\Sigma_n.\label{optimal_z2}
    \end{equation}

{\bf Market maker's optimality} and {\bf market clearing} follow the same steps as in the proof of Theorem~\ref{thm1}, so we omit the details. The second order condition is
\begin{equation}
\tfrac{1}{\gamma_n^\Sigma - \gamma_n^m} > 0 \label{M_SOC2}
\end{equation}
and the resulting equilibrium strategy of each market maker is
\begin{equation}
\gamma_n^m = \tfrac{M-2}{M(M-1)\psi_n} =: \gamma_n,
\quad r_n^m = 0,
\quad 1 \leq m \leq M. \label{zeros4}
\end{equation}

    {\bf The recursive system:}
    Substituting $\gamma_n^m$ from \eqref{zeros4} into \eqref{I_SOC2} and \eqref{M_SOC2} yields \eqref{SOC2}, and substituting it into $\beta_n \Delta t$ and $\rho_n$ in \eqref{optimal_z2} yields the formulas for $\beta_n$ in \eqref{beta_gamma2} and $\rho_n$ in \eqref{nu_rho}, respectively. The expressions in \eqref{psi_Sigma2} are already obtained in \eqref{Sigma_psi2}. 
    % Similar to the derivation of \eqref{I_value_hypothesis} and \eqref{M_value_hypothesis}, substituting the informed trader’s optimal strategy into \eqref{I_value2} yields \eqref{alpha_delta2} and \eqref{eta_xi}, while substituting the market maker’s optimal strategy into \eqref{M_value2} yields $\nu$ in \eqref{nu_rho}:
    Similar to the derivation of \eqref{I_value_hypothesis} and \eqref{M_value_hypothesis}, substituting the informed trader’s optimal strategy into \eqref{I_value2} yields \eqref{alpha_delta2} and \eqref{eta_xi}, while the expression for $\nu$ in \eqref{nu_rho} follows exactly as in the proof of Theorem~\ref{thm1}:
    \begin{align*}
        &\mathbb{E} \Big[  (\tilde{v} - p_n)\, \Delta \hat x_n +\alpha_{n}(\tilde{v}- \bar{v}_{n})^2+\eta_n(\tilde{v} - \bar{v}_n)\Delta u_{n+1}+\xi_n\Delta u_{n+1}^2+\delta_{n} \,\Big|\, \FF_{n-1}\vee \sigma(\tv,\Delta u_n) \Big]\\
        &=  \tfrac{1+\frac{4}{M-2}\alpha_n\psi_n}{4\psi_n \left(\frac{M-1}{M-2}-\alpha_n\psi_n \right)}(\tilde{v}- \bar{v}_{n-1})^2-\tfrac{\frac{M-1}{M-2}+\frac{2}{M-2}\alpha_n\psi_n}{2\left(\frac{M-1}{M-2}-\alpha_n\psi_n\right)}(\tilde{v} - \bar{v}_{n-1})\Delta u_{n}+\tfrac{\left(\frac{M-1}{M-2}\right)^2\psi_n}{4\left(\frac{M-1}{M-2} - \alpha_n\psi_n\right)}\Delta u_{n}^2+\delta_n+ \xi_n\sigma_u^2\Delta t,\\
        &\mathbb{E}\Big[(\tilde{v} - p_n)\Delta \hat y^m_n\,\Big|\,\mathcal{F}_{n-1}\Big]= \tfrac{1}{M(M-2)}\beta_n\Sigma_{n-1}\Delta t.
    \end{align*}
    
      We conclude that any linear equilibrium of the form \eqref{I_strategy2} and \eqref{M_strategy2} must be symmetric and take the structure described in the theorem, with the coefficients satisfying the recursive system \eqref{beta_gamma2}-\eqref{nu_rho} with boundary conditions \(\Sigma_0=\sigma_v^2\), \(\alpha_{N} =\eta_N=\xi_N=\delta_N=\nu_N= 0\) and the inequalities in \eqref{SOC2}. Therefore, to show the existence of a unique linear equilibrium, it only remains to prove that the recursive system has a unique solution.

    {\bf Construction of the unique solution:}
    As in the proof of \thmref{thm1}, we define $q_n$ as
    \begin{equation}
        q_n:=\tfrac{M-2}{M}(1- 2 \alpha_n\psi_n)\quad\text{for}\quad 1\le n\le N.\label{q_def2}
    \end{equation}
   Then, the equation for $\alpha_{n-1}$ in \eqref{alpha_delta2} implies
    \begin{equation}
        \tfrac{\psi_n}{\psi_{n-1}} = \tfrac{2-M+2q_n}{(2-M+Mq_{n-1})(1+q_n)}.\label{q_eq3}
    \end{equation}
    The expressions for \(\psi_n, \Sigma_n, \beta_n\) and \(\rho_n\) in \eqref{beta_gamma2}-\eqref{nu_rho} yield
    \begin{equation}
        \left(\tfrac{\psi_n}{\psi_{n-1}}\right)^2= \tfrac{q_n}{(1+q_{n-1})q_{n-1}}.\label{q_eq4}
    \end{equation}
    We combine \eqref{q_eq3} and \eqref{q_eq4} and obtain the recursive equation for $q_n$:
    \begin{align}
        &f(q_n)=g(q_{n-1})   \quad \textrm{for} \quad 2\leq n \leq N, \label{fg_eq2}\\
        & \textrm{where}\quad f(x):=\tfrac{x(1+x)^2}{\left(1-\frac{2}{M-2}x\right)^2} \quad \textrm{and}\quad  g(x):=\tfrac{x(1+x)}{\left(1-\frac{M}{M-2}x\right)^2}, \label{fg_def2}
    \end{align}
    with boundary condition  $q_N = \tfrac{M-2}{M}$. Also, the equation for $\alpha_{n-1}$ in \eqref{alpha_delta2} and the inequalities in \eqref{SOC2} yield the following bounds for $q_n$:
    \begin{equation}
        -1<q_n<\tfrac{M-2}{M}\quad \text{for}\quad 1\le n\le N-1.\label{q_ineq2}
    \end{equation}
    We observe that $g:\left(-1,\,\frac{M-2}{M}\right)\to \mathbb{R}$ is continuous and strictly increasing. Also, \( g(0)=0\) and \(\lim_{x\to \frac{M-2}{M}} g(x) = \infty\). Therefore, if $q_n \in \left(0,\,\frac{M-2}{M}\right)$, then $q_{n-1}\in \left(0,\,\frac{M-2}{M}\right)$ is uniquely determined by \eqref{fg_eq2}. By induction, we conclude that there exists a unique sequence $\{q_n\}_{n=1}^N$ satisfying \eqref{fg_eq2} and \eqref{q_ineq2} with $q_N = \frac{M-2}{M}$. The sequence also satisfies $q_n\in \left(0,\,\frac{M-2}{M}\right)$ for $1\le n \le N-1$.

    Finally, the equations in \eqref{beta_gamma2}, \eqref{psi_Sigma2}, \eqref{SOC2}, and \eqref{q_def2} yield the following expressions:
    \begin{align}
        \Sigma_n&=\tfrac{1}{1+q_n}\Sigma_{n-1} = \cdots = \sigma_v^2 \prod_{k=1}^n \tfrac{1}{1+q_k},\label{Sigma_q2}\\
        \psi_n &= \sqrt{\tfrac{\psi_n \beta_n \Sigma_n}{\sigma_u^2(1-\rho_n)^2}} = \tfrac{M}{M-1}\sqrt{\tfrac{q_n(1+q_n) \Sigma_n}{\sigma_u^2\Delta t }},\label{psi_q2}\\
        \alpha_n&=\tfrac{1}{2\psi_n}(1-\tfrac{M}{M-2} q_n),\label{alpha_q2}
    \end{align}
    and the coefficients \(\beta_n\), \(\gamma_n\), \(\delta_n\), $\eta_n$, $\xi_n$, $\rho_n$, and \(\nu_n\) can likewise be expressed in terms of  \(\{q_n\}_{n=1}^N\). Therefore, the unique existence of \(\{q_n\}_{n=1}^N\) implies the unique existence of the solution \(\{  \beta_n, \gamma_n, \rho_n, \psi_n \}_{n=1}^N\) and \(\{  \alpha_n, \delta_n, \eta_n, \xi_n, \nu_n, \Sigma_n \}_{n=0}^N\) to the recursive system.
%\end{proof}

\medskip

\subsection{Proof of \thmref{asympthm_2}}\label{proof_asympthm_2}
%\begin{proof}[Proof of \thmref{asympthm_2}]
Let $f$ and $g$ be as in \eqref{fg_def2}. The analysis in the proof of \thmref{thm2} shows that there exists a unique sequence \(\{\hq_n\}_{n\geq 1}\subset (0,\,\tfrac{M-2}{M})\) such that
\begin{align*}
f(\hq_{n-1}) = g(\hq_n) \quad\text{for }\hq_0:= \tfrac{M-2}{M}\text{ and }n\ge 1. %\label{hq_def}
\end{align*}
Notice that \(q_n=\hq_{N-n}\) for \(1\leq n \leq N\) with \(\{q_n\}_{n=1}^N\) in \eqref{q_def2}. We observe that for \(x\in (0,\tfrac{M-2}{M})\),
\begin{align*}
    f(x) - g\big(\tfrac{x}{1+x}\big) &= \tfrac{x^3}{\left(1-\frac{2}{M-2}x\right)^2}>0,\\
    g\big(\tfrac{2x}{2+x}\big) - f(x) &= \tfrac{x^2\big(-\big(\frac{M+2}{M-2}\big)^2x^3+\frac{2M(M-4)}{(M-2)^2}x^2+3x+2\big)}{\big(2-\frac{M+2}{M-2}x\big)^2\big(1-\frac{2}{M-2}x\big)^2}>0, \\
    g\big(\tfrac{x}{1+x-x^2}\big) - f(x) &= \tfrac{x^4\left(-x^3-\frac{2M}{M-2}x^2+\frac{M^2-12M+12}{(M-2)^2}x+\frac{4(M-1)}{M-2}\right)}{\left(1-\frac{2}{M-2}x-x^2\right)^2\left(1-\frac{2}{M-2}x\right)^2}>0,
\end{align*}    
where the second inequality follows from the fact that the cubic polynomial in the numerator is positive at \(x=0\) and \(\frac{M-2}{M}\), with a positive derivative at \(x=0\); the final inequality follows from the fact that the cubic polynomial in the numerator is positive at \(x=0\) and \(\frac{M-2}{M}\), and is concave on the interval \(x\in (0, \frac{M-2}{M})\).
The above inequalities imply that
    \begin{align*}
        g(\tfrac{\hq_{n-1}}{1+\hq_{n-1}}) <f(\hq_{n-1})=g(\hq_n) <\min \big\{g\big(\tfrac{\hq_{n-1}}{1+\hq_{n-1}-\hq_{n-1}^2}\big),\,g\big(\tfrac{2\hat q_{n-1}}{\hat{q}_{n-1}+2}\big)\big\}\quad \text{for}\quad n\ge 1. 
    \end{align*}
    Since \(g\) is strictly increasing, we obtain
    \begin{align}
        \tfrac{\hq_{n-1}}{1+\hq_{n-1}}< \hq_n <\min \big\{\tfrac{\hq_{n-1}}{1+\hq_{n-1}-\hq_{n-1}^2},\,\tfrac{2\hat q_{n-1}}{2+\hat{q}_{n-1}}\big\} \quad \textrm{for}\quad n\geq 1. \label{hq_ineq2}
    \end{align}
    The above inequalities imply that 
    \begin{align}
        &\tfrac{1}{\hq_n}<1+\tfrac{1}{\hq_{n-1}}<\cdots<n+\tfrac{1}{\hq_0} \le n+3,\notag \\
        &\tfrac{1}{\hq_n}>\tfrac{1}{2}+\tfrac{1}{\hat q_{n-1}}>\cdots>\tfrac{n}{2}+\tfrac{1}{\hat q_0}>\tfrac{n}{2}+1,\label{hq_big2}\\
        &\tfrac{1}{\hat{q}_n}
        >1+\tfrac{1}{\hat q_{n-1}}-\hat{q}_{n-1}
        >\cdots
        >n+\tfrac{1}{\hat q_0}-\sum_{k=0}^{n-1}\hat{q}_{k}
        >n+\tfrac{1}{\hat q_0} - \hat q_0 - \sum_{k=1}^{n-1}\tfrac{2}{k+2}
        %>n+1-\sum_{k=0}^{n-1}\tfrac{2}{k+2}
        >n+1-2\ln(n+1),\notag
    \end{align}
    where the penultimate inequality is due to \eqref{hq_big2}. Therefore,
    \begin{align}
        \tfrac{1}{n+3}<\hq_n<\tfrac{1}{n+1-2\ln(n+1)} \quad \textrm{for}\quad n\geq 1.\label{hq_bounds2}
    \end{align}
    Throughout this proof, \(C>0\) denotes a generic constant independent of \((N,n,t,c)\), while \(C(c)\) denotes a generic constant independent of \((N,n,t)\) but possibly dependent on \(c\).  Both \(C\) and \(C(c)\) may depend on \(M\), \(\sigma_v\), and \(\sigma_u\). We also note that the assumption \(N\geq 2\) is imposed in the statement.
By \eqref{hq_bounds2}, we have
    \begin{equation}
        |n\hq_n-1|\leq C\tfrac{\ln{n}}{n} \quad \text{for}\quad n\geq 2. \label{hq_rate2}
    \end{equation}

    By substituting the expression for \( q_n = \hat{q}_{N-n} \) in \eqref{q_def2} into the definitions of \( \eta_n \) in \eqref{eta_xi} and \( \rho_n \) in \eqref{nu_rho}, we obtain
    \begin{align}
        \eta_{N,n}+1 =\tfrac{M-1}{M-2}\cdot\tfrac{\hat{q}_{N-n-1}}{1+\hat{q}_{N-n-1}}\quad\text{and}\quad \rho_{N,n} - \tfrac{1}{M} =\tfrac{M-1}{M} \cdot \tfrac{\hat{q}_{N-n}}{1+\hat{q}_{N-n}}. \label{rho_q}
    \end{align}
    Using the bound in \eqref{hq_bounds2} with these equations, we obtain
    \begin{equation*}
        \left|\eta_N(t)+1\right|, \,\, \left|\rho_N(t)-\tfrac{1}{M}\right| \leq C(c)\tfrac{1}{N}\quad \text{for} \quad t\in [0,c]. 
    \end{equation*}
    
For $2\leq n \leq N$, \eqref{Sigma_q2} and \eqref{hq_ineq2} imply that
    \begin{equation*}
        \Sigma_{N,n}-\Sigma_{N,n-1}= -\tfrac{\hq_{N-n}}{\hq_{N-n}+1} \Sigma_{N,n-1} > -\hq_{N-n+1} \Sigma_{N,n-1}=\Sigma_{N,n-1}-\Sigma_{N,n-2}.
    \end{equation*}
    The above inequality yields a lower bound for $\Sigma_{N,n}$: for $1\leq n \leq N$,
    \begin{align}
        \Sigma_{N,n}
        = \Sigma_{N,0} + \sum_{i=1}^n \left( \Sigma_{N,i}-\Sigma_{N,i-1} \right) 
        &> \sigma_v^2 + n\left( \Sigma_{N,1}-\Sigma_{N,0} \right)
        = \sigma_v^2 \left(1-\tfrac{n}{N} \right) + \tfrac{\sigma_v^2 n}{N}\cdot \tfrac{1-(N-1)\hq_{N-1}}{1+\hq_{N-1}}\nonumber \\
        &> \sigma_v^2 \left(1-\tfrac{n}{N} \right) -C\tfrac{\ln{N}}{N}, \label{Sigma_high2}
    \end{align}
    where the last inequality is due to \eqref{hq_rate2}. An upper bound for $\Sigma_{N,n}$ is obtained by \eqref{hq_bounds2}: for $1\le n\le N$,
    \begin{align}
        \Sigma_{N,n}=\sigma_v^2 \prod_{i=1}^n \tfrac{1}{1+\hq_{N-i}} <\sigma_v^2 \prod_{i=1}^n \tfrac{N-i+3}{N-i+4} = \sigma_v^2 \big(1- \tfrac{n}{N+3}\big). \label{Sigma_low2}
    \end{align}
    Combining \eqref{Sigma_high2} and \eqref{Sigma_low2}, we obtain
    \begin{equation}
        \sigma_v^2 \left(1-\tfrac{n}{N} \right) -C\tfrac{\ln{N}}{N}<\Sigma_{N,n}< \sigma_v^2 \big(1- \tfrac{n}{N+3}\big) \quad \textrm{for}\quad 1\leq n \leq N. \label{Sigma_bounds2}
    \end{equation}
    Since \(\Sigma_N(t):=\Sigma_{N,\floor{Nt}}\), the above inequalities imply that
    \begin{equation}
        \left| \Sigma_N(t) -\sigma_v^2(1-t)  \right|  \leq C\tfrac{\ln{N}}{N}  \quad \text{for} \quad t\in [0,1]. \label{Sigma_converge2}
    \end{equation}
    %The relations \eqref{q_eq3} and \eqref{hq_ineq2} imply $\psi_{N,n}> \psi_{N,n-1}$ for $1\le n\le N-1$. From \eqref{psi_q2} and \eqref{hq_bounds2}, we obtain $\psi_{N,0}>\frac{\sigma_v}{\sigma_u}$. Combining these relations, we get $\psi_{N,n}>\frac{\sigma_v}{\sigma_u}$ for $1\le n\le N-1$. The inequalities in \eqref{hq_bounds2} and \eqref{Sigma_bounds2} imply that for \(1\leq n \leq N-1\),

    The inequalities in \eqref{hq_bounds2} and \eqref{Sigma_bounds2} imply that for \(1\leq n \leq N-1\),
    \begin{align*}
        &N\hat{q}_{N-n}\Sigma_{N,\,n-1}-\sigma_v^2<\tfrac{N}{N-n+1-2\ln(N-n+1)}\sigma_v^2\big(1-\tfrac{n-1}{N+3}\big)-\sigma_v^2<C\tfrac{\ln (N-n+1)}{N-n+1}\\
        &N\hat{q}_{N-n}\Sigma_{N,\,n-1}-\sigma_v^2>\tfrac{N}{N-n+3}\big(\sigma_v^2 \left(1-\tfrac{n-1}{N} \right) -C\tfrac{\ln{N}}{N}\big) - \sigma_v^2>-C\tfrac{\ln N}{N-n+1}.
    \end{align*}
    The expressions of $\psi_n$ in \eqref{psi_q2} and $\Sigma_n$ in \eqref{Sigma_q2} and the above inequalities yield
    \begin{equation}
        -C\tfrac{\ln N}{N-n+1}<\psi_{N,\,n}^2 - \big(\tfrac{\sigma_vM}{\sigma_u(M-1)}\big)^2<C\tfrac{\ln (N-n+1)}{N-n+1}\quad \text{for}\quad 1\le n\le N-1.\label{psi_bounds2}
    \end{equation}
    Since $\psi_{N}(t):=\psi_{N,\lfloor Nt \rfloor}$, the above inequalities imply that
    \begin{equation}
        \big|\psi_N(t) - \tfrac{\sigma_vM}{\sigma_u(M-1)}\big|<C(c)\tfrac{\ln N}{N}\quad \text{for}\quad t \in [0,c].\label{rates3}
    \end{equation}

    Similarly, the expression in \eqref{alpha_q2} and the inequalities in \eqref{hq_bounds2} and \eqref{rates3} yield
    \begin{align*}
        \big| \alpha_N(t) - \tfrac{\sigma_u(M-1)}{2\sigma_vM} \big|
        =\tfrac{1}{2} \Big| \tfrac{1}{\psi_N(t)}\big(1- \tfrac{M}{M-2} \hq_{N-\floor{Nt}}\big) -  \tfrac{\sigma_u(M-1)}{\sigma_vM}  \Big| \leq C(c)\tfrac{\ln{N}}{N}  \quad \textrm{for} \quad t\in [0,c]. 
    \end{align*}
    The expressions in \eqref{beta_gamma2} and \eqref{eta_xi} and the inequalities in \eqref{hq_rate2} and \eqref{rates3} imply that for \(t\in [0,c]\),
    \begin{align*}
        &\big|\beta_N(t) - \tfrac{\sigma_u(M-1)}{\sigma_vM(1-t)} \big|  =\Big| \tfrac{(N-\floor{Nt}) \hq_{N-\floor{Nt}}}{(1+\hq_{N-\floor{Nt}})\psi_N(t)}\cdot \tfrac{1}{1-\frac{\floor{Nt}}{N}}- \tfrac{\sigma_u(M-1)}{\sigma_vM(1-t)} \Big|  \leq C(c)\tfrac{\ln{N}}{N},\\
        &\big| \gamma_N(t) - \tfrac{(M-2)\sigma_u}{M^2\sigma_v} \big| =\tfrac{(M-2)}{M(M-1)} \big|  \tfrac{1}{\psi_N(t)}- \tfrac{\sigma_u(M-1)}{\sigma_vM} \big|  \leq C(c)\tfrac{\ln{N}}{N},\\
        &\big|\xi_{N}(t) - \tfrac{\sigma_v(M-1)}{2\sigma_u(M-2)}\big| = \tfrac{(M-1)^2}{2M(M-2)}\big|\tfrac{\psi_{N,\,\lfloor Nt \rfloor +1}}{1+\hat{q}_{N-\lfloor Nt \rfloor -1}}-\tfrac{\sigma_v M}{\sigma_u (M-1)}\big| \leq C(c)\tfrac{\ln{N}}{N}.
    \end{align*}

    The inequalities in \eqref{hq_bounds2} and \eqref{psi_bounds2} yield
    \begin{align*}
        &\Big|\sum_{k=n+1}^N\big(\tfrac{\psi_{N,k}}{1+\hat{q}_{N-k}}-\tfrac{\sigma_vM}{\sigma_u(M-1)}\big)\Big|
 %       =\Big|\sum_{k=n+1}^N\big(\tfrac{1}{1+\hat{q}_{N-k}}\big(\psi_{N,\,k} - \tfrac{\sigma_vM}{\sigma_u(M-1)}\big)-\tfrac{\sigma_vM}{\sigma_u(M-1)}\tfrac{\hat{q}_{N-k}}{1+\hat{q}_{N-k}}\big)\Big|\\
        <\sum_{k=n+1}^NC\tfrac{\ln N}{N-k+1}<C(\ln N)^2.
 %     &  \Big|\sum_{k=n+1}^N\big((1+\hat{q}_{N-k})\psi_{N,k} - \tfrac{\sigma_v M}{\sigma_u(M-1)}\big)\Big|<C(\ln N)^2.
    \end{align*}
    The expressions in \eqref{psi_Sigma2}, \eqref{alpha_delta2}, \eqref{Sigma_q2}, \eqref{alpha_q2}, and the boundary conditions $\delta_{N,N}=\xi_{N,N}=\nu_{N,N}=0$ and the above inequalities imply that
    \begin{align*}
        &\big|\delta_{N,n} - \tfrac{\sigma_v\sigma_u(M-1)}{2(M-2)}\big(1-\tfrac{n+1}{N}\big)\big| = \Big|\tfrac{\sigma_u^2(M-1)^2}{2M(M-2)}\sum_{k=n+2}^N\big(\tfrac{\psi_{N,k}}{1+\hat{q}_{N-k}}-\tfrac{\sigma_vM}{\sigma_u(M-1)}\big)\tfrac{1}{N}\Big|\le C\tfrac{(\ln N)^2}{N},\\
        &\big|\nu_{N,n} - \tfrac{(M-1)\sigma_v\sigma_u}{M^2(M-2)}\big(1-\tfrac{n}{N}\big)\big|=\Big|\tfrac{(M-1)^2\sigma_u^2}{M^3(M-2)}\sum_{k=n+1}^N\big(\tfrac{\psi_{N,k}}{1+\hat{q}_{N-k}} - \tfrac{\sigma_v M}{\sigma_u(M-1)}\big)\tfrac{1}{N}\Big|\le C\tfrac{(\ln N)^2}{N}.
    \end{align*}
 The above inequalities yield the desired inequalities for \(\delta_N(t) \) and \(\nu_N(t)\).      
% \end{proof}

\medskip 
 
\subsection{Proof of \thmref{conti_thm1}} \label{proof_conti_thm1}

{\color{blue}Throughout this proof, (i)--(iii) refer to the conditions in Definition~\ref{def_conti1}, and we use the standing assumptions of Subsection~3.2, namely $\hat\rho\neq1$, $\hat\gamma^\Sigma\neq0$, $\hat\gamma^{-m}\neq0$ and the integrability conditions stated after Definition~\ref{def_conti1}. We first derive an identity for the market makers' objective, then verify part (1), and finally prove part (2).

{\bf An identity for the market makers' objective:}
Let $(\hat\Theta,\hat\psi)$ be a linear strategy profile and a linear belief rule, and let $\hat x$, $\hat w$ and $\bv$ be as in Definition~\ref{def_conti1}. 
By the standing assumption on \eqref{conti_x}--\eqref{bv_SDE} in Subsection~3.2, $\hat x$ is continuous on $[0,1]$, hence so are $\hat w$ and $\bv$, and
\begin{align*}
d[\hat w,\hat w]_t=(1-\hat\rho(t))^2\sigma_u^2\,dt,\qquad d[y,\bv]_t=\hat\psi(t)\,d[y,\hat w]_t
\end{align*}
for every semimartingale $y$. Suppose that $\bv_t=\bE[\tv|\FF^M_t]$ for $t\in[0,1]$ and $\bv_1=\tv$, and set $\hat\kappa^m(t):=\tfrac{1}{2}\big(\hat\psi(t)\hat\gamma^{-m}(t)-1\big)$ and $(\hat\kappa^m\cdot\hat w)_t:=\int_0^t\hat\kappa^m(s)\,d\hat w_s$. For arbitrary $y\in\mathcal A^M(\hat x)$, we compute:
\begin{align}
&\bE\Big[\int_0^1(\tv-\bv_{t-})\,dy_t-\tfrac{1}{\hat\gamma^{-m}(t)}\,d[y,y+\hat w]_t \Big] \nonumber\\
&=\bE\Big[\int_0^1 y_{t-}\,d\bv_t+\int_0^1\tfrac{\hat\kappa^m(t)^2}{\hat\gamma^{-m}(t)}\,d[\hat w,\hat w]_t-\int_0^1\tfrac{1}{\hat\gamma^{-m}(t)}\,d\big[y-\hat\kappa^m\cdot\hat w,\,y-\hat\kappa^m\cdot\hat w\big]_t \Big] \nonumber\\
&=\bE\Big[\int_0^1\tfrac{\hat\kappa^m(t)^2}{\hat\gamma^{-m}(t)}\,d[\hat w,\hat w]_t\Big]
-\bE\Big[\int_0^1\tfrac{1}{\hat\gamma^{-m}(t)}\,d\big[y-\hat\kappa^m\cdot\hat w,\,y-\hat\kappa^m\cdot\hat w\big]_t\Big], \label{MM_identity}
\end{align}
where the first equality follows from integration by parts together with $d[y,\bv]_t=\hat\psi(t)\,d[y,\hat w]_t$, $\bv_1=\tv$ and $\hat\psi-\tfrac{1}{\hat\gamma^{-m}}=\tfrac{2\hat\kappa^m}{\hat\gamma^{-m}}$, and the second equality is due to the martingale property of $\int_0^{\cdot}y_{t-}\,d\bv_t$, which is a square-integrable martingale since $\bv$ is a square-integrable $\{\FF^M_t\}$-martingale with $d[\bv,\bv]_t=\hat\psi(t)^2(1-\hat\rho(t))^2\sigma_u^2\,dt$, $\hat\psi$ and $\hat\rho$ are bounded, and $y\in\mathcal A^M(\hat x)$.

\medskip

We now verify part (1). Let the coefficients be as in \eqref{conti_eq1} with bounded $\{\FF^M_t\}$-predictable intercepts $r^1,\dots,r^M$, and write $\gamma:=\gamma^m$, so that $\gamma^\Sigma=M\gamma$ and $\gamma^{-m}=(M-1)\gamma$. Since $z=0$ and $\psi$ is constant, \eqref{bv_SDE} gives $\bv^{\,w}=\psi\,w$ for every order flow $w$; in particular, $\bv=\psi\,\hat w$.}

{\bf Filtering equation:}
From \eqref{conti_x}, \eqref{bv_SDE} and \eqref{conti_eq1}, the dynamics of \(\bv_t\) under the informed trader's strategy \(\hat x_t\) are given by
\begin{align*}
d\bv_t =  \psi(d\hat x_t + du_t)= \psi \beta(t) (\tv - \bv_t ) dt + \psi (1-\rho) du_t = \tfrac{\tv-\bv_t}{1-t}dt + \tfrac{\sigma_v}{\sigma_u} du_t, \quad t\in [0,1).
\end{align*}
This SDE implies that, under the filtration of the informed trader, the process \(\{\bv_t\}_{t\in [0,1]}\) is a Brownian bridge with volatility \(\sigma_v\), starting at \(0\) and conditioned to reach \(\tv\) at time \(t=1\) (see Karatzas and Shreve \cite{KS1991} chapter 5.6.B). Its explicit expression is
\begin{align}
\bv_t = 
\begin{cases}
\tv \, t + \tfrac{\sigma_v}{\sigma_u} (1-t) \int_0^t \tfrac{1}{1-s}du_s, & t\in [0,1)\\
\tv , & t=1
\end{cases}. \label{BB1}
\end{align}
The representation \eqref{BB1}, together with \(\bv_t = \psi (\hat x_t + u_t)\), yields the expression for \(\hat x_t\) in \eqref{x_explicit}.

Since \(\psi, \beta, \Sigma\), and \(\rho\) satisfy the system \eqref{psi_Sigma_ODE}, {\color{blue}the Kalman--Bucy characterization in Subsection~3.2 shows that} when the informed trader follows the strategy \(\hat x_t\), the filtering equation \(\bv_t= \bE[\tv|\FF_t^M]\) holds {\color{blue}for $t\in[0,1]$; moreover, $\bv_1=\tv$ and $\Sigma(t)=\bE[(\tv-\bv_t)^2]$ by \eqref{BB1}. Since $\gamma^m/\gamma^\Sigma=\tfrac{1}{M}$, the trade processes \eqref{conti_y} with the schedules $\{(\gamma^m,r^m)\}_{m=1}^M$ are exactly \eqref{y_family}, so condition (i) holds.}

We now verify that \(\hat x \in \mathcal{A}^I\) and \(\hat y^m \in \mathcal{A}^M(\hat x)\). From \eqref{x_explicit}, \eqref{BB1} {\color{blue}and \eqref{y_family}}, we obtain
\begin{align*}
&\bE\Big[\int_0^1 \hat x_{t}^2 dt \Big| \tv \Big] \leq 
\bE \Big[ 3\int_0^1 \Big( \Big(\tfrac{1}{\psi}\tv t\Big)^2   + \Big( \tfrac{\sigma_v}{\psi \sigma_u} (1-t) \int_0^t \tfrac{1}{1-s}du_s\Big)^2 + u_t^2 \Big) dt  \Big| \tv \Big] <\infty,
\\
&{\color{blue}\bE\Big[\int_0^1 (\hat{y}^m_t)^2 dt  \Big] \leq \tfrac{2}{M^2 \psi^2} \bE\Big[\int_0^1 \bv_t^2 dt  \Big] + 2\,\bE\Big[\int_0^1\Big(\int_0^t\big(r^m(s)-\tfrac{1}{M}r^\Sigma(s)\big)ds\Big)^2dt\Big]<\infty,}
\end{align*}
{\color{blue}where $\bE[\bv_t^2]=\sigma_v^2 t$ by \eqref{BB1} and the intercepts are bounded.}

{\bf Informed trader's optimality:}
Define the function $J^I (t, \bv, \tv)$ by 
\begin{align}
J^I (t, \bv, \tv):= \tfrac{(M-1)\sigma_u}{2M\sigma_v}(\tv - \bv)^2 +  \tfrac{(M-1)\sigma_v\sigma_u}{2(M-2)}(1-t).\label{JI}
\end{align}
For convenience, we omit the \(\tv\) argument in \(J^I(t, \bv,\tv)\). As usual, \(J^I_t, J^I_{\bv}, J^I_{\bv\bv}\) denote partial derivatives. For arbitrary \(x\in \mathcal{A}^I\) {\color{blue}with $w:=x+u$, the belief process in (ii) is $\bv^{\,w}=\psi w$, which we denote by $\bv$ below. Then} equations \eqref{bv_SDE} and \eqref{JI} imply:
\begin{equation}
\begin{split}\label{quad}
&d[x, w]_t = d[x,x]_t^c + (\Delta x_t)^2 + d[x,u]_t,\\
&d[\bv,\bv]^c_t  = \psi^2 \big(  d[x,x]_t^c + 2 d[x,u]_t + \sigma_u^2 dt  \big),\\
&J^I(t,\bv_t)-J^I(t,\bv_{t-}) - J^I_{\bv} (t, \bv_{t-}) \Delta \bv_t=  \tfrac{\psi}{2}(\Delta x_t)^2,
\end{split}
\end{equation}
where $\Delta x_t := x_{t} - x_{t-}$ and \([\cdot,\cdot]^c\) denotes the continuous part of the quadratic covariation process \([\cdot,\cdot]\) (see, e.g., p.70 in Protter \cite{P2005}). Applying \ito's formula yields:
\begin{align*}
&J^I(1,\bv_1) + \int_0^1 (\tv-\bv_{t-})dx_t - \tfrac{1}{\gamma^\Sigma (t)} d[x,w]_t\\
& = J^I(0, 0) + \int_0^1 J^I_t(t, \bv_{t-}) dt  + J^I_{\bv}(t, \bv_{t-}) d\bv_t + \tfrac{1}{2}J^I_{\bv \bv}(t, \bv_{t-}) d[\bv,\bv]^c_t  +(\tv-\bv_{t-})dx_t - \tfrac{1}{M\gamma} d[x,w]_t\\
&\qquad \qquad\qquad+ \sum_{0\leq t \leq 1 } J^I(t, \bv_t) - J^I(t,\bv_{t-}) - J^I_{\bv}(t,\bv_{t-})\Delta \bv_t \\
&=J^I(0, 0) + \int_0^1 \left( -\tfrac{(M-1)\sigma_u\sigma_v}{2(M-2)} +\tfrac{\psi \sigma_u^2}{2} - \tfrac{(M\gamma \psi - 1)^2 \sigma_u^2}{2M \gamma (M\gamma \psi -2)} \right) dt  - (\tv- \bv_{t-}) du_t \\
&\qquad \qquad\qquad - \left(\tfrac{1}{M\gamma}-\tfrac{\psi}{2} \right) \Big( \left[ x+\tfrac{M\gamma \psi - 1}{M \gamma \psi -2}u, x+\tfrac{M\gamma \psi - 1}{M \gamma \psi -2}u \right]_1^c
  +    \sum_{0\leq t \leq 1 } (\Delta x_t)^2 \Big)\\
  &=J^I(0, 0) -  \int_0^1(\tv- \bv_{t-}) du_t 
   -\tfrac{M^2 \sigma_v}{2(M-1)(M-2)\sigma_u} \Big( [x + \tfrac{1}{M} u, x+ \tfrac{1}{M} u]_1^c + \sum_{0\le t\le 1}(\Delta x_t)^2 \Big),
\end{align*}
where the second equality follows from \eqref{quad}, and the third from direct substitution of coefficients in \eqref{conti_eq1}. 
Since $x \in \mathcal{A}^I$ and $\bv_t = \psi w_t$, $\bE[\int_0^1 (\tv-\bv_{t-})^2\,dt | \tv] < \infty$. By the martingale property of \ito\ integrals, $\bE[\int_0^1 (\tv-\bv_{t-})\,du_t | \tv] = 0$. Taking conditional expectation given \(\tv\), we obtain:
\begin{align}
\bE\Big[ \int_0^1 (\tv-\bv_{t-})dx_t - \tfrac{1}{\gamma^\Sigma (t)} d[x,w]_t  \, \Big| \tv \Big] &\leq J^I(0,0) - \tfrac{(M-1)\sigma_u}{2M\sigma_v} \bE [ (\tv - \bv_1)^2  \, | \tv ] 
\leq J^I(0,0), \label{terminal_condition}
\end{align}
where the first inequality becomes an equality if and only if \(x_t\) is continuous and \( [x + \tfrac{1}{M} u, x+ \tfrac{1}{M} u]_1^c=0\), and the second inequality becomes an equality if and only if \(\bv_1=\tv\). Since \(\hat x_t\in \mathcal{A}^I \) is continuous and satisfies \eqref{conti_x}, the first condition is satisfied. Moreover, the strategy yields \eqref{BB1}, which ensures \(\bv_1=\tv\). Therefore, both conditions hold under \(\hat x_t\), {\color{blue}which proves (ii)}. The ex-ante expected profit of the informed trader is
\begin{align*}
\Pi^I=\bE[J^I(0,0,\tv)]= \tfrac{(M-1)^2}{M(M-2)} \sigma_v \sigma_u.
\end{align*}

{\color{blue}
{\bf Market makers' optimality:}
Since $\bv_t=\bE[\tv|\FF^M_t]$ and $\bv_1=\tv$ under $\hat x$, the identity \eqref{MM_identity} applies with $\hat\psi=\psi$, $\hat\rho=\rho$ and $\hat\gamma^{-m}=(M-1)\gamma$, for which $\hat\kappa^m=\tfrac{1}{2}\big(\psi(M-1)\gamma-1\big)=-\tfrac{1}{M}$. Hence, for arbitrary $y\in\mathcal A^M(\hat x)$,
\begin{align*}
\bE\Big[\int_0^1(\tv-\bv_{t-})\,dy_t-\tfrac{1}{(M-1)\gamma}\,d[y,y+\hat w]_t\Big]
=\tfrac{(M-1)\sigma_v\sigma_u}{M^2(M-2)}-\tfrac{1}{(M-1)\gamma}\,\bE\big[y+\tfrac{1}{M}\hat w,\,y+\tfrac{1}{M}\hat w\big]_1
\le\tfrac{(M-1)\sigma_v\sigma_u}{M^2(M-2)},
\end{align*}
where the inequality becomes an equality if and only if $[y+\tfrac{1}{M}\hat w,\,y+\tfrac{1}{M}\hat w]_1=0$. Since $\hat y^m_t+\tfrac{1}{M}\hat w_t=\int_0^t\big(r^m(s)-\tfrac{1}{M}r^\Sigma(s)\big)ds$ is continuous and of finite variation, $\hat y^m$ attains the maximum. This proves (iii), and the ex-ante expected profit of each market maker is $\Pi^M$ in \eqref{Pi}.

Finally, $\bv=\psi\hat w$ and $\hat x$ are determined by \eqref{conti_x}--\eqref{bv_SDE}, which involve only $\beta,\rho,z$ and $\psi$, and $\Pi^I$ and $\Pi^M$ do not involve the intercepts. Since $\hat y^m_t-\hat y^\ell_t=\int_0^t\big(r^m(s)-r^\ell(s)\big)ds$ by \eqref{y_family}, the trades coincide if and only if $r^m=\tfrac{1}{M}r^\Sigma$ for all $m$, in which case $\hat y^m=-\tfrac{1}{M}\hat w$. This completes the proof of part (1).

\medskip

We now prove part (2). Let $(\hat\Theta,\hat\psi)$ be a continuous-time linear equilibrium with associated processes $\hat x$, $\hat w$, $\bv$ and $\hat y^1,\dots,\hat y^M$; recall that $\hat x$, $\hat w$ and $\bv$ are continuous.

{\bf Rational beliefs:}
Let $\mu_t:=\bE[\tv|\FF^M_t]$ and, for $n\in\N$, $y_t:=\int_0^t n\,\sgn(\mu_s-\bv_s)\,ds\in\mathcal A^M(\hat x)$. Since $[y,y]=[y,\hat w]=0$ and $\sgn(\mu_t-\bv_t)$ is $\FF^M_t$-measurable, its objective in (iii) is $n\,\bE[\int_0^1|\mu_t-\bv_t|\,dt]$, which by (iii) is bounded above by the finite objective value of $\hat y^m$. Letting $n\to\infty$ yields $\bE[\int_0^1|\mu_t-\bv_t|\,dt]=0$, so that $\bv_t=\mu_t$ for all $t\in[0,1)$ by right-continuity. Since $\hat w$ is continuous, $\FF^M_1=\bigvee_{t<1}\FF^M_t$, and hence $\bv_1=\lim_{t\uparrow1}\mu_t=\mu_1$. Therefore, $\bv_t=\bE[\tv|\FF^M_t]$ for all $t\in[0,1]$.

{\bf Full revelation:}
Let $\epsilon:=\tfrac{1}{2}|\hat\gamma^\Sigma(1)|$, and let $\tilde x_t:=\hat x_t$ for $t\in[0,1)$ and $\tilde x_1:=\hat x_1+\epsilon(\tv-\bv_1)$. Since $\epsilon$ and $\bv_1$ are $\FF^I_1$-measurable, we have $\tilde x\in\mathcal A^I$, and the order flow $\tilde w:=\tilde x+u$ coincides with $\hat w$ on $[0,1)$, so that $\bv^{\,\tilde w}_{t-}=\bv_{t-}$ for $t\in[0,1]$. Therefore, the objective in (ii) at $\tilde x$ exceeds that at $\hat x$ by
\begin{align*}
\bE\Big[(\tv-\bv_{1})\Delta\tilde x_1-\tfrac{1}{\hat\gamma^\Sigma(1)}(\Delta\tilde x_1)^2\,\Big|\,\tv\Big]
=\bE\Big[\epsilon\Big(1-\tfrac{\epsilon}{\hat\gamma^\Sigma(1)}\Big)(\tv-\bv_1)^2\,\Big|\,\tv\Big]
\ge\tfrac{1}{4}\,\bE\big[|\hat\gamma^\Sigma(1)|(\tv-\bv_1)^2\,\big|\,\tv\big],
\end{align*}
where we used $1-\epsilon/\hat\gamma^\Sigma(1)\in\{\tfrac{1}{2},\tfrac{3}{2}\}$. Since $\hat\gamma^\Sigma(1)\neq0$, the right-hand side is strictly positive unless $\bv_1=\tv$, whereas it must be nonpositive by (ii). Hence $\bv_1=\tv$, which proves (a).

{\bf Symmetric slopes:}
By (a), the identity \eqref{MM_identity} holds for every $y\in\mathcal A^M(\hat x)$. If $\hat\gamma^{-m}<0$ on a set $A\subset[0,1]\times\Omega$ of positive $dt\otimes d\PP$-measure, then for $n\in\N$, $y:=\hat\kappa^m\cdot\hat w+n\int_0^{\cdot}1_A\,d\hat w_t\in\mathcal A^M(\hat x)$ has the objective value
\begin{align*}
\bE\Big[\int_0^1\tfrac{\hat\kappa^m(t)^2}{\hat\gamma^{-m}(t)}\,d[\hat w,\hat w]_t\Big]+n^2\,\bE\Big[\int_0^1 1_A\,\tfrac{(1-\hat\rho(t))^2\sigma_u^2}{-\hat\gamma^{-m}(t)}\,dt\Big],
\end{align*}
where the second expectation is strictly positive since $\hat\rho\neq1$. Letting $n\to\infty$ contradicts (iii). Hence $\hat\gamma^{-m}>0$ $dt\otimes d\PP$-a.e., and by \eqref{MM_identity}, $y\in\mathcal A^M(\hat x)$ attains the maximum in (iii) if and only if $[y-\hat\kappa^m\cdot\hat w,\,y-\hat\kappa^m\cdot\hat w]_1=0$. On the other hand, by (i) and \eqref{conti_y}, $\hat y^m=\big(-\tfrac{\hat\gamma^m}{\hat\gamma^\Sigma}\big)\cdot\hat w+\int_0^{\cdot}\big(\hat r^m(t)-\tfrac{\hat\gamma^m(t)}{\hat\gamma^\Sigma(t)}\hat r^\Sigma(t)\big)dt$. Applying the above to $y=\hat y^m$, we obtain
\begin{align*}
0=\int_0^1\Big(\tfrac{\hat\gamma^m(t)}{\hat\gamma^\Sigma(t)}+\hat\kappa^m(t)\Big)^2(1-\hat\rho(t))^2\sigma_u^2\,dt,
\qquad\textrm{i.e.,}\qquad
-\tfrac{\hat\gamma^m}{\hat\gamma^\Sigma}=\tfrac{\hat\psi\,(\hat\gamma^\Sigma-\hat\gamma^m)-1}{2}\quad dt\otimes d\PP\textrm{-a.e.}
\end{align*}
for $m=1,\dots,M$, where we used $\hat\rho\neq1$. Summing over $m$ gives $\hat\psi\hat\gamma^\Sigma=\tfrac{M-2}{M-1}$, in particular $\hat\psi\neq0$, and substituting this back gives $\hat\gamma^m=\tfrac{1}{M}\hat\gamma^\Sigma=\tfrac{M-2}{M(M-1)\hat\psi}$, which is \eqref{slope_unique}. Since $\hat\gamma^{-m}=\tfrac{M-2}{M\hat\psi}>0$, we have $\hat\psi>0$, and the expression for $\hat y^m$ follows from \eqref{conti_y}. This proves (b).
}

\bigskip

\subsection{Asymptotic equivalences}\label{proof_asymp_equiv}

Throughout Subsections~\ref{proof_asymp_equiv}--\ref{proof_cov_conv}, we write $\psi_{N,k}$, $\beta_{N,k}$, $\rho_{N,k}$, $\Sigma_{N,k}$, etc., to emphasize the dependence of discrete equilibrium coefficients on the number of trading periods $N$. {\color{blue}We treat the two cases simultaneously: in the baseline case (\thmref{thm1}) we set $\rho_{N,k}:=0$ and let $\psi:=\tfrac{\sigma_v}{\sigma_u}$ and $\rho:=0$ be the limits in \thmref{asympthm_1}, and in the noise-observable case (\thmref{thm2}) we let $\psi:=\tfrac{M\sigma_v}{(M-1)\sigma_u}$ and $\rho:=\tfrac{1}{M}$ be the limits in \thmref{asympthm_2}. In both cases, $\Delta\hat x_k=\beta_{N,k}(\tv-\bv_{k-1})\Delta t-\rho_{N,k}\Delta u_k$, $\Delta\bv_k=\psi_{N,k}\Delta w_k$ and $p_k=\bv_{k-1}+\tfrac{M-1}{M-2}\Delta\bv_k$ by \eqref{Delta_p}, so that
\begin{align}
p_k-\bv_k=\tfrac{1}{M-2}\Delta\bv_k,\qquad \Delta w_k=\tfrac{1}{\psi_{N,k}}\Delta\bv_k. \label{p_v_disc}
\end{align}
Finally, $C>0$ denotes a generic constant independent of $N$, $k$ and $t$.

The following bounds hold for all $1\le k\le N$:
\begin{align}
\big|\Sigma_{N,k}-\sigma_v^2\big(1-\tfrac{k}{N}\big)\big|\le C\tfrac{\ln N}{N},\qquad
(\beta_{N,k}\Delta t)^2\,\Sigma_{N,k-1}\le\tfrac{C}{N(N-k+1)},\qquad
|\rho_{N,k}-\rho|\le\tfrac{C}{N-k+1}. \label{unif_bounds}
\end{align}
The first bound is \eqref{Sigma_bounds} and \eqref{Sigma_bounds2}. For the second, $\beta_{N,k}\Delta t=\tfrac{q_k}{(1+q_k)\psi_{N,k}}$ by \eqref{beta_gamma}, \eqref{q_def}, \eqref{beta_gamma2} and \eqref{q_def2}, so that \eqref{Sigma_q}, \eqref{psi_q}, \eqref{Sigma_q2} and \eqref{psi_q2} give
\begin{align*}
(\beta_{N,k}\Delta t)^2\,\Sigma_{N,k-1}=q_k\sigma_u^2\Delta t\quad\textrm{and}\quad (\beta_{N,k}\Delta t)^2\,\Sigma_{N,k-1}=\tfrac{(M-1)^2}{M^2}\tfrac{q_k}{(1+q_k)^2}\sigma_u^2\Delta t
\end{align*}
in the baseline and noise-observable cases, respectively, and $q_k=\hq_{N-k}\le\tfrac{C}{N-k+1}$ by \eqref{hq_bounds} and \eqref{hq_bounds2}. The third bound is trivial in the baseline case and follows from \eqref{rho_q} in the noise-observable case. Consequently, for all $1\le k\le N$,
\begin{align}
\bE[(\Delta\bv_k)^2]=\Sigma_{N,k-1}-\Sigma_{N,k}\le C\tfrac{\ln N}{N},\qquad \bE[(\Delta\hat x_k)^2]\le\tfrac{C}{N},\qquad \bE[(\Delta w_k)^2]\le\tfrac{C}{N}, \label{unif_bounds2}
\end{align}
where the first identity is \eqref{Var_v}, and the last two bounds follow from $\bE[(\Delta\hat x_k)^2]=(\beta_{N,k}\Delta t)^2\Sigma_{N,k-1}+\rho_{N,k}^2\sigma_u^2\Delta t$ and $\bE[(\Delta w_k)^2]=(\beta_{N,k}\Delta t)^2\Sigma_{N,k-1}+(1-\rho_{N,k})^2\sigma_u^2\Delta t$.}

\smallskip

\begin{lemma}\label{lem:asymp_equiv}
The following convergences hold uniformly in probability on {\color{blue}$[0,1]$} as $N\to\infty$:
\begin{itemize}
\item[\textup{(i)}] $P^N - \bar V^N  \longrightarrow 0$.
\item[\textup{(ii)}] $X^N - \big( \tfrac{1}{\psi}\,\bar V^N - U^N \big) \longrightarrow 0 $.
\end{itemize}
\end{lemma}

\begin{proof}
{\color{blue}(i) By \eqref{p_v_disc} and $p_0=\bv_0=0$, $P^N_t-\bar V^N_t=\tfrac{1}{M-2}\Delta\bv_{\floor{Nt}}$ with the convention $\Delta\bv_0:=0$, so it suffices to show $\max_{k\le N}|\Delta\bv_k|\to0$ in probability. Since $\Delta\bv_k$ is centered Gaussian with variance at most $C\tfrac{\ln N}{N}$ by \eqref{unif_bounds2}, for $\epsilon>0$,
\begin{align*}
\PP\Big(\max_{1\leq k\le N}|\Delta\bv_k|>\epsilon\Big)\le N\cdot2\exp\Big(-\tfrac{\epsilon^2N}{2C\ln N}\Big)\longrightarrow0\quad\textrm{as $N\to\infty$}.
\end{align*}

(ii) By \eqref{p_v_disc}, $X_t^N-\tfrac{1}{\psi}\bar V_t^N+U_t^N=W^N_t-\tfrac{1}{\psi}\bar V^N_t=\sum_{k=1}^{\floor{Nt}}\big(\tfrac{1}{\psi_{N,k}}-\tfrac{1}{\psi}\big)\Delta\bv_k$. Fix $c\in(0,1)$.} Since  $\left(\sum_{k=1}^{n} (\tfrac{1}{\psi_{N,k}} - \tfrac{1}{\psi} ) \Delta \bv_k \right)_{n}$ is an $\mathcal{F}_n$-martingale, by Doob's maximal inequality,
\begin{align*}
\bE\Big[ \sup_{t\in [0,c]} \Big(W^N_t-\tfrac{1}{\psi}\bar V^N_t\Big)^2 \Big] &\leq 4 \,\bE\Big[ \Big( \sum_{k=1}^{\floor{Nc}} (\tfrac{1}{\psi_{N,k}} - \tfrac{1}{\psi} ) \Delta \bv_k\Big)^2  \Big]=4 \, \sum_{k=1}^{\floor{Nc}}  (\tfrac{1}{\psi_{N,k}} - \tfrac{1}{\psi} )^2 (\Sigma_{N,k-1}-\Sigma_{N,k})\\
&\leq 4 \, \max_{k\leq \floor{Nc}}  (\tfrac{1}{\psi_{N,k}} - \tfrac{1}{\psi} )^2 \sum_{k=1}^{\floor{Nc}} (\Sigma_{N,k-1}-\Sigma_{N,k})  \longrightarrow 0 \quad \textrm{as $N\to \infty$},
\end{align*}
where the equality is by orthogonality of martingale increments and \eqref{Var_v}, and the convergence is by {\color{blue}Theorems~\ref{asympthm_1} and~\ref{asympthm_2}} ($\psi_{N,k}\to\psi>0$ is uniform on $[0,c]$).
{\color{blue}For $t\in[c,1]$,
\begin{align*}
\big|W^N_t-\tfrac{1}{\psi}\bar V^N_t\big|\le\big|W^N_c-\tfrac{1}{\psi}\bar V^N_c\big|+\big|W^N_t-W^N_c\big|+\tfrac{1}{\psi}\big|\bar V^N_t-\bar V^N_c\big|.
\end{align*}
Since $\bar V^N$ is an $\FF_{\floor{Nt}}$-martingale, Doob's maximal inequality, \eqref{Var_v}, \eqref{Sigma_converge} and \eqref{Sigma_converge2} give
\begin{align*}
\bE\Big[\sup_{t\in[c,1]}\big(\bar V^N_t-\bar V^N_c\big)^2\Big]\le4\,\big(\Sigma_{N,\floor{Nc}}-\Sigma_{N,N}\big)\le4\sigma_v^2(1-c)+C\tfrac{\ln N}{N}.
\end{align*}
Moreover, $W^N_t-W^N_c=\sum_{k=\floor{Nc}+1}^{\floor{Nt}}\beta_{N,k}(\tv-\bv_{k-1})\Delta t+\sum_{k=\floor{Nc}+1}^{\floor{Nt}}(1-\rho_{N,k})\Delta u_k$, where the second sum has independent centered increments. Applying Minkowski's inequality and \eqref{unif_bounds} to the first sum and Doob's maximal inequality to the second, we obtain
\begin{align*}
\bE\Big[\sup_{t\in[c,1]}\big(W^N_t-W^N_c\big)^2\Big]
&\le2\Big(\sum_{k=\floor{Nc}+1}^{N}\beta_{N,k}\Delta t\,\sqrt{\Sigma_{N,k-1}}\Big)^2+8\sum_{k=\floor{Nc}+1}^{N}(1-\rho_{N,k})^2\sigma_u^2\Delta t\\
&\le2\Big(\sum_{j=1}^{N-\floor{Nc}}\tfrac{C}{\sqrt{Nj}}\Big)^2+C(1-c)+\tfrac{C}{N}\le C(1-c)+\tfrac{C}{N}.
\end{align*}
Combining the above, $\limsup_{N\to\infty}\bE\big[\sup_{t\in[0,1]}\big(W^N_t-\tfrac{1}{\psi}\bar V^N_t\big)^2\big]\le C(1-c)$, and letting $c\uparrow1$ proves (ii).}
\end{proof}

\medskip

\subsection{Proof of \thmref{thm:path_conv}}\label{proof_path_conv}

{\color{blue}As explained at the beginning of Subsection~\ref{proof_asymp_equiv}, the two cases are treated simultaneously. In both cases the limit is the member $r^m\equiv0$ of the family in \thmref{conti_thm1}(1) or \thmref{conti_thm2}(1), for which $\bv=\psi\hat w$, $\hat x=\tfrac{1}{\psi}\bv-u$ and $\hat y^m=-\tfrac{1}{M}\hat w=-\tfrac{1}{M\psi}\bv$.}

{\bf Tightness condition for $\bar V^N$:} 
We verify condition~(13.14) in \cite{Billingsley1999} for the sequence $\{\bar V^N\}$ on {\color{blue}$[0,1]$}. To be specific, we prove that there exists a constant $C>0$ and $N_0$ such that
\begin{align}\label{billingsley_check}
\mathbb{E}\big[(\bar V_t^N - \bar V_r^N)^2 (\bar V_s^N - \bar V_t^N)^2\big]
\le C (s-r)^{3/2} \quad \textrm{for all $N\geq N_0$ and $r \leq t \leq s \leq {\color{blue}1}$.}
\end{align}
The left-hand-side above is zero if $\floor{Nr} = \floor{Nt}$ or $\floor{Nt} = \floor{Ns}$. Therefore, it suffices to assume that $\floor{Nr} < \floor{Nt} < \floor{Ns}$, which forces $\floor{Ns} - \floor{Nr} \ge 2$ and hence $N(s-r) \ge 1$.

Observe that $\bar V_t^N - \bar V_r^N$ and $\bar V_s^N - \bar V_t^N$ are centered Gaussian. Since $\mathbb{E}[Z^4] = 3(\mathbb{E}[Z^2])^2$ for any centered Gaussian~$Z$, the Cauchy--Schwarz inequality gives
\begin{align}
\mathbb{E}\big[(\bar V_t^N - \bar V_r^N)^2 (\bar V_s^N - \bar V_t^N)^2\big] \nonumber
&\le 3\,\mathbb{E}\big[(\bar V_t^N - \bar V_r^N)^2\big]\,\mathbb{E}\big[(\bar V_s^N - \bar V_t^N)^2\big] \nonumber\\
&= 3\, (\Sigma_{N,\floor{Nr}} - \Sigma_{N,\floor{Nt}}) \, (\Sigma_{N,\floor{Nt}} - \Sigma_{N,\floor{Ns}}) \nonumber\\
&\leq \tfrac{3}{4}(\Sigma_{N,\floor{Nr}} - \Sigma_{N,\floor{Ns}})^2 \nonumber\\
&\leq \tfrac{9}{4}\Big( \big(\Sigma_{N,\floor{Nr}}- \sigma_v^2(1-r)\big)^2 + \big(\Sigma_{N,\floor{Ns}}- \sigma_v^2(1-s)\big)^2 + \sigma_v^4 (s-r)^2 \Big) \nonumber\\
&\leq C \Big( (\tfrac{\ln N}{N})^2 + (s-r)^2 \Big), \label{ln/n}
\end{align}
where the first equality is by orthogonality of martingale increments and the identity $\mathbb{E}[(\Delta\bv_k)^2] = \Sigma_{N,k-1} - \Sigma_{N,k}$ (cf.\ \eqref{Var_v}), the second inequality uses $ab\leq \tfrac{1}{4}(a+b)^2$ for $a,b\geq 0$,  
the third inequality is due to $(a+b+c)^2\leq 3(a^2+b^2+c^2)$, and the fourth inequality holds for a generic constant $C>0$ due to {\color{blue}\eqref{Sigma_converge} and \eqref{Sigma_converge2}}.

For $N\geq N_0$ sufficiently large, $(\frac{\ln N}{N})^2 \leq 1/N^\frac{3}{2}$. Combined with $N(s-r)\ge 1$, this gives $(\frac{\ln N}{N})^2 \le (s-r)^{3/2}$.
Also, $s-r\le {\color{blue}1}$ implies $(s-r)^2\le (s-r)^{3/2}$. Therefore \eqref{ln/n} yields \eqref{billingsley_check}.

{\bf Convergence of covariances:} We compute covariances. Let $0 \leq s\leq t  \leq 1$. By orthogonality of martingale increments and \eqref{Var_v}, we obtain
\begin{align}
\bE[\bar V_s^N\,\bar V_t^N]
&= \sum_{k=1}^{\floor{N s}}\mathbb{E}[(\Delta\bv_k)^2]
= \sum_{k=1}^{\floor{N s}}(\Sigma_{N,k-1}-\Sigma_{N,k})
= \sigma_v^2 - \Sigma_{N,\floor{Ns}} \nonumber\\
& \xrightarrow[N \to \infty]{} \quad  \sigma_v^2 - \Sigma(s) = \bE[\bv_s^2] = \bE[\bv_s \bv_t], \label{VV_conv}
\end{align}
where the convergence is due to {\color{blue}\eqref{Sigma_converge} and \eqref{Sigma_converge2}}. Likewise,
\begin{align}
\bE[U_s^N\,U_t^N]
=\tfrac{\floor{Ns}}{N}\,\sigma_u^2 
\quad  \xrightarrow[N \to \infty]{} \quad  \sigma_u^2\,s = \bE[u_s^2] = \bE[u_s u_t]. \label{UU_conv}
\end{align}

Let $1\leq n, m \leq N$. Since $\Delta u_n$ is independent of $\tv$ and $\mathcal{F}_{n-1}$, we have $\bE[\bv_m \Delta u_n]=0$ for $m<n$. Also,
\begin{align*}
\bE[\bv_n \Delta u_n] &= \bE\Big[\Big(\bv_{n-1} + \psi_{N,n}\big( \beta_{N,n}(\tv-\bv_{n-1})\Delta t + (1-\rho_{N,n})\Delta u_n \big)   \Big)\Delta u_n \Big] \\
&= \psi_{N,n}(1-\rho_{N,n}) \sigma_u^2  \Delta t= \tfrac{\beta_{N,n}\Sigma_{N,n}}{(1-\rho_{N,n})}\Delta t,
\end{align*}
where the last equality is due to {\color{blue}\eqref{Sigma_psi} and \eqref{Sigma_psi2}}. Starting from above, we check the following by induction:
\begin{align}
\bE[\bv_m \Delta u_n] &= \begin{dcases} 0, &m<n \\
 \tfrac{\beta_{N,n}\Sigma_{N,m}}{(1-\rho_{N,n})}\Delta t, &m\geq n
\end{dcases} \label{vmun} 
\end{align}
Indeed, suppose that it holds for $m-1\geq n$. Then, the induction hypothesis and {\color{blue}\eqref{Sigma_psi}--\eqref{Sigma_psi2}} give
\begin{align*}
\bE[\bv_m \Delta u_n] &= \bE\Big[\Big(\bv_{m-1} + \psi_{N,m}\big( \beta_{N,m}(\tv-\bv_{m-1})\Delta t + (1-\rho_{N,m})\Delta u_m \big)   \Big)\Delta u_n \Big]\\
&=\bE[\bv_{m-1} \Delta u_n] (1-\psi_{N,m}\beta_{N,m} \Delta t) =  \tfrac{\beta_{N,n}\Sigma_{N,m-1}}{(1-\rho_{N,n})}\Delta t \cdot \tfrac{\Sigma_{N,m}}{\Sigma_{N,m-1}}= \tfrac{\beta_{N,n}\Sigma_{N,m}}{(1-\rho_{N,n})}\Delta t.
\end{align*}
For $s{\color{blue}\in[0,1)}$ and $t \in [0,1]$, we use \eqref{vmun} to obtain
\begin{align}
\mathbb{E}[\bar V_s^N\,U_t^N] &= \sum_{k=1}^{\floor{Nt}} \mathbb{E}[\bar V_s^N\,\Delta u_k]  = \Sigma_{N,\floor{Ns}} \sum_{k=1}^{\floor{N(s\wedge t)}}  \tfrac{\beta_{N,k}}{(1-\rho_{N,k})}\Delta t \nonumber\\
& \xrightarrow[N \to \infty]{} \quad \sigma_v^2(1-s) \int_0^{s\wedge t}\tfrac{\sigma_u}{\sigma_v(1-r)}\,dr = \bE[\bv_s u_t], \label{VU_conv}
\end{align}
where the convergence part is due to {\color{blue}Theorems~\ref{asympthm_1} and~\ref{asympthm_2} (uniform convergence on $[0,s]$ with $s<1$; in both cases $\beta_{N,k}/(1-\rho_{N,k})$ converges to $\tfrac{\sigma_u}{\sigma_v(1-r)}$)} and the observation that the sum is a Riemann approximation to $\int_0^{s\wedge t}\tfrac{\sigma_u}{\sigma_v(1-r)}\,dr$, and the last equality is due to \eqref{x_explicit} and the \ito\ isometry (using $[u]_t = \sigma_u^2 t$):
\begin{align*}
\bE[\bv_s\,u_t]=\bE[\psi (\hat x_s + u_s) u_t] = \bE\Big[\Big(\tv\, s + \tfrac{\sigma_v}{\sigma_u} (1-s) \int_0^s \tfrac{1}{1-r} du_r \Big)  \int_0^t du_r \Big] 
&= \sigma_u\sigma_v(1-s)\int_0^{s\wedge t}\tfrac{1}{1-r}\,dr.
\end{align*}
{\color{blue}For $s=1$, since $\tv$ is independent of $u$, we have $\bE[\bar V^N_1U^N_t]=-\bE[(\tv-\bv_N)U^N_t]$, so that $|\bE[\bar V^N_1U^N_t]|\le \sqrt{\Sigma_{N,N}}\sigma_u\le C\sqrt{\tfrac{\ln N}{N}}\to0=\bE[\bv_1u_t]$ by \eqref{unif_bounds}.

The covariances with $\tv$ follow from the above: $\bE[\tv\,\bar V^N_s]=\bE[(\bar V^N_s)^2]\to\bE[\bv_s^2]=\bE[\tv\,\bv_s]$ by \eqref{VV_conv} and the tower property, and $\bE[\tv\,U^N_t]=0=\bE[\tv\,u_t]$ by independence.}

{\bf Joint weak convergence:} Let $0\le t_1 < \cdots < t_n \le {\color{blue}1}$ for $n\in \mathbb{N}$. We observe that $(\bar V_{t_i}^N, U_{t_i}^N)_{i=1}^n$ {\color{blue}and $\tv$ are jointly} Gaussian with mean zero, and {\color{blue}their} law is determined by the covariance matrix. Its weak convergence is from \eqref{VV_conv}, \eqref{UU_conv}, {\color{blue}\eqref{VU_conv} and the covariances with $\tv$ computed above}:
\begin{align}
\big(\bar V^N_{t_1}, U^N_{t_1},\ldots,\bar V^N_{t_n}, U^N_{t_n}{\color{blue},\,\tv}\big) \;\Rightarrow\; \big(\bv_{t_1}, u_{t_1},\ldots,\bv_{t_n}, u_{t_n}{\color{blue},\,\tv}\big) \quad \textrm{as  $N\to \infty$}. \label{FDD_conv}
\end{align}
Since $\bv$ is continuous on {\color{blue}$[0,1]$}, \eqref{billingsley_check} and \eqref{FDD_conv} allow us to apply \cite[Theorem~13.5]{Billingsley1999} to conclude 
\begin{align*}
\bar V^N \Rightarrow \bv \quad \textrm{in  $D([0,1])$.}
\end{align*}
Since $\Delta u_k \sim \mathcal{N}(0,\sigma_u^2/N)$ are i.i.d., Donsker's theorem (\cite[Theorem~14.1]{Billingsley1999}) gives 
\begin{align*}
 U^N \Rightarrow u \quad \textrm{in  $D([0,1])$.}
\end{align*}
Therefore, $\{\bar V^N\}$ and $\{U^N\}$ are tight{\color{blue}, and so is the constant process $\tv$ in $D([0,1])$}. By \cite[Theorem~5.1]{FV2010}, the tightness and \eqref{FDD_conv} imply
\begin{align}
(\bar V^N, U^N{\color{blue},\,\tv}) \;\Rightarrow\; (\bv, u{\color{blue},\,\tv}) \quad \text{in } {\color{blue}D([0,1])^3.} \label{D2_conv}
\end{align}

{\bf Continuous mapping and the full limit:} Define $\Phi: {\color{blue}D([0,1])^3 \to D([0,1])^6}$ by
\begin{align*}
\Phi(f, g{\color{blue},h}) := \big(f,\; \tfrac{1}{\psi}f - g,\; f,\; -\tfrac{1}{M\psi}f,\; \tfrac{1}{\psi}f{\color{blue},\; h}\big).
\end{align*}
Each component of $\Phi$ is a linear combination of $f$ and $g${\color{blue}, or $h$ itself}. Since on $C([0,1])$ the Skorokhod topology coincides with the uniform topology (\cite[Section~12]{Billingsley1999}), and linear combinations are continuous in the uniform topology, $\Phi$ is continuous at every point of ${\color{blue}C([0,1])^3}$. As $(\bv, u, \tv)$ has continuous paths almost surely, applying the continuous mapping theorem (\cite[Theorem~2.7]{Billingsley1999}) to \eqref{D2_conv} gives
\begin{align*}
\Phi(\bar V^N, U^N{\color{blue},\tv}) \;\Rightarrow\; \Phi(\bv, u{\color{blue},\tv}) \;=\; \big(\bv,\, \hat x,\, \bv,\, \hat y,\, w{\color{blue},\,\tv}\big) \quad \textrm{in } {\color{blue}D([0,1])^6},
\end{align*}
where the limit identifications $\hat x = \tfrac{1}{\psi}\bv - u$, $\hat y  = -\tfrac{1}{M\psi}\bv$, and $w = \tfrac{1}{\psi}\bv$ follow from {\color{blue}$\bv=\psi\hat w$ and $\hat y^m=-\tfrac{1}{M}\hat w$ in Theorems~\ref{conti_thm1}(1) and~\ref{conti_thm2}(1) with $r^m\equiv0$}.

By \lemref{lem:asymp_equiv}, the following sequences converge uniformly in probability on {\color{blue}$[0,1]$}: 
\begin{align*}
P^N - \bar V^N \xrightarrow[N \to \infty]{} 0, \quad X^N - \big(\tfrac{1}{\psi}\bar V^N - U^N\big) = W^N - \tfrac{1}{\psi}\bar V^N = -M \Big(Y^N + \tfrac{1}{M\psi}\bar V^N \Big)  \xrightarrow[N \to \infty]{} 0.
\end{align*}
Since uniform convergence on {\color{blue}$[0,1]$} implies convergence in the Skorokhod topology, the {\color{blue}distance in $D([0,1])^6$} between $(P^N, X^N, \bar V^N, Y^N, W^N{\color{blue},\tv})$ and $\Phi(\bar V^N, U^N{\color{blue},\tv})$ converges to zero in probability. By the converging-together lemma (\cite[Theorem~3.1]{Billingsley1999}),
we conclude \eqref{weak_conv}.

\medskip

\subsection{Proof of \thmref{thm:cov_conv}}\label{proof_cov_conv}

{\color{blue}We show that, uniformly in probability on $[0,1]$,
\begin{align}
[X^N,U^N]_t\to-\rho\sigma_u^2\,t,\qquad [X^N,X^N]_t\to\rho^2\sigma_u^2\,t,\qquad  [X^N,P^N]_t\to-\tfrac{M-1}{M-2}\psi\rho(1-\rho)\sigma_u^2\,t. \nonumber%\label{cov_limits}
\end{align}
Since $[X^N,W^N]=[X^N,X^N]+[X^N,U^N]$ and $[Y^N,Y^N+W^N]=-\tfrac{M-1}{M^2}\big([X^N,X^N]+2[X^N,U^N]+[U^N,U^N]\big)$, where $[U^N,U^N]_t\to[u]_t=\sigma_u^2t$ uniformly in probability on $[0,1]$ (see, e.g., \cite[Theorem~II.22]{P2005}), the limits in (i) and (ii) then follow with $\rho=0$ and $\rho=\tfrac{1}{M}$, respectively.}

Observe that
\begin{align}
[X^N,U^N]_t =  \sum_{k=1}^{\floor{Nt}}\beta_{N,k}(\tv - \bv_{k-1})\Delta t\,\Delta u_k - \sum_{k=1}^{\floor{Nt}}\rho_{N,k}\big((\Delta u_k)^2 - \sigma_u^2\Delta t \big) - \sum_{k=1}^{\floor{Nt}} \rho_{N,k}\sigma_u^2\Delta t. \label{[X,U]}
\end{align}
{\color{blue}The first two sums are martingales with respect to $\mathcal G_n:=\sigma(\tv,\Delta u_1,\dots,\Delta u_n)$, since $\bv_{k-1}$ is $\mathcal G_{k-1}$-measurable and $\Delta u_k$ is independent of $\mathcal G_{k-1}$.}
By Doob's maximal inequality and {\color{blue}\eqref{unif_bounds}},
\begin{align*}
&\bE\Big[ \sup_{t\in [0,1]} \Big(  \sum_{k=1}^{\floor{Nt}}\beta_{N,k}(\tv - \bv_{k-1})\Delta t\,\Delta u_k \Big)^2 \Big] \leq 4 \sum_{k=1}^{N}(\beta_{N,k}\Delta t)^2\,\Sigma_{N,k-1}\,\sigma_u^2\Delta t\leq C\tfrac{\ln N}{N^2},\\
&\bE\Big[ \sup_{t\in [0,1]} \Big(  \sum_{k=1}^{\floor{Nt}}\rho_{N,k}\big((\Delta u_k)^2 - \sigma_u^2\Delta t \big)\Big)^2 \Big] \leq 4\sum_{k=1}^{N}\rho_{N,k}^2\cdot 2\sigma_u^4\Delta t^2\leq \tfrac{C}{N},\\
&\sup_{t\in[0,1]}\Big|\sum_{k=1}^{\floor{Nt}}\rho_{N,k}\sigma_u^2\Delta t-\rho\sigma_u^2t\Big|\le\sigma_u^2\Delta t\sum_{k=1}^{N}|\rho_{N,k}-\rho|+\rho\sigma_u^2\Delta t\le C\tfrac{\ln N}{N},
\end{align*}
where we used $\bE[(\tv-\bv_{k-1})^2]=\Sigma_{N,k-1}$, $\mathbb{E}[(Z^2-\bE[Z^2])^2] = 2\, \bE[Z^2]^2$ for any centered Gaussian~$Z$, and $0\le\rho_{N,k}\leq 1$ by \eqref{rho_q}. We apply the above estimates to \eqref{[X,U]} and obtain
\begin{align*}
[X^N,U^N]_t  \longrightarrow  - \rho\sigma_u^2\, t  \quad \textrm{uniformly in probability on $[0,1]$.}
\end{align*}
{\color{blue}Similarly, writing $(\Delta\hat x_k)^2=\big(\beta_{N,k}(\tv-\bv_{k-1})\Delta t\big)^2-2\rho_{N,k}\beta_{N,k}(\tv-\bv_{k-1})\Delta t\,\Delta u_k+\rho_{N,k}^2(\Delta u_k)^2$, where $\bE\big[\sum_{k=1}^{N}(\beta_{N,k}(\tv-\bv_{k-1})\Delta t)^2\big]\le C\tfrac{\ln N}{N}$ by \eqref{unif_bounds} and the other two terms are treated as in \eqref{[X,U]}, we obtain $[X^N,X^N]_t\to\rho^2\sigma_u^2\,t$.}

It remains to consider $[X^N,P^N]$. By \eqref{p_v_disc}, we obtain
\begin{align}
[X^N,P^N]_t = \tfrac{M-1}{M-2}\psi\,[X^N,W^N]_t +  \tfrac{M-1}{M-2}\sum_{k=1}^{\floor{Nt}} (\psi_{N,k}-\psi) \Delta\hat x_k\,\Delta w_k - \tfrac{1}{M-2}\sum_{k=2}^{\floor{Nt}} \Delta\hat x_k\,\Delta\bv_{k-1}, \label{[X,P]}
\end{align}
{\color{blue}and it suffices to show that the last two sums converge to zero uniformly in probability on $[0,1]$.}

For $c\in(0,1)$, by the Cauchy--Schwarz inequality and \eqref{p_v_disc}, we obtain
\begin{align*}
&\sup_{t\in[0,1]}\bigg|\sum_{k=1}^{\floor{Nt}}(\psi_{N,k}-\psi) \Delta\hat x_k\,\Delta w_k\bigg| \\
&\leq \max_{k\le\floor{Nc}}|\psi_{N,k}-\psi| \sqrt{ [X^N,X^N]_1\,[W^N,W^N]_1} \,\,+ {\color{blue}\sum_{k=\floor{Nc}+1}^{N}|\Delta\hat x_k|\big(|\Delta\bv_k|+\psi|\Delta w_k|\big)}.
\end{align*}
{\color{blue}The first term converges to zero in probability by Theorems~\ref{asympthm_1} and~\ref{asympthm_2} and the convergence of $[X^N,X^N]_1$ and $[W^N,W^N]_1$ shown above. By the Cauchy--Schwarz inequality, \eqref{Var_v}, \eqref{Sigma_converge}, \eqref{Sigma_converge2} and \eqref{unif_bounds2}, the expectation of the second term is at most
\begin{align*}
\sqrt{\sum_{k=\floor{Nc}+1}^{N}\bE[(\Delta\hat x_k)^2]} \left(\sqrt{\Sigma_{N,\floor{Nc}}-\Sigma_{N,N}}+\psi \sqrt{\sum_{k=\floor{Nc}+1}^{N}\bE[(\Delta w_k)^2]} \right)\le C(1-c)+C \sqrt{\tfrac{\ln N}{N}}.
\end{align*}
Letting $N\to\infty$ and then $c\uparrow1$, the second sum in \eqref{[X,P]} converges to zero uniformly in probability on $[0,1]$.

Finally, $\Delta\hat x_k\Delta\bv_{k-1}=\beta_{N,k}(\tv-\bv_{k-1})\Delta t\,\Delta\bv_{k-1}-\rho_{N,k}\Delta u_k\Delta\bv_{k-1}$, where $\sum_{k=2}^{n}\rho_{N,k}\Delta u_k\Delta\bv_{k-1}$ is a $\mathcal G_n$-martingale since $\Delta\bv_{k-1}$ is $\FF_{k-1}$-measurable. By Doob's maximal inequality, the Cauchy--Schwarz inequality, \eqref{Var_v} and \eqref{unif_bounds},
\begin{align*}
\bE\Big[\sup_{t\in[0,1]}\Big(\sum_{k=2}^{\floor{Nt}}\rho_{N,k}\Delta u_k\Delta\bv_{k-1}\Big)^2\Big]&\le4\sum_{k=2}^{N}\rho_{N,k}^2\sigma_u^2\Delta t\,\bE[(\Delta\bv_{k-1})^2]\le\tfrac{C}{N}\sum_{k=2}^{N}\bE[(\Delta\bv_{k-1})^2]\le\tfrac{C}{N},\\
\bE\Big[\sup_{t\in[0,1]}\Big|\sum_{k=2}^{\floor{Nt}}\beta_{N,k}(\tv-\bv_{k-1})\Delta t\,\Delta\bv_{k-1}\Big|\Big]
&\le\sum_{k=2}^{N}\beta_{N,k}\Delta t \sqrt{\Sigma_{N,k-1}} \sqrt{\bE[(\Delta\bv_{k-1})^2]}\\
&\le \sqrt{\sum_{k=2}^{N}(\beta_{N,k}\Delta t)^2\Sigma_{N,k-1}} \cdot \sigma_v\le C\sqrt{\tfrac{\ln N}{N}}.
\end{align*}
Therefore, the last sum in \eqref{[X,P]} converges to zero uniformly in probability on $[0,1]$, and \eqref{[X,P]} together with the limit of $[X^N,W^N]$ gives $[X^N,P^N]_t\to-\tfrac{M-1}{M-2}\psi\rho(1-\rho)\sigma_u^2\,t$.}

\section{Conclusion}
This paper develops a framework for Kyle-type models with imperfect competition among market makers in both discrete and continuous time. We prove existence and uniqueness of linear discrete-time equilibria, establish explicit convergence rates, and construct continuous-time equilibria formulated in terms of a belief process, which remain well-posed despite the absence of a natural price process. The legitimacy of this continuous-time formulation is supported by joint weak convergence of the discrete state processes and convergence of the associated quadratic covariations to their continuous-time counterparts. Two versions arise depending on the admissible strategy class of the informed trader: an unrestricted equilibrium allowing a martingale component and a restricted equilibrium confined to finite-variation strategies.

The analysis suggests that, in our setting, admissibility can be interpreted as reflecting whether the informed trader can observe contemporaneous noise trades. In perfectly competitive models such as Back~\cite{B1992}, equilibrium strategies turn out to be absolutely continuous even when larger classes are admissible, so the choice of admissible class does not affect equilibrium behavior. This property is specific to perfect competition: under imperfect competition with finite $M$, the two admissible classes yield genuinely distinct equilibria, and admissibility becomes substantive. The restriction on the informed trader's strategies shifts profits to market makers, and imperfect competition itself generates temporary price impact and negative autocorrelation in price changes.

%\bibliographystyle{alpha}
%\bibliography{sample}

\end{document}